\PassOptionsToPackage{sort&compress}{natbib}
\documentclass[final,3p,times]{elsarticle}

\usepackage{graphicx}
\usepackage{xcolor}
\usepackage[export]{adjustbox}

\usepackage{amssymb}

\usepackage{physics}

\usepackage{array}
\usepackage{booktabs}
\usepackage{chngcntr}
\usepackage{subcaption}
\usepackage{placeins}
\usepackage{flafter} 
\usepackage{needspace}
\usepackage{mathtools}
\usepackage[utf8]{inputenc}

\usepackage{longtable}
\usepackage[parfill]{parskip}
\usepackage{multirow}
\usepackage{xfrac}
\usepackage{soul}

\usepackage{hyperref}
\usepackage{cleveref}
\crefname{figure}{Figure}{Figures}
\crefname{table}{Table}{Tables}
\crefname{section}{Section}{Sections}
\crefname{equation}{Equation}{Equations}

\usepackage{float}

\usepackage{amsmath}

\hypersetup{hidelinks,pdfauthor={Ruijie Liu, Yuxuan Xia, Riccardo Dematte, Jianchuan Yang, Luyue Yang, Jidong Zhao},
  pdfkeywords={WENO reconstruction, Finite-volume methods, Smoothness indicators, Neural networks, Reflection equivariance, Shock capturing}}

\usepackage{etoolbox}
\makeatletter
\pretocmd{\elsarticleprelims}{\pagenumbering{roman}}{}{}
\apptocmd{\elsarticleprelims}{\pagenumbering{arabic}}{}{}
\def\ps@pprintTitle{%
  \let\@oddhead\@empty
  \let\@evenhead\@empty
  \let\@oddfoot\@empty
  \let\@evenfoot\@empty}
\makeatother

\newdefinition{proposition}{Proposition}
\newproof{proof}{Proof}
\newcommand{\CreditEntry}[2]{\mbox{\textbf{#1}}\hspace{.5em}#2}
\begin{document}

\begin{frontmatter}

\title{\texorpdfstring{{WENO-SR: A Unified Learning Framework for\\High-Order Finite-Volume WENO Reconstruction}}{WENO-SR: A Unified Learning Framework for High-Order Finite-Volume WENO Reconstruction}}

\author[inst1]{Ruijie Liu}
\ead{rliuca@connect.ust.hk}

\author[inst1]{Yuxuan Xia}
\ead{yxiabp@connect.ust.hk}

\author[inst2]{Riccardo Dematte}
\ead{rd609@cam.ac.uk}

\author[inst1]{{Jianchuan Yang}}
\ead{jyangea@connect.ust.hk}

\author[inst2]{{Luyue Yang}}
\ead{ly381@cam.ac.uk}

\author[inst1]{Jidong Zhao\corref{cor1}}
\ead{jzhao@ust.hk}

\cortext[cor1]{Corresponding author}

\address[inst1]{Department of Civil and Environmental Engineering, The Hong Kong University of Science and Technology, Hong Kong, PR China}
\address[inst2]{Laboratory for Scientific Computing, University of Cambridge, Cambridge, United Kingdom}

\begin{highlights}
\large\setlength{\itemsep}{1em}
\item A unified learning framework for all finite-volume WENO reconstruction points.
\item One reflection-equivariant network per order serves all coordinate directions.
\item WENO-SR-C provably has fifth- and seventh-order accuracy for any network parameters.
\item Networks trained on 1D scalar advection transfer unchanged to 1D--3D Euler flows.
\item WENO-SR yields lower density errors than WENO-JS and WENO-Z in all 26 comparisons.
\end{highlights}

\begin{abstract}
{
In multidimensional finite-volume WENO schemes, cell interfaces and Gaussian
quadrature points generally require different optimal linear weights, limiting
the reuse of nonlinear weights predicted for one point. We propose \mbox{WENO-SR}
(Shared Reconstruction), a unified learning framework for high-order
finite-volume WENO reconstruction. The neural network learns only the relative
smoothness of the substencils. Each point combines the shared indicators with its
own analytical optimal linear weights. A single network per order serves all
points and coordinate directions, with reflection equivariance guaranteed by
construction. The fifth- and seventh-order networks contain 189 and 908
parameters, respectively. End-to-end training uses only finite-volume
trajectories of one-dimensional scalar advection, including initial profiles with
multiple discontinuities. We prove that, for arbitrary fixed network parameters,
the centered variant \mbox{WENO-SR-C} achieves fifth- and seventh-order pointwise
accuracy for smooth data at all reconstruction points considered. In smooth
advection, \mbox{WENO5-SR} and \mbox{WENO7-SR} converge at approximately third
and fourth order, respectively. Both require fewer network evaluations than
\mbox{WENO-SR-C} and exhibit smaller overshoots in several tests. The networks
transfer without retraining to Euler flows in one to three dimensions. At each
order, \mbox{WENO-SR} yields lower density errors than both \mbox{WENO-JS} and
\mbox{WENO-Z} in all four one-dimensional Euler comparisons and along all nine
shock--bubble profiles. \mbox{WENO-SR-C} does so in 23 of 26 comparisons.
\mbox{WENO5-SR} also outperforms both seventh-order classical schemes in 10 of 13
comparisons with double-precision inference and in 8 with single-precision
inference. In a three-dimensional shock--bubble interaction on one GPU,
\mbox{WENO5-SR} with single-precision inference takes $1.23$ times as long as
\mbox{WENO5-JS}.}
\end{abstract}


\end{frontmatter}

\section{Introduction}
\label{sec:introduction}

Weighted essentially non-oscillatory (WENO) schemes provide high-order
reconstruction for hyperbolic conservation laws whose solutions contain
both smooth structures and discontinuities~\cite{Liu1994WENO,JIANG1996202}.
They combine candidate polynomials through nonlinear weights that favor
smooth substencils and suppress contributions from those crossing
discontinuities. This local weighting controls how accurately waves are
transported and how sharply shocks and small-scale structures are resolved
on a given mesh. Excessive numerical dissipation can progressively erase
these structures~\cite{Pirozzoli2011HighSpeed}. We therefore seek a more discriminating method for
assessing substencil smoothness that extends readily to multidimensional
finite-volume reconstruction.

Classical WENO constructs the final nonlinear weights in two steps.
{At each reconstruction point, the optimal linear weights combine the
values of the candidate polynomials to reproduce the value obtained from
the full stencil. The smoothness indicators measure the local variation
of the data on each substencil. WENO uses these indicators to adjust the
linear weights, yielding nonlinear weights that reduce the contribution
of substencils crossing a discontinuity.}
{For a given stencil on a fixed mesh, the optimal linear weights
generally depend on the reconstruction point, whereas the Jiang--Shu
smoothness indicators are independent of it.}
Classical developments refine this nonlinear
weighting step. Henrick et al.~\cite{Henrick2005MappedWENO} introduced
\mbox{WENO-M}, which maps the nonlinear weights to recover optimal accuracy
near smooth critical points. Borges et al.~\cite{Borges2008WENOZ} developed
\mbox{WENO-Z}, using a global smoothness indicator to bring the nonlinear
weights closer to their optimal linear values in smooth regions and reduce
numerical dissipation. Castro et al.~\cite{Castro2011HighOrderWENOZ}
extended this construction to higher orders.

In pioneering work, Stevens and Colonius~\cite{Stevens2020NeuralWENO}
used a neural network to improve WENO resolution by learning corrections
to the finite-volume reconstruction coefficients of \mbox{WENO5-JS}.
Their scheme reduced numerical dissipation and sharpened discontinuities
and small-scale features. However, it showed only first-order convergence
in a smooth-function differentiation test, losing the fifth-order accuracy
of the underlying scheme. To combine improved resolution with high-order
accuracy, Bezgin et al.~\cite{Bezgin2022WENO3NN} introduced
\mbox{WENO3-NN}, which predicts the final nonlinear weights directly.
By encouraging these weights to recover their optimal linear values in
smooth regions, they demonstrated third-order reconstruction convergence
together with reduced dissipation. The network thus learns both to favor
suitable substencils near discontinuities and to recover their optimal
combination in smooth regions.
Nogueira et al.~\cite{Nogueira2024WENO5NN} extended this strategy to
fifth-order finite-difference reconstruction, improving the resolution of
compressible flows with \mbox{WENO5-NN}. Their implementation retained the
ENO cutoff used in \mbox{WENO3-NN} to suppress contributions from
discontinuous substencils and added a plateau detector that restores
optimal weights in nearly constant regions. The scheme retained fifth-order
accuracy in their entropy-wave test.
{Fan et al.~\cite{Fan2025WCNS3MRNN}
proposed \mbox{WCNS3-MR-NN}, which uses a neural network to weight a
constant candidate and a third-order full-stencil candidate while retaining
third-order convergence under grid refinement.}
{Kossaczk\'a et~al.~\cite{Kossaczka2021WENODS,Kossaczka2024WENODS} introduced
\mbox{WENO-DS}, which uses a convolutional network to learn multiplicative
corrections to the Jiang--Shu smoothness indicators. The corrected indicators
enter the WENO weighting formula for interface flux reconstruction in one-
and two-dimensional Euler calculations.}

{For networks that predict the final nonlinear weights directly, reusing a
prediction across several reconstruction points poses a difficulty in
multidimensional finite-volume schemes.} Face-averaged fluxes require reconstructed states
at Gaussian quadrature points. On Cartesian meshes, these states can be
obtained by successive one-dimensional reconstructions in the normal and
transverse directions~\cite{Titarev2004,Teng2011FiniteVolume}. {For the same input stencil, the optimal linear weights generally vary
from one reconstruction point to another~\cite{Cravero2018CWENO}.} A network trained to predict the final nonlinear
weights at one fixed target cannot directly supply the weights required
at other targets. Training a separate predictor for each target increases the
number of models and does not enforce a common smoothness assessment of
the same substencils.
{On a fixed stencil, classical WENO can evaluate the substencil
smoothness indicators once and combine them with the optimal linear
weights for each reconstruction point.} The network can
therefore focus on substencil smoothness, leaving the target dependence
to the analytical weighting formula.

We build the \mbox{WENO-SR} finite-volume framework on this separation.
For the general WENO construction with
$K$ candidate substencils and formal order $2K-1$, a compact network
predicts their relative nonsmoothness. {These predictions define effective smoothness indicators that replace the
classical ones in the nonlinear weighting formula. For a given stencil,
reconstructions at cell interfaces and Gaussian quadrature points share
these indicators and use the optimal linear weights derived for each
point. When all substencils have the same indicator value, the nonlinear
weights at each point equal its optimal linear weights.} The network thus learns only
the relative smoothness assessment; the different optimal combinations
remain analytically specified. This simplifies learning while preserving
the candidate polynomials and conservative finite-volume update.
{The learned map acts on a one-dimensional scalar stencil, so
the input and output dimensions of the network are independent of the
spatial dimension. For each order, a single network trained on scalar
advection supplies the smoothness indicators for both normal and transverse
reconstructions in every coordinate direction. We implement fifth- and
seventh-order variants.}

Reuse across directions also requires consistent treatment of stencil
orientation. Hong et al.~\cite{Hong2020WENOZM} showed that differences in
optimal linear weights cause the original \mbox{WENO-M} mapping to apply
unequal weight corrections to reflected substencils, producing asymmetric
errors on either side of a discontinuity and waveform distortion during
long-time propagation. Applying a common mapping to normalized
smoothness-related variables that exclude the optimal linear weights
alleviated this problem, demonstrating the importance of symmetric
treatment for preserving waveforms. Park et al.~\cite{Park2025WENO3CADNN}
introduced a symmetric-balancing loss in \mbox{WENO3-CADNN} to constrain
the weight relation between original and reflected stencils, reducing
oscillations near discontinuities in their numerical tests. However,
satisfaction of this soft constraint depends on training and is not
guaranteed for arbitrary inputs. To enforce the reflection relation
exactly, we process original and reflected inputs with a shared-parameter
network, reorder the reflected prediction to match the corresponding
substencils, and average the two predictions. The resulting
relative-smoothness map is reflection equivariant for every input and
parameter set, without an additional symmetry loss, ensuring consistent
smoothness assessment under opposite stencil orientations.

As a smooth profile is better resolved, the nonlinear weights should
approach the optimal linear weights for high-order full-stencil
reconstruction~\cite{Henrick2005MappedWENO}. A common training strategy in neural WENO
schemes is to penalize deviations of the predicted weights or their ratios
from the optimal values on smooth stencils~\mbox{\cite{Bezgin2022WENO3NN,Nogueira2024WENO5NN,Park2025WENO3CADNN,Shahane2024RationalWENO,Park2025WENO3SNN}}. These soft constraints alone cannot guarantee exact
recovery in the smooth limit. We therefore enforce this condition by
construction, without an additional loss term. In \mbox{WENO-JS}, the
nonlinear weights approach the optimal linear weights when all substencil
smoothness indicators are small compared with the common $\varepsilon$ in
the denominator~\cite{JIANG1996202}. This observation motivates our
\mbox{SR-C} construction. Its normalized substencil indicators approach a
common reference value under mesh refinement in smooth regions. We use
the response of the same network at this reference state to correct its
prediction. At the reference state, the effective smoothness indicators
are equal for any choice of network parameters. {The nonlinear weights then coincide exactly with the optimal linear
weights at both cell interfaces and Gaussian quadrature points.} In the smooth
advection test, \mbox{WENO5-SR-C} and \mbox{WENO7-SR-C} attain fifth-
and seventh-order spatial accuracy, respectively.

{\hypersetup{citecolor=black}With the reconstruction specified, we next
choose the training objective for learning the relative smoothness
of the candidate substencils. The \mbox{WENO3-NN} scheme of Bezgin
et~al.~\cite{Bezgin2022WENO3NN}, the \mbox{WENO5-NN} scheme of Nogueira
et~al.~\cite{Nogueira2024WENO5NN}, and the \mbox{WENO3-CADNN} scheme of
Park et~al.~\cite{Park2025WENO3CADNN} all use local training stencils
sampled in advance from prescribed functions. The first two measure the
error in a single interface reconstruction. The third measures how
accurately a difference of adjacent numerical fluxes approximates a spatial
derivative. {Errors in the evolved solution have also been used to train
numerical schemes~\cite{Bezgin2021NonclassicalShocks,Chen2026HyperCFCNN,Kossaczka2021WENODS,Kossaczka2024WENODS,Zhuang2021Advection,Huang2026Limiters}.
In \mbox{WENO-DS}, Kossaczk\'a et~al.\ updated the network after individual
time steps and trained separate models for different equation
classes~\cite{Kossaczka2021WENODS}. Their two-dimensional study used
selected Euler Riemann configurations for training and also tested the
models on unseen configurations~\cite{Kossaczka2024WENODS}. We train each
\mbox{WENO-SR} model exclusively on one-dimensional periodic advection at
constant speed.}
Its exact solution is a translation of the initial profile, so averaging
the translated profile over each cell gives the reference cell averages at
every training time. The advection speed and the reconstructed upwind state
determine the numerical flux directly. This avoids the nonlinear coupling
associated with Riemann solvers and equations of state in Euler calculations
and lets us examine how reconstruction affects wave propagation for a given
time integrator. We sample the propagation distances equally often, compare
the numerical and reference cell averages at each step, and backpropagate
gradients through the entire trajectory. Reconstruction errors at cell
interfaces and Gaussian quadrature points also constrain the smoothness map
shared by both reconstructions. {We then use the trained parameters without further
adjustment for Euler reconstruction in one, two, and three dimensions.}}

The initial data must likewise represent the local configurations
encountered by higher-order reconstruction. The discontinuous training
functions in \mbox{WENO5-NN} and \mbox{WENO3-CADNN} contain a single
jump~\cite{Nogueira2024WENO5NN,Park2025WENO3CADNN}. As the stencil widens,
however, several nearby discontinuities can lie within the same stencil,
so the network must distinguish candidates affected by different jumps.
We explicitly include multiple-jump profiles and random combinations of
smooth and discontinuous components, together with waves, pulses, and
profiles containing corners and steep edges. Their numerical evolution
exposes the network to changing combinations of these features, connecting
the training data to the wider stencils used by \mbox{WENO5-SR} and \mbox{WENO7-SR}.

{Normal and transverse reconstructions repeatedly evaluate
substencil smoothness, making inference cost important in multidimensional
finite-volume schemes. Huang et~al.~\cite{Huang2026ROUND} used the behavior
of \mbox{WENO3-NN} on a normalized-variable diagram to design a lower-cost
explicit ROUND reconstruction. Neural networks that predict third-order
WENO weights use 105 to 658 trainable
parameters~\cite{Bezgin2022WENO3NN,Park2025WENO3SNN,Park2025WENO3CADNN,Shahane2024RationalWENO}.
At fifth order, \mbox{WENO5-NN} uses 1011 parameters to predict the
nonlinear weights~\cite{Nogueira2024WENO5NN}, and \mbox{WENO5-JS-NN} and
\mbox{WENO5-Z-NN} each use 2103 to correct the weights of the corresponding
classical scheme~\cite{zhou2025datadrivenoptimizedhighorderweno}. Our
networks predict relative substencil nonsmoothness with 189 trainable
parameters for \mbox{WENO5-SR} and 908 for \mbox{WENO7-SR}. We embed the
networks in NVIDIA Warp finite-volume kernels and compare the accuracy and
runtime of the double-precision flow solver with FP32 and FP64 \mbox{WENO5-SR}
inference.}

The numerical results cover one-dimensional scalar advection
and Euler problems in one, two, and three dimensions. We train each model
only on scalar advection and keep its parameters fixed in the Euler
calculations. Compared with \mbox{WENO-JS} and \mbox{WENO-Z} of the same
order, our schemes give smaller $L_1$ errors after five advection periods
for the composite profile and resolve secondary vortices more clearly along
the slip line in double Mach reflection. In the two- and three-dimensional
shock--bubble tests, the density profiles obtained with SR and \mbox{SR-C}
also agree more closely with the fine-grid reference solution on most cuts.

The remainder of the paper is organized as follows.
Section~\ref{sect:governing_equations_ader_tr} presents the governing
equations and finite-volume reconstruction.
{\hypersetup{linkcolor=black}Section~\ref{sec:weno_sr_gpu}
presents \mbox{WENO-SR} and its centered variant \mbox{SR-C}, and describes
end-to-end training and GPU implementation.
Section~\ref{sec:numerical_results} reports the numerical results and
compares computational costs. Section~\ref{sec:conclusions} summarizes the
main findings and discusses future work.}

\section{Governing Equations and Numerical Methods}
\label{sect:governing_equations_ader_tr}

\subsection[Governing equations]{{Governing equations}}
\label{governing_equcation}

{We use the one-dimensional linear advection equation}
{
\begin{equation}
    u_t+a\,u_x=0,
    \label{eq:training_advection}
\end{equation}
}
{with constant speed $a$ for network training and for the scalar advection tests.}

{We then apply the trained networks to the compressible Euler equations.
In three dimensions, these equations take the conservative form}
\begin{equation}
\frac{\partial \mathbf{U}}{\partial t}
+\frac{\partial \mathbf{F}}{\partial x}
+\frac{\partial \mathbf{G}}{\partial y}
+\frac{\partial \mathbf{H}}{\partial z}
=\mathbf{0},
\qquad \mathbf{x}\in\Omega\subset\mathbb{R}^{3},\ t>0.
\label{eq:euler_cons}
\end{equation}
{The one- and two-dimensional Euler equations follow by retaining
only the momentum equations and flux derivatives associated with the
corresponding spatial directions.}

The vector of conserved variables {in \autoref{eq:euler_cons}} is
\begin{equation}
\label{eq:conserved}
\mathbf{U}=(\rho,\rho u,\rho v,\rho w,E)^{\top},
\end{equation}
where $\rho$ is the density, $(u,v,w)^{\top}$ is the velocity vector, and $E$
is the total energy per unit volume. {The columns of the inviscid flux
tensor $\mathcal{F}(\mathbf{U})=(\mathbf{F},\mathbf{G},\mathbf{H})$ are the
Cartesian flux vectors}
\begin{equation}
\label{eq:euler_flux}
\mathbf{F}=\begin{bmatrix}
\rho u\\
\rho u^{2}+p\\
\rho u v\\
\rho u w\\
u(E+p)
\end{bmatrix},
\qquad
\mathbf{G}=\begin{bmatrix}
\rho v\\
\rho u v\\
\rho v^{2}+p\\
\rho v w\\
v(E+p)
\end{bmatrix},
\qquad
\mathbf{H}=\begin{bmatrix}
\rho w\\
\rho u w\\
\rho v w\\
\rho w^{2}+p\\
w(E+p)
\end{bmatrix}.
\end{equation}
{The ideal-gas equation of state gives the pressure $p$ as}
\begin{equation}
\label{eq:eos}
p = (\gamma-1)\rho e
= (\gamma-1)\left(E-\tfrac{1}{2}\rho \lVert \mathbf{u}\rVert^2\right),
\end{equation}
where $e$ is the specific internal energy,
$\mathbf{u}=(u,v,w)^{\top}$, $\lVert\mathbf{u}\rVert$ is the Cartesian norm of
the velocity, and $\gamma>1$ is the ratio of specific heats. The sound speed {is}
\begin{equation}
\label{eq:sound_speed}
c = \sqrt{\gamma p/\rho}.
\end{equation}

\subsection[Finite-volume WENO reconstruction]{{Finite-volume WENO reconstruction}}
\label{subsec:WENO}

{Let $\bar v_i$ denote the cell average of a scalar quantity $v$ on a uniform
one-dimensional mesh. For scalar advection, $v$ is the transported variable.
For the Euler equations, the same reconstruction applies to a conserved
component or a local characteristic component. The cells and averages are}
\begin{equation}
    I_i=\left[x_{i-\frac12},x_{i+\frac12}\right],
    \qquad
    \bar v_i=\frac{1}{\Delta x}\int_{I_i}v(x)\,\mathrm{d}x .
\end{equation}
{The finite-volume WENO reconstruction of formal order $2K-1$~\cite{Shu2009}
uses $K$ substencils. Numbered from left to right, they are}
{
\begin{equation}
    S_k(i)=\{I_{i-K+1+k},\ldots,I_{i+k}\},
    \qquad k=0,\ldots,K-1.
    \label{eq:weno_candidate_stencils}
\end{equation}
}
{Their union is the full stencil}
\begin{equation}
    S^{\mathrm{opt}}(i)
    =
    \left\{I_{i-K+1},\ldots,I_{i+K-1}\right\}.
    \label{eq:weno_optimal_stencil}
\end{equation}
{The candidate polynomial $\mathcal P_{i,k}\in\mathbb P_{K-1}$ on $S_k(i)$
matches the cell averages on that substencil,}
{
\begin{equation}
    \frac{1}{\Delta x}\int_{I_m}\mathcal P_{i,k}(x)\,\mathrm{d}x
    =\bar v_m,\qquad m=i-K+1+k,\ldots,i+k.
    \label{eq:weno_candidate_poly}
\end{equation}
}
{At a reconstruction point $\xi\in I_i$, the candidate value
$\mathcal P_{i,k}(\xi)$ is $K$th-order accurate if $v$ is smooth on $S_k(i)$.}

Let $\mathcal P_{\mathrm{opt}}\in\mathbb P_{2K-2}$ be the polynomial whose cell averages agree with $\bar v_m$ on all cells of $S^{\mathrm{opt}}(i)$. {The optimal linear weights $d_{i,k}(\xi)$, or simply the linear weights, satisfy}
{
\begin{equation}
    \mathcal P_{\mathrm{opt}}(\xi)
      =\sum_{k=0}^{K-1}d_{i,k}(\xi)\mathcal P_{i,k}(\xi),
    \qquad \sum_{k=0}^{K-1}d_{i,k}(\xi)=1.
    \label{eq:weno_linear_embedding}
\end{equation}
}
{At each reconstruction point considered here, the optimal linear combination
of the candidate values equals $\mathcal P_{\mathrm{opt}}(\xi)$ for arbitrary
cell averages. If $v$ is smooth on the full stencil,
$\mathcal P_{\mathrm{opt}}(\xi)$ approximates $v(\xi)$ with error
$O(\Delta x^{2K-1})$.}

To avoid using substencils that cross discontinuities, the linear weights are replaced by nonlinear weights.  Following the Jiang--Shu construction \cite{JIANG1996202}, the smoothness indicator of {$S_k(i)$} is
{
\begin{equation}
    \beta_{i,k}=\sum_{\nu=1}^{K-1}\Delta x^{2\nu-1}
      \int_{I_i}\left(\frac{\mathrm d^\nu}{\mathrm dx^\nu}
                        \mathcal P_{i,k}(x)\right)^2\mathrm dx,
    \qquad k=0,\ldots,K-1.
    \label{eq:weno_js_indicator}
\end{equation}
}
The nonlinear weights are then
{
\begin{equation}
    \alpha_{i,k}(\xi)=\frac{d_{i,k}(\xi)}{(\varepsilon+\beta_{i,k})^2},
    \qquad
    \omega_{i,k}(\xi)=\frac{\alpha_{i,k}(\xi)}
      {\displaystyle\sum_{m=0}^{K-1}\alpha_{i,m}(\xi)},
    \qquad k=0,\ldots,K-1,
    \label{eq:weno_nonlinear_weights}
\end{equation}
}
where $\varepsilon>0$ prevents division by zero. {A substencil that
crosses a discontinuity typically has a large smoothness indicator, which
reduces its contribution to the reconstruction. In smooth regions, the
nonlinear weights should be sufficiently close to the optimal linear weights.
A sufficient condition for $(2K-1)$th-order pointwise reconstruction is
$\omega_{i,k}(\xi)-d_{i,k}(\xi)=O(\Delta x^{K-1})$ for all $k$~\cite{JIANG1996202}.}

{It follows from \autoref{eq:weno_nonlinear_weights} that equal
smoothness indicators yield the optimal linear weights exactly, as the common
factor cancels upon normalization. At smooth noncritical points, the relative
differences between the indicators are $O(\Delta x^{K-1})$~\cite{CraveroSempliceVisconti2019},
satisfying the above accuracy requirement. Near smooth critical points, these
differences may decay more slowly under mesh refinement. The regularizing
effect of $\varepsilon$ then becomes particularly important. Once all
smoothness indicators are small compared with $\varepsilon$, the nonlinear
weights approach their optimal linear values even if relative differences
between the indicators persist~\cite{DonBorges2013,Henrick2005MappedWENO,CraveroSemplice2016}.}

{For a full stencil centered on $I_i$, define the one-dimensional reconstruction
operator by}
{
\begin{equation}
    \mathcal R_i[\bar v](\xi)
      =\sum_{k=0}^{K-1}\omega_{i,k}(\xi)\mathcal P_{i,k}(\xi).
    \label{eq:weno_reconstruction_operator}
\end{equation}
}
{At $x_{i+1/2}$, the left and right states are evaluated at the same
physical point using the full stencils centered on $I_i$ and $I_{i+1}$,
respectively.}
{
\begin{equation}
    v^-_{i+1/2}=\mathcal R_i[\bar v](x_{i+1/2}),
    \qquad
    v^+_{i+1/2}=\mathcal R_{i+1}[\bar v](x_{i+1/2}).
    \label{eq:weno_interface_traces}
\end{equation}
}
For systems of conservation laws, the scalar reconstruction above is applied componentwise or, more commonly for compressible flows with shocks, in local characteristic variables.  The reconstructed characteristic states are then transformed back to conservative variables and supplied to a Riemann solver.

In multiple space dimensions, a finite-volume method requires surface-averaged numerical fluxes.  Hence the reconstructed states must be available at Gaussian quadrature points on each cell face, not only at the face center.  {Let $\eta_g$ and $\lambda_g$, $g=1,\ldots,N_q$, denote the
Gauss--Legendre nodes and quadrature weights on $[-1/2,1/2]$.} For an $x$-normal face in three dimensions,  the quadrature points are
\begin{equation}
    \mathbf x_{{gh}}^{\,x}
    =
    \left(
        x_{i+\frac12},
        y_j+\eta_{{g}}\Delta y,
        z_\ell+\eta_{{h}}\Delta z
    \right),
    \qquad
    {g,h}=1,\ldots,N_q .
    \label{eq:weno_face_gauss_points}
\end{equation}
The corresponding face-averaged flux is approximated by
\begin{equation}
    \widehat{\mathbf F}_{i+\frac12,j,\ell}
    =
    \sum_{{g}=1}^{N_q}
    \sum_{{h}=1}^{N_q}
    \lambda_{{g}}\lambda_{{h}}\,
    {\widehat{\mathbf f}_x}
    \left(
        \mathbf U^{-}_{i+\frac12,j,{g},\ell,{h}},
        \mathbf U^{+}_{i+\frac12,j,{g},\ell,{h}}
    \right),
    \label{eq:weno_multidim_flux_x}
\end{equation}
where ${\widehat{\mathbf f}_x}$ is the {pointwise} numerical flux in the $x$ direction.  The fluxes $\widehat{\mathbf G}$ and $\widehat{\mathbf H}$ are obtained by cyclic permutation of the coordinate directions.  In two dimensions, the summation over {$h$} and the reconstruction in the $z$ direction are omitted.

The point values in {\autoref{eq:weno_multidim_flux_x}} are obtained by a dimension-by-dimension WENO reconstruction~\cite{Titarev2004}.  For the $x$-normal face, one first reconstructs in the normal direction and then in the tangential directions:
\begin{align}
    \overline{\mathbf U}^{\,x,\pm}_{i+\frac12,j,\ell}
    &=
    \mathcal R_x^{\pm}
    \left(
        \left\{\overline{\mathbf U}_{m,j,\ell}\right\}_{m}
    \right)
    \left(x_{i+\frac12}\right),
    \label{eq:weno_dim_x}
    \\[2mm]
    \overline{\mathbf U}^{\,xy,\pm}_{i+\frac12,j,{g},\ell}
    &=
    \mathcal R_y
    \left(
        \left\{\overline{\mathbf U}^{\,x,\pm}_{i+\frac12,m,\ell}\right\}_{m}
    \right)
    \left(y_j+\eta_{{g}}\Delta y\right),
    \label{eq:weno_dim_y}
    \\[2mm]
    \mathbf U^{\pm}_{i+\frac12,j,{g},\ell,{h}}
    &=
    \mathcal R_z
    \left(
        \left\{\overline{\mathbf U}^{\,xy,\pm}_{i+\frac12,j,{g},m}\right\}_{m}
    \right)
    \left(z_\ell+\eta_{{h}}\Delta z\right).
    \label{eq:weno_dim_z}
\end{align}
{The operators $\mathcal R_x$, $\mathcal R_y$ and $\mathcal R_z$ apply the
one-dimensional reconstruction in \autoref{eq:weno_reconstruction_operator}
along $x$, $y$ and $z$, respectively. An overbar denotes averaging over the
remaining directions. After the normal reconstruction in
\mbox{\autoref{eq:weno_dim_x}}, the states remain averaged over $y$ and $z$.
After \autoref{eq:weno_dim_y}, only the average over $z$ remains.
The normal reconstruction uses the optimal linear weights for the cell
interface, and each transverse reconstruction uses those for its Gaussian
quadrature point. For a fixed set of one-dimensional input averages on a
given mesh, the Jiang--Shu indicators are independent of the reconstruction
point and can be reused at every point reconstructed from those data.}

{
\subsection{Numerical flux and time integration}
\label{subsec:flux_time}

For scalar advection, the upwind numerical flux is
$\widehat f^{\,\mathrm{up}}(u^-,u^+)=a^+u^-+a^-u^+$, with
$a^+=\max(a,0)$ and $a^-=\min(a,0)$. For the Euler equations we use
the HLLC solver~\cite{Toro1994} unless otherwise stated.

Let $Y_0=\bar{\mathbf U}^{\,n}$ denote the cell averages at the start of a
time step, and write $L_j=\mathcal L_h(Y_j)$ for the finite-volume spatial
residual at stage $j$. WENO5 uses the three-stage, third-order strong-stability-preserving
Runge--Kutta method (SSPRK3)~\cite{GottliebShu},
\begin{equation}
    \begin{aligned}
        Y_1 &= Y_0+\Delta t\,L_0,\\
        Y_2 &= \tfrac34 Y_0+\tfrac14\bigl(Y_1+\Delta t\,L_1\bigr),\\
        \bar{\mathbf U}^{\,n+1}
            &= \tfrac13 Y_0+\tfrac23\bigl(Y_2+\Delta t\,L_2\bigr).
    \end{aligned}
    \label{eq:fv_ssprk3}
\end{equation}
\par\Needspace{4\baselineskip}
WENO7 uses the four-stage, fourth-order method with downwind differencing
(SSPRK4)~\cite{GottliebShu}. Write
$\widetilde L_j=\widetilde{\mathcal L}_h(Y_j)$ for the residual formed by
reversing the upwind direction in the numerical flux~\cite{RuuthSpiteri2004}. This exchanges
the two reconstructed states supplied to the flux and leaves the flux
difference in the finite-volume update in its original orientation.
\par\Needspace{9\baselineskip}
Only $Y_0$ and $Y_1$ require a downwind residual. The stages are
\begin{equation}
    \begin{aligned}
        Y_1 &= Y_0+\tfrac12\Delta t\,L_0,\\
        Y_2 &= \frac{649}{1600}Y_0+\frac{951}{1600}Y_1
             +\Delta t\left(\frac{5000}{7873}L_1
                           -\frac{10890423}{25193600}\widetilde L_0\right),\\
        Y_3 &= \frac{53989}{2500000}Y_0+\frac{4806213}{20000000}Y_1
             +\frac{23619}{32000}Y_2\\
            &\quad+\Delta t\left(\frac{7873}{10000}L_2
                          -\frac{102261}{5000000}\widetilde L_0
                          -\frac{5121}{20000}\widetilde L_1\right),\\
        \bar{\mathbf U}^{\,n+1}
            &= \frac15 Y_0+\frac{6127}{30000}Y_1+\frac{7873}{30000}Y_2
             +\frac13 Y_3
             +\Delta t\left(\frac1{10}L_0+\frac16 L_1+\frac16 L_3\right).
    \end{aligned}
    \label{eq:fv_downwind_rk4}
\end{equation}
}

\begingroup
\setlength{\parskip}{6pt plus 1pt minus 1pt}
\setlength{\abovedisplayskip}{10.5pt plus 2pt minus 2pt}
\setlength{\belowdisplayskip}{10.5pt plus 2pt minus 2pt}
\setlength{\intextsep}{10pt plus 2pt minus 2pt}
\section[WENO-SR Reconstruction, Training and GPU Implementation]{{WENO-SR Reconstruction, Training and GPU Implementation}}
\label{sec:weno_sr_gpu}

{Section~\ref{subsec:weno_sr} presents
the \mbox{WENO-SR} reconstruction and its centered variant, \mbox{WENO-SR-C}.
Section~\ref{subsec:joint_training} describes how we train the networks
end to end using finite-volume solution trajectories, and
Section~\ref{subsec:gpu_inference} details the GPU implementation of the
reconstruction.}

\subsection{Finite-volume WENO-SR reconstruction}
\label{subsec:weno_sr}

{\mbox{WENO-SR} retains the candidate
polynomials and optimal linear weights of the classical WENO reconstruction
described in Section~\ref{subsec:WENO}. A neural network learns the relative
nonsmoothness of the $K$ substencils. From its predictions, we construct a
single set of effective smoothness indicators shared by all reconstruction
points on a given stencil. At each cell interface or Gaussian quadrature
point, these indicators are combined with the corresponding optimal linear
weights to obtain the nonlinear weights. For brevity, we omit the cell
index $i$ from the weights, smoothness indicators and candidate polynomials
in what follows.}

\paragraph{\normalfont\bfseries Network inputs and outputs}

{Consider the full stencil $S^{\mathrm{opt}}(i)$ centered on cell
$I_i$. Arranging the cell averages from left to right gives the stencil vector}
\begin{equation}
    q
    =
    \left(q_0,q_1,\ldots,q_{2K-2}\right)^{\top},
    \qquad
    q_j=\bar v_{i-K+1+j},
    \quad j=0,\ldots,2K-2,
    \label{eq:learned_weno_stencil}
\end{equation}
where $\bar v_m$ denotes the corresponding scalar cell average.
{With this ordering, substencil $S_k(i)$ contains the entries
$q_k,\ldots,q_{k+K-1}$ of the full-stencil vector.}

{Following Nogueira
et~al.~\cite{Nogueira2024WENO5NN}, we use absolute differences to compare
the variation across substencils and a Jameson-type detector to measure
local changes in slope. For both the fifth- and seventh-order
reconstructions, we first express the Jiang--Shu smoothness indicator
in \autoref{eq:weno_js_indicator} as a weighted sum of squares,}
\begin{equation}
    \beta_k^{\mathrm{JS}}
    =
    \sum_{m=1}^{K-1}
    c_m D_{k,m}^{\,2},
    \qquad
    k=0,\ldots,K-1,
    \label{eq:js_mode_decomposition}
\end{equation}
\par\Needspace{14\baselineskip}
{where $D_{k,m}$ is a linear combination
of the cell averages on $S_k(i)$. Table~\ref{tab:sr_differences} lists
its coefficients and the weights $c_m$. Replacing $D_{k,m}^2$ by $|D_{k,m}|$
in \autoref{eq:js_mode_decomposition} gives the $L^1$-type indicator}
\begin{equation}
    \delta_k
    =
    \sum_{m=1}^{K-1}
    c_m |D_{k,m}|,
    \qquad
    k=0,\ldots,K-1.
    \label{eq:learned_badness_delta}
\end{equation}

\begin{table}[H]
    \centering
    \small
    \setlength{\tabcolsep}{5pt}
    \renewcommand{\arraystretch}{1.10}
    \begin{tabular}{@{}ccccccc@{}}
        \toprule
        $K$ & $m$ & $c_m$ & $k=0$ & $k=1$ & $k=2$ & $k=3$ \\
        \midrule
        \multirow{2}{*}{$3$} & $1$ & $1/4$ & $(1,-4,3)$ & $(1,0,-1)$ & $(3,-4,1)$ & --- \\
        & $2$ & $13/12$ & $(1,-2,1)$ & $(1,-2,1)$ & $(1,-2,1)$ & --- \\
        \midrule
        \multirow{3}{*}{$4$} & $1$ & $1/36$ & $(-2,9,-18,11)$ & $(1,-6,3,2)$ & $(-2,-3,6,-1)$ & $(-11,18,-9,2)$ \\
        & $2$ & $13/12$ & $(-1,4,-5,2)$ & $(0,1,-2,1)$ & $(1,-2,1,0)$ & $(2,-5,4,-1)$ \\
        & $3$ & $781/720$ & $(-1,3,-3,1)$ & $(-1,3,-3,1)$ & $(-1,3,-3,1)$ & $(-1,3,-3,1)$ \\
        \bottomrule
    \end{tabular}
    \caption{Weights $c_m$ and coefficients of the differences $D_{k,m}$ in
    \autoref{eq:js_mode_decomposition} and \autoref{eq:learned_badness_delta}.
    Each tuple lists the coefficients of $q_k,\ldots,q_{k+K-1}$ in that order.
    For $K=3$, the entry $(1,0,-1)$ thus gives $D_{1,1}=q_1-q_3$.}
    \label{tab:sr_differences}
\end{table}

{The indicator $\delta_k$ is homogeneous of degree one in the
data. Scaling all differences on $S_k(i)$ by a factor $r>0$ multiplies
$\delta_k$ by $r$ and $\beta_k^{\mathrm{JS}}$ by $r^2$. When the variation
differs substantially across substencils, this linear dependence on
amplitude can reduce the dynamic range of the normalized inputs and help
preserve the contribution of smaller inputs during single-precision
inference. We normalize the indicators over the $K$ substencils by setting}
\begin{equation}
    \delta_{\max}
    =
    \max_{0\leq k\leq K-1}\delta_k,
    \qquad
    \widehat{\delta}_k
    =
    \frac{\delta_k}{\max(\delta_{\max},\varepsilon_\delta)}.
    \label{eq:learned_badness_normalization}
\end{equation}
{Here $\varepsilon_\delta=10^{-15}$. The normalized indicators
lie in $[0,1]$. Smaller values of $\widehat{\delta}_k$ indicate less
variation on the corresponding substencils.}

{To measure changes in slope, we evaluate the Jameson-type
detector on each set of three consecutive cells in the full stencil.
We define the first and second forward differences}
\begin{equation}
    \Delta q_j=q_{j+1}-q_j,
    \qquad
    \Delta^2 q_j=\Delta q_{j+1}-\Delta q_j,
    \label{eq:forward_differences}
\end{equation}
{and take the maximum detector value over the stencil,
\begin{equation}
    \gamma_s
    =
    \max_{0\leq j\leq 2K-4}
    \frac{|\Delta^2 q_j|}
    {|\Delta q_j|+|\Delta q_{j+1}|+\varepsilon_\gamma}.
    \label{eq:generic_gamma_s}
\end{equation}
where $\varepsilon_\gamma=10^{-15}$. The detector vanishes for affine
data and can approach unity both near discontinuities and at smooth
extrema.}

{Neither the normalized indicators
nor the slope detector directly measures the amplitude of the variation
over the full stencil. As Nogueira et~al.~\cite{Nogueira2024WENO5NN} observed,
even variations near the round-off level can yield normalized indicators
of order unity. We therefore measure $\delta_{\max}$ relative to a local
reference scale $q_{\mathrm{scale}}$ by setting}
\begin{equation}
    q_{\mathrm{scale}}
    =
    \max\left(|q_0|,\ldots,|q_{2K-2}|,1\right),
    \qquad
    {A_{\mathrm{rel}}}
    =
    \max\left(
    \frac{\delta_{\max}}{q_{\mathrm{scale}}},
    10^{-30}
    \right),
    \label{eq:scale_eta}
\end{equation}
{and apply a logarithmic transformation to $A_{\mathrm{rel}}$
to obtain the scale feature $s$,}
\begin{equation}
    s
    =
    \mathrm{clip}
    \left(
    \frac{\log_{10}{A_{\mathrm{rel}}}+\kappa_s}{\kappa_s},
    0,
    1
    \right).
    \label{eq:scale_feature}
\end{equation}
{Here $\mathrm{clip}(\cdot,0,1)$ restricts its argument to
$[0,1]$, and $\kappa_s$ sets the range $10^{-\kappa_s}\leq A_{\mathrm{rel}}\leq 1$
mapped onto this interval. Small values of $s$ indicate weak variation
relative to $q_{\mathrm{scale}}$.}

{Combining the $K$ normalized substencil indicators with
the maximum detector value $\gamma_s$ and the scale feature $s$ gives
the network input vector
\begin{equation}
    \mathbf z
    =
    \left(
    \widehat{\delta}_0,\ldots,\widehat{\delta}_{K-1},
    \gamma_s,
    s
    \right)^{\top}
    \in \mathbb R^{K+2}.
    \label{eq:learned_weno_input}
\end{equation}
}
\Needspace{7\baselineskip}
{A fully connected multilayer perceptron maps these $K+2$
inputs to $K$ raw outputs, one for each substencil,}
\begin{equation}
    \mathcal N_\theta:
    \mathbb R^{K+2}
    \longrightarrow
    \mathbb R^{K},
    \qquad
    \mathbf a=\mathcal N_\theta(\mathbf z),
    \label{eq:mlp_map}
\end{equation}
where $\theta$ collects the trainable weights and biases. The network has
three hidden layers and an affine output layer. Each hidden layer uses the
Swish activation function~\cite{Ramachandran2018Swish}
\begin{equation}
    \phi(x)=x\sigma(x),
    \qquad
    \sigma(x)=\frac{1}{1+\exp(-x)}.
    \label{eq:swish_activation}
\end{equation}

{To limit the amplification of output differences by softmax,
we first bound the logits,}
\begin{equation}
    \widetilde a_k
    =
    6\tanh\left(\frac{a_k}{6}\right),
    \qquad
    k=0,\ldots,K-1,
    \label{eq:bounded_network_logits}
\end{equation}
{and then apply softmax to obtain the predicted relative
nonsmoothness of the substencils,}
\begin{equation}
    \boldsymbol{\mu}_\theta(\mathbf z)
    =
    \mathrm{softmax}(\widetilde{\mathbf a}),
    \qquad
    \mu_{\theta,k}(\mathbf z)
    =
    \frac{\exp(\widetilde a_k)}
    {\displaystyle\sum_{\ell=0}^{K-1}\exp(\widetilde a_\ell)}.
    \label{eq:badness_ratio_softmax}
\end{equation}
{The components of
$\boldsymbol{\mu}_\theta$ are positive and sum to unity. A larger
$\mu_{\theta,k}$ indicates a less smooth substencil $S_k(i)$.
The transformation in \autoref{eq:bounded_network_logits} preserves
the ordering of the raw outputs and restricts each logit to $(-6,6)$.
For any two substencils, \autoref{eq:badness_ratio_softmax} therefore gives
\[
    \frac{\mu_{\theta,k}}{\mu_{\theta,\ell}}
    =\exp(\widetilde a_k-\widetilde a_\ell)
    <e^{12}\approx 1.6\times 10^5.
\]
}

{Figure~\ref{fig:learned_weno_architecture}(a)
illustrates the mapping from the input features $\mathbf z$ to the
predictions $\boldsymbol{\mu}_\theta(\mathbf z)$.
Table~\ref{tab:network_architectures} compares the two WENO-SR networks
with \mbox{WENO3-NN} and \mbox{WENO5-NN}. \mbox{WENO5-SR} and \mbox{WENO7-SR}
have 189 and 908 trainable parameters, respectively. \mbox{WENO5-SR}
uses 81.3\% fewer parameters than \mbox{WENO5-NN}~\cite{Nogueira2024WENO5NN}.}

\begin{table}[!ht]
    \centering
    \small
    \setlength{\tabcolsep}{3pt}
    \renewcommand{\arraystretch}{1.12}
    \begin{tabular*}{\linewidth}{@{\extracolsep{\fill}}lcrl>{}l@{}}
        \toprule
        Model & Layer widths & Parameters & Learned output & Applies to \\
        \midrule
        WENO3-NN~\cite{Bezgin2022WENO3NN}
        & $4\to16\to16\to16\to2$ & 658 & Nonlinear weights & Cell interface \\
        WENO5-NN~\cite{Nogueira2024WENO5NN}
        & $4\to32\to16\to16\to3$ & 1011 & Nonlinear weights & Cell interface \\
        \addlinespace[3pt]
        WENO5-SR & $5\to10\to6\to6\to3$ & 189 & Relative nonsmoothness & All reconstruction points \\
        WENO7-SR & $6\to24\to16\to16\to4$ & 908 & Relative nonsmoothness & All reconstruction points \\
        \bottomrule
    \end{tabular*}
    \caption{Network architectures and trainable parameter counts. Layer
    widths include the input, three hidden layers, and the output; parameter
    counts include all affine weights and biases. {The last
    column indicates where the same prediction can be used for a given stencil.}}
    \label{tab:network_architectures}
\end{table}

\paragraph{\normalfont\bfseries Reflection symmetry}

Substencil smoothness should be independent of stencil
orientation. {Reversing the stencil should therefore reverse the
order of the predicted relative nonsmoothness values.} A standard MLP does not enforce this
relation. Park et al.~\cite{Park2025WENO3CADNN} introduced a
symmetric-balancing term into the training loss of \mbox{WENO3-CADNN}
to promote reflection symmetry in the predicted nonlinear weights.
We enforce reflection symmetry directly through a shared-parameter
construction.

Reflecting the stencil, $q_j\mapsto q_{2K-2-j}$, exchanges substencils $k$ and $K-1-k$.
We define the input and output reflection operators by
\begin{equation}
    P_z\mathbf z
    =
    \left(
    \widehat{\delta}_{K-1},\ldots,\widehat{\delta}_0,\gamma_s,s
    \right)^{\top},
    \qquad
    (P_\mu\boldsymbol{\mu})_k=\mu_{K-1-k},
    \quad k=0,\ldots,K-1.
    \label{eq:reflection_permutations}
\end{equation}
The features $\gamma_s$ and $s$ are invariant under stencil reflection.

Using shared parameters $\theta$ for both orientations, we form the average
shown in Figure~\ref{fig:learned_weno_architecture}(b):
\begin{equation}
    \boldsymbol{\mu}^{\mathrm{sym}}_\theta(\mathbf z)
    =
    \frac{1}{2}
    \left[
      \boldsymbol{\mu}_\theta(\mathbf z)
      +P_\mu\boldsymbol{\mu}_\theta(P_z\mathbf z)
    \right].
    \label{eq:reflection_symmetric_ratio}
\end{equation}
Here $P_\mu$ reorders the reflected prediction to match the original
substencil indices.

Since $P_z^2=I_{K+2}$ and $P_\mu^2=I_K$, the resulting map is reflection
equivariant:
\begin{equation}
    \boldsymbol{\mu}^{\mathrm{sym}}_\theta(P_z\mathbf z)
    =
    P_\mu\boldsymbol{\mu}^{\mathrm{sym}}_\theta(\mathbf z).
    \label{eq:reflection_equivariance}
\end{equation}
This identity holds for every input $\mathbf z$ and every parameter set
$\theta$. Reflection equivariance is therefore guaranteed by construction
to machine precision, independently of training.

\paragraph{\normalfont\bfseries Shared reconstruction at multiple locations}

{We rescale the reflection-averaged predictions to obtain the
effective smoothness indicators}
\begin{equation}
    \widetilde{\beta}_k
    =
    K\mu^{\mathrm{sym}}_{\theta,k}(\mathbf z),
    \qquad
    k=0,\ldots,K-1.
    \label{eq:effective_badness}
\end{equation}
{The factor $K$ gives the effective smoothness indicators a unit
mean, providing a common reference scale for different reconstruction
orders while preserving their relative magnitudes.}
{In contrast to
\mbox{WENO-DS}~\cite{Kossaczka2021WENODS,Kossaczka2024WENODS}, which
multiplies the Jiang--Shu indicators by factors predicted by a neural
network, \mbox{WENO-SR} uses the rescaled network predictions in
\autoref{eq:effective_badness} directly as its effective smoothness indicators.}
{Using the one-dimensional operator of
\autoref{eq:weno_reconstruction_operator} with these indicators, we
write the nonlinear weights and reconstructed value at $\xi$ as}
\begin{gather}
    \alpha_k(\xi)
    =
    \frac{d_k(\xi)}
    {(\widetilde{\beta}_k+\varepsilon_\beta)^2},
    \qquad
    \omega_k(\xi)
    =
    \frac{\alpha_k(\xi)}
    {\displaystyle\sum_{{m}=0}^{K-1}\alpha_{{m}}(\xi)},
    \label{eq:learned_weno_weights}
    \\
    {\mathcal R_i^{\mathrm{SR}}[q](\xi)}
    =
    \sum_{k=0}^{K-1}\omega_k(\xi)\mathcal P_k(\xi),
    \label{eq:learned_weno_reconstruction}
\end{gather}
where $\varepsilon_\beta=10^{-12}$.
As shown in Figure~\ref{fig:learned_weno_architecture}(c),
the same indicators are used at interfaces and Gaussian quadrature points,
{with the dependence on the reconstruction point carried by} $d_k(\xi)$ and $\mathcal P_k(\xi)$.

\paragraph[Centered variant and formal order]{\normalfont\bfseries Centered variant and formal order}

{In \mbox{WENO-SR}, equal effective
smoothness indicators yield the optimal linear weights in
\autoref{eq:learned_weno_weights}. However, equal input indicators do not
necessarily produce equal network outputs. To ensure recovery of the optimal
linear weights in the smooth limit, we introduce a centered variant,
\mbox{WENO-SR-C}, which regularizes the substencil inputs and centers the
bounded logits at a smooth reference state. For the $L^1$-type indicators
$\delta_k$ in \autoref{eq:learned_badness_delta}, we define}
\begin{equation}
    \widehat\delta_k^{\mathrm C}
    =\frac{\delta_k+\varepsilon_{\mathrm C}q_{\mathrm{scale}}}
    {\delta_{\max}+\varepsilon_{\mathrm C}q_{\mathrm{scale}}},
    \qquad \varepsilon_{\mathrm C}=10^{-3},
    \label{eq:centre_features}
\end{equation}
{where $q_{\mathrm{scale}}$ is the local scale defined in
\autoref{eq:scale_eta}. All normalized indicators approach
unity as $\delta_{\max}/(\varepsilon_{\mathrm C}q_{\mathrm{scale}})$ tends to zero.
When $\max_j|q_j|\le 1$, the floor $q_{\mathrm{scale}}=1$ gives a fixed
regularization amplitude of $10^{-3}$ in the numerical units of the
reconstructed variable.} {The network architecture and the
features $\gamma_s$ and $s$ remain unchanged.}

\par\endgroup
\begingroup
\setlength{\parskip}{3.5pt plus 1pt minus 1pt}
\setlength{\abovedisplayskip}{7pt plus 2pt minus 2pt}
\setlength{\belowdisplayskip}{7pt plus 2pt minus 2pt}
\setlength{\intextsep}{7pt plus 2pt minus 2pt}
\par\Needspace{29\baselineskip}
To recover the optimal linear weights at this input limit,
we {center} the bounded logits as shown in
Figure~\ref{fig:learned_weno_architecture}(d). With
$\mathbf z^{\mathrm C}=(\widehat\delta_0^{\mathrm C},\ldots,
\widehat\delta_{K-1}^{\mathrm C},\gamma_s,s)^\top$, we define the reference input
$\mathbf z^{\mathrm{eq}}=(1,\ldots,1,\gamma_s,s)^\top$ and subtract its bounded
logits before applying softmax:
\begin{equation}
    \boldsymbol\mu_\theta^{\mathrm C}(\mathbf z^{\mathrm C})
    =\mathrm{softmax}\!\left[
      \widetilde{\mathbf a}_\theta(\mathbf z^{\mathrm C})
      -\widetilde{\mathbf a}_\theta(\mathbf z^{\mathrm{eq}})
    \right].
    \label{eq:centre_ratio}
\end{equation}
Here $\widetilde{\mathbf a}_\theta(\cdot)$ denotes the bounded-logit map in
{\autoref{eq:bounded_network_logits}}. Applying the reflection average in
{\autoref{eq:reflection_symmetric_ratio}} gives
$\boldsymbol\mu_\theta^{\mathrm{C,sym}}$, which is used in
{\autoref{eq:effective_badness} through \autoref{eq:learned_weno_reconstruction}}.
{At $\mathbf z^{\mathrm C}=\mathbf z^{\mathrm{eq}}$, all centered
logits in \autoref{eq:centre_ratio} vanish. Thus
$\mu_{\theta,k}^{\mathrm{C,sym}}=1/K$, the effective smoothness indicators are equal,
and the reconstruction exactly recovers the optimal linear weights $d_k(\xi)$
at each reconstruction point.}

\begin{figure}[H]
    \centering
    \includegraphics[width=\textwidth]{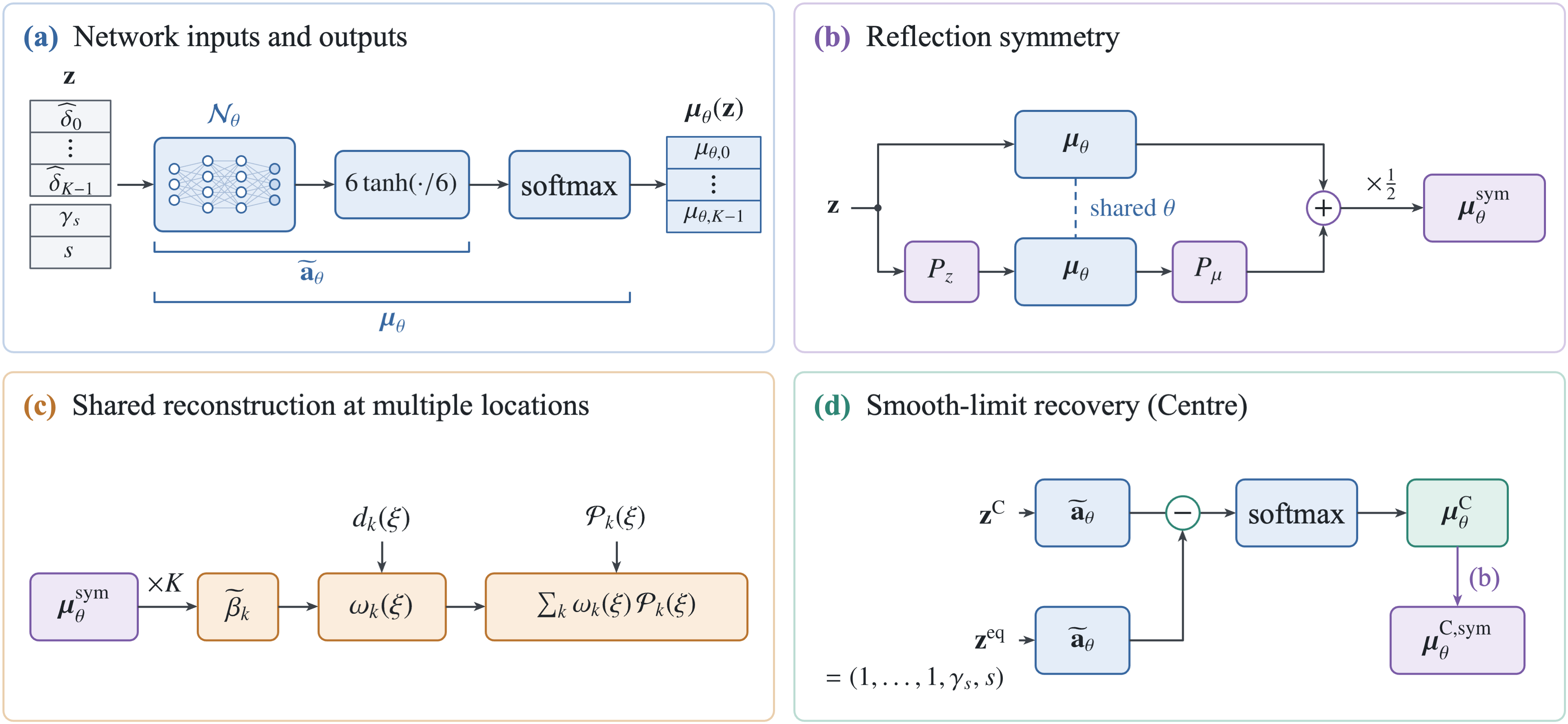}
    \caption{Finite-volume WENO-SR reconstruction.
    (a) The MLP $\mathcal N_\theta$ and bounded transformation form
    $\widetilde{\mathbf a}_\theta$, followed by softmax to obtain the
    {relative nonsmoothness of the substencils,
    $\boldsymbol{\mu}_\theta(\mathbf z)$}.
    (b) Reflection averaging with shared parameters $\theta$ gives
    $\boldsymbol{\mu}_\theta^{\mathrm{sym}}$.
    (c) The {effective smoothness indicators $\widetilde{\beta}_k$} combine with the
    optimal linear weights $d_k(\xi)$ and candidate values $\mathcal P_k(\xi)$
    for reconstruction at interfaces and Gaussian quadrature points.
    (d) The optional Centre variant subtracts the logits at
    $\mathbf z^{\mathrm{eq}}$ before softmax and applies the reflection
    average in (b) to obtain $\boldsymbol{\mu}_\theta^{\mathrm{C,sym}}$.}
    \label{fig:learned_weno_architecture}
\end{figure}

\par\Needspace{8\baselineskip}
{
Even for smooth data, $\mathbf z^{\mathrm C}$ generally differs from
$\mathbf z^{\mathrm{eq}}$ on a finite mesh. Under mesh refinement, the
\mbox{WENO-SR-C} weights nevertheless approach $d_k(\xi)$ fast enough to
retain the full order of the linear reconstruction.

\begin{proposition}[Pointwise accuracy]
\label{prop:formal_order}
Let $K\in\{3,4\}$ and assume that $v\in C^{2K-1}$ in a neighborhood of
$x_i$. Let $q$ contain its exact cell averages on a uniform mesh of spacing
$h=\Delta x$. Consider a reconstruction point $\xi=x_i+\lambda h\in I_i$
with fixed $\lambda$ and positive optimal linear weights. For any fixed
network parameters $\theta$ and fixed $\varepsilon_{\mathrm C}>0$, the
following estimates hold in exact arithmetic as $h\to0$.

\textit{(a)} The \mbox{WENO-SR} reconstruction satisfies
\begin{equation}
    \mathcal R_i^{\mathrm{SR}}[q](\xi)-v(\xi)=O(h^K).
    \label{eq:sr_pointwise_bound}
\end{equation}

\textit{(b)} The \mbox{WENO-SR-C} weights and reconstruction satisfy
\begin{equation}
    \omega_k^{\mathrm C}(\xi)-d_k(\xi)=O(h^K)
    \quad (0\le k<K),\qquad
    \mathcal R_i^{\mathrm{SR\text{-}C}}[q](\xi)-v(\xi)=O(h^{2K-1}).
    \label{eq:src_pointwise_bound}
\end{equation}
Both estimates hold at smooth critical points.
\end{proposition}

\begin{proof}
Each candidate satisfies $\mathcal P_k(\xi)-v(\xi)=O(h^K)$.
The weights in \autoref{eq:learned_weno_weights} are positive and sum to
one, so the weighted sum in \autoref{eq:learned_weno_reconstruction}
satisfies \autoref{eq:sr_pointwise_bound}.

For (b), let $p$ be the Taylor polynomial of $v$ of degree $K-1$ about
$x_i$ and write $v_i^{(r)}=v^{(r)}(x_i)$. Its average over $I_{i+j}$ is
\begin{equation}
    \bar p_{i+j}=\sum_{r=0}^{K-1}\frac{h^r v_i^{(r)}}{(r+1)!}
    \left[\left(j+\tfrac12\right)^{r+1}
         -\left(j-\tfrac12\right)^{r+1}\right].
    \label{eq:sr_taylor_averages}
\end{equation}
Denote by $D_{k,m}[p]$ the differences evaluated on these averages.
Substitution into Table~\ref{tab:sr_differences} gives, for every $k$,
\begin{equation}
    \bigl(|D_{k,m}[p]|\bigr)_{m=1}^{K-1}
    =
    \begin{cases}
    (2h|v_i'|,\,h^2|v_i''|), & K=3,\\[2pt]
    \bigl(|6h v_i'+\tfrac14 h^3 v_i'''|,\,h^2|v_i''|,\,h^3|v_i'''|\bigr),
    & K=4.
    \end{cases}
    \label{eq:sr_taylor_differences}
\end{equation}
Thus $\delta_k[p]$ is independent of $k$. Replacing $p$ by $v$ changes
each cell average by $O(h^K)$. Since the differences are linear and
$\bigl||a|-|b|\bigr|\le |a-b|$, \autoref{eq:learned_badness_delta} gives
$\delta_{\max}-\delta_k=O(h^K)$. Using $q_{\mathrm{scale}}\ge1$ in
\autoref{eq:centre_features}, we obtain
\begin{equation}
    0\le 1-\widehat\delta_k^{\mathrm C}
    =\frac{\delta_{\max}-\delta_k}
    {\delta_{\max}+\varepsilon_{\mathrm C}q_{\mathrm{scale}}}
    \le\frac{\delta_{\max}-\delta_k}{\varepsilon_{\mathrm C}}
    =O(h^K).
    \label{eq:src_feature_bound}
\end{equation}
The actual and reference inputs share $\gamma_s$ and $s$. For fixed
$\theta$, the bounded-logit map in \autoref{eq:bounded_network_logits}
is Lipschitz continuous on $[0,1]^{K+2}$ with some constant $L_\theta$.
For both stencil orientations, the centered logits therefore satisfy
\begin{equation}
    \bigl\|\widetilde{\mathbf a}_\theta(\mathbf z^{\mathrm C})
           -\widetilde{\mathbf a}_\theta(\mathbf z^{\mathrm{eq}})\bigr\|_\infty
    \le L_\theta\|\mathbf z^{\mathrm C}-\mathbf z^{\mathrm{eq}}\|_\infty
    =O(h^K).
    \label{eq:src_logit_bound}
\end{equation}
Softmax is smooth and maps the zero vector to the uniform distribution.
Applying the reflection average in \autoref{eq:reflection_symmetric_ratio}
to the predictions in \autoref{eq:centre_ratio} thus gives
\begin{equation}
    \mu_{\theta,k}^{\mathrm{C,sym}}=\frac{1}{K}+O(h^K),
    \qquad
    \widetilde\beta_k^{\mathrm C}=K\mu_{\theta,k}^{\mathrm{C,sym}}
    =1+O(h^K).
    \label{eq:src_indicator_bound}
\end{equation}
Set $B_k=(\widetilde\beta_k^{\mathrm C}+\varepsilon_\beta)^{-2}$.
Since $\sum_m d_m(\xi)=1$, both $B_k$ and
$\bar B(\xi)=\sum_m d_m(\xi)B_m$ equal $(1+\varepsilon_\beta)^{-2}+O(h^K)$.
Normalization in \autoref{eq:learned_weno_weights} then yields
\begin{equation}
    \omega_k^{\mathrm C}(\xi)-d_k(\xi)
    =d_k(\xi)\frac{B_k-\bar B(\xi)}{\bar B(\xi)}
    =O(h^K).
    \label{eq:src_weight_bound}
\end{equation}
Both sets of weights sum to one. Combining \autoref{eq:weno_linear_embedding}
and \autoref{eq:src_weight_bound} gives
\begin{equation}
    \mathcal R_i^{\mathrm{SR\text{-}C}}[q](\xi)-\mathcal P_{\mathrm{opt}}(\xi)
    =\sum_{k=0}^{K-1}\bigl[\omega_k^{\mathrm C}(\xi)-d_k(\xi)\bigr]
    \bigl[\mathcal P_k(\xi)-v(\xi)\bigr]=O(h^{2K}).
    \label{eq:src_reconstruction_correction}
\end{equation}
Since $\mathcal P_{\mathrm{opt}}(\xi)-v(\xi)=O(h^{2K-1})$,
\autoref{eq:src_pointwise_bound} follows. No derivative of $v$ is required
to be nonzero.\qed
\end{proof}

The weight estimate in \autoref{eq:src_weight_bound} is one order stronger
than the sufficient condition for pointwise accuracy in
Section~\ref{subsec:WENO}. For one-dimensional constant-speed advection
with $v\in C^{2K}$, let $\Delta\widehat f$ denote the difference between
the \mbox{WENO-SR-C} and optimal linear upwind fluxes. By
\autoref{eq:src_reconstruction_correction},
\begin{equation}
    \Delta\widehat f_{i\pm1/2}=O(h^{2K}),\qquad
    \frac{\Delta\widehat f_{i+1/2}-\Delta\widehat f_{i-1/2}}{h}
    =O(h^{2K-1}).
    \label{eq:src_flux_correction}
\end{equation}
Thus the \mbox{WENO-SR-C} spatial operator retains the $(2K-1)$th-order
accuracy of the optimal linear scheme on a uniform mesh.\par}

The reference input is invariant under reflection, preserving the exact
reflection relation. Its logits are shared by both orientations, requiring
three MLP evaluations per stencil for {\mbox{WENO-SR-C} (Centre)} and two for SR.
The fifth- and seventh-order Centre networks are trained independently in
FP64 using the end-to-end procedure below. Their smooth convergence and
finite-CFL propagation are compared with SR in
Sections~\ref{subsec:scalar_advection_results} and~\ref{subsec:euler_1d_results}.

\Needspace{10\baselineskip}
\subsection{End-to-end distance-balanced finite-volume training}
\label{subsec:joint_training}

We train the reconstruction network through complete finite-volume solution
trajectories to account for errors accumulated during time integration.
{For training, we solve \autoref{eq:training_advection} on $[0,1]$ with
$a\in\{-1,1\}$, periodic boundary conditions and initial data $u(x,0)=u_0(x)$.}
Its scalar upwind flux avoids the additional nonlinear coupling of system
Riemann solvers and equations of state, simplifying optimization of the
reconstruction network.

The exact solution is the periodic translation $u(x,t)=u_0(x-at)$, which
provides reference cell averages at any time,
\begin{equation}
    \bar u_{\mathrm{ex},i}(t)
    =
    \frac{1}{\Delta x}
    \int_{x_{i-1/2}}^{x_{i+1/2}}u_0(x-at)\,\mathrm dx .
    \label{eq:exact_training_cell_average}
\end{equation}
Continuous components are integrated by 15-point Gauss--Legendre quadrature
and box components by exact geometric overlap. These cell averages provide
supervision consistent with the finite-volume discretization at every
completed time step $t_m=m\Delta t$.

The WENO3-NN~\cite{Bezgin2022WENO3NN} and
WENO5-NN~\cite{Nogueira2024WENO5NN} schemes employ relatively short
reconstruction stencils, and their discontinuous training data are generated
from single-jump functions. As the stencil widens, however, multiple nearby
discontinuities can fall within the same stencil. We therefore include
multiple-jump profiles to train the network to {predict the
relative nonsmoothness of the substencils} in these configurations.

At each iteration, periodic initial profiles $u_0(x)$ are generated from
seven families: smooth Fourier waves, Gaussian pulses, square waves,
triangular waves, semi-ellipses, multiple jumps, and random composites.
Fourier waves and Gaussian pulses provide smooth variations and extrema;
triangles and semi-ellipses introduce corners and steep edges; square waves
provide plateaus separated by jumps. The multiple-jump family superposes
up to three rectangular pulses with independently sampled positions and
widths, while composite profiles combine continuous and discontinuous
components. Figure~\ref{fig:weno_sr_training_profiles} shows four
representative samples.

Background levels, component amplitudes, positions, widths, Fourier
wavenumbers, and phases are randomized. Component amplitudes have random
signs and magnitudes sampled logarithmically over three decades. Pulse
widths are sampled in units of $\Delta x$, including structures only a few
cells wide. The seven families are sampled with probabilities
\begin{equation}
    (0.25,0.15,0.15,0.15,0.10,0.10,0.10),
    \label{eq:v20_profile_probabilities}
\end{equation}
respectively. Each batch contains equal numbers of samples with $a=1$ and
$a=-1$.

\begin{figure}[!htbp]
    \centering
    \includegraphics[width=\textwidth]{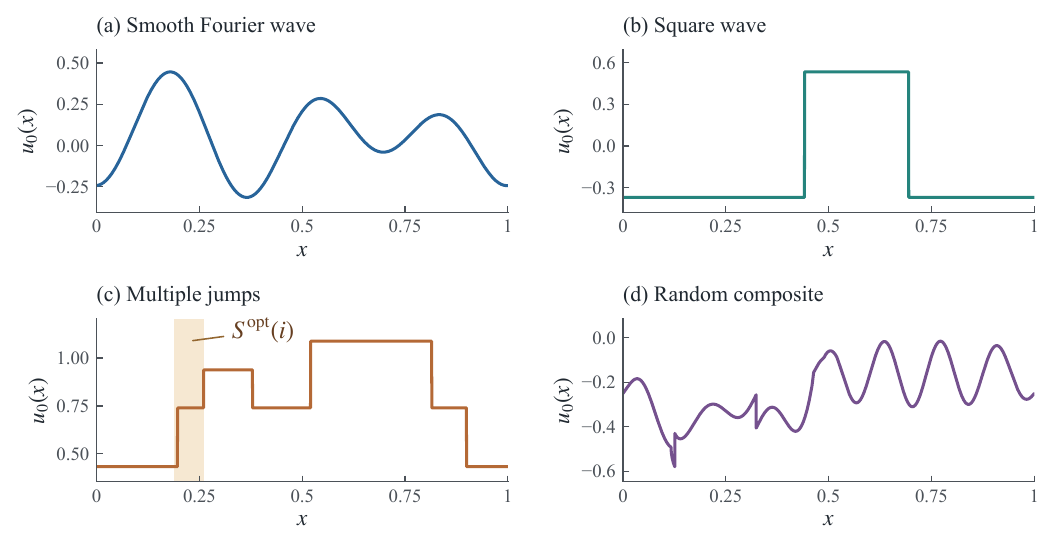}
    \caption{Representative initial profiles $u_0(x)$ from the training
    generator: (a) a smooth Fourier wave, (b) a square wave, (c) multiple
    jumps, and (d) a random composite. In (c), $S^{\mathrm{opt}}(i)$ denotes
    the full seven-cell WENO7 stencil defined in {\autoref{eq:weno_optimal_stencil}};
    the shaded interval contains two jumps.}
    \label{fig:weno_sr_training_profiles}
\end{figure}

Let $\Phi_\theta^{\Delta t}$ denote one complete finite-volume time step,
combining the learned reconstruction with the time integrator of the
corresponding scheme. For each sampled initial profile, the numerical
trajectory satisfies
\begin{equation}
    \bar{\mathbf u}^{\,0}_\theta
    =
    \bar{\mathbf u}_{\mathrm{ex}}(0),
    \qquad
    \bar{\mathbf u}^{\,m+1}_\theta
    =
    \Phi_\theta^{\Delta t}(\bar{\mathbf u}^{\,m}_\theta),
    \qquad
    m=0,\ldots,M-1.
    \label{eq:v20_autoregressive_trajectory}
\end{equation}
Each step uses the preceding numerical state and the same network parameters
$\theta$. The total loss $\mathcal L$ aggregates supervision along the
trajectory. Gradients propagate through all $M$ steps, allowing accumulated
transport errors to inform earlier reconstructions. One backward pass yields
$\nabla_\theta\mathcal L$ for one Adam update~\cite{KingmaBa2015Adam}.
\par\Needspace{17\baselineskip}\begingroup\setlength{\parfillskip}{0pt plus 1fil}
Figure~\ref{fig:weno_sr_training} shows the numerical
trajectory, the exact cell-average targets, and their contributions to
the training loss.\par\endgroup

\begin{figure}[!htbp]
    \centering
    \includegraphics[width=\textwidth]{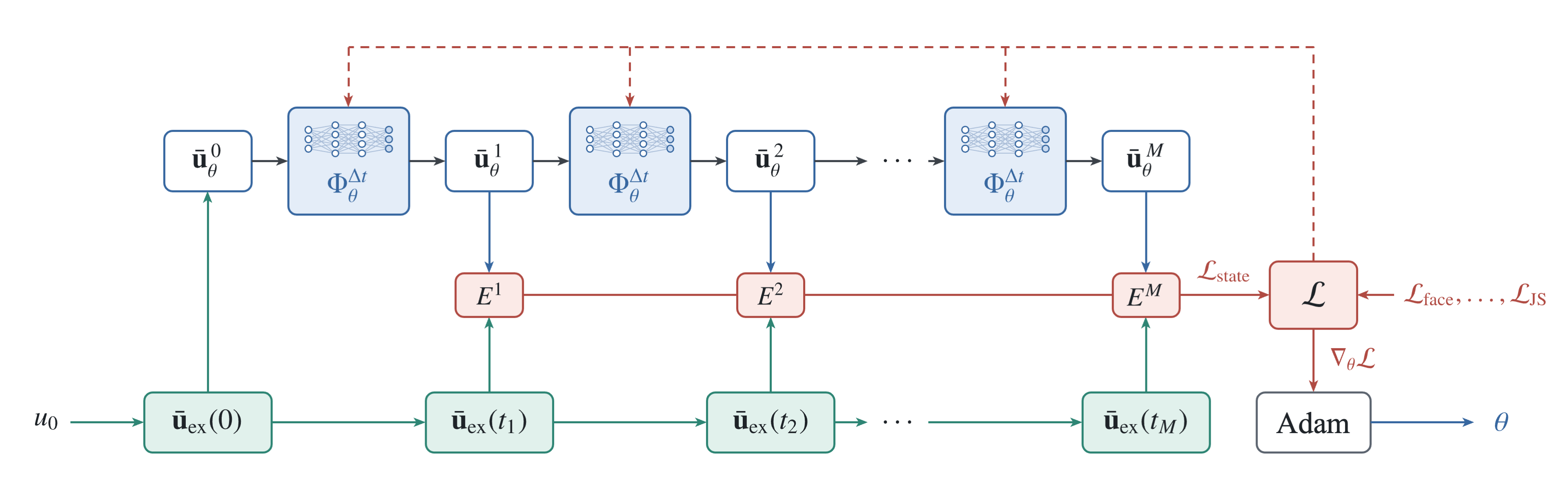}
    \caption{One end-to-end training iteration of WENO-SR.
    The numerical trajectory (blue) contains $M$ complete finite-volume
    steps $\Phi_\theta^{\Delta t}$ with shared parameters $\theta$.
    Exact cell averages are evaluated from the translated initial profile
    (green). At each time $t_m$, $E^m$ denotes the weighted batch error
    $\sum_b w_b E_{\theta,b}^{m}$ in {\autoref{eq:training_state_loss}}.
    Averaging these errors over time gives $\mathcal L_{\mathrm{state}}$,
    which combines with the auxiliary terms to form $\mathcal L$.
    Dashed red arrows indicate backpropagation through the full numerical
    trajectory, yielding $\nabla_\theta\mathcal L$ for one Adam update.}
    \label{fig:weno_sr_training}
\end{figure}

We measure trajectory length by the total propagation distance $D$ of the
advected profile. For $M$ complete time steps,
\begin{equation}
    D=|a|M\Delta t,
    \qquad
    \mathrm{CFL}=\frac{|a|\Delta t}{\Delta x},
    \qquad
    \frac{D}{\Delta x}=M\,\mathrm{CFL},
    \label{eq:training_propagation_distance}
\end{equation}
where $D/\Delta x$ measures the propagation distance in cell widths.

Training uses $N=96$ cells and a fixed CFL number of $0.5$. The sampled
propagation distances are
\begin{equation}
    D/\Delta x\in\{2,8,64,128,256,512,1024\},
    \label{eq:v20_distances}
\end{equation}
corresponding to $M\in\{4,16,128,256,512,1024,2048\}$ complete time steps.
Each seven-iteration cycle visits all seven distances once in a randomly
shuffled order, giving every distance equal representation across training
iterations.

\begin{samepage}
Training targets accurate transport and reconstruction while controlling
numerical variation. The state term measures accumulated errors in the
evolved cell averages. The face and reconstruction terms supervise
upwind interface states and the shared reconstruction at interfaces and
Gaussian points, respectively. Total-variation and flat-region penalties
control excess variation and preserve nearly constant regions. WENO-JS
comparisons penalize global and local error increases, including local
failures hidden by global averages, with additional weight on the largest
increases. These terms give
\begin{equation}
    \mathcal L=
    \mathcal L_{\mathrm{state}}
    +0.04\mathcal L_{\mathrm{face}}
    +0.15\mathcal L_{\mathrm{recon}}
    +0.03\mathcal L_{\mathrm{TV}}
    +0.05\mathcal L_{\mathrm{flat}}
    +\mathcal L_{\mathrm{JS}}.
    \label{eq:training_total_loss}
\end{equation}
\end{samepage}
\par\pagebreak[0]

For sample $b$ in a batch of $B$ profiles, let
$\bar u_{\theta,b,i}^{\,m}$ and $\bar u_{\mathrm{ex},b,i}^{\,m}$ denote
the numerical and exact cell averages over $I_i$ at time $t_m$,
respectively. To account for different background levels and amplitudes,
we normalize errors using two scales computed from the initial cell averages:
\begin{equation}
    q_{\mathrm{scale},b}
    =\max\left(1,\max_i\left|\bar u_{\mathrm{ex},b,i}^{\,0}\right|\right),
    \qquad
    A_b
    =\max\left(
      \max_i\bar u_{\mathrm{ex},b,i}^{\,0}
      -\min_i\bar u_{\mathrm{ex},b,i}^{\,0},
      10^{-6}q_{\mathrm{scale},b}
    \right).
    \label{eq:training_error_scales}
\end{equation}

Writing the cellwise error as
$e_{\theta,b,i}^{m}=\bar u_{\theta,b,i}^{\,m}
-\bar u_{\mathrm{ex},b,i}^{\,m}$, we define the sample error by
\begin{equation}
    E_{\theta,b}^{m}
    =
    \left[
      \frac{1}{N}\sum_{i=1}^{N}
      \left|\frac{e_{\theta,b,i}^{m}}{q_{\mathrm{scale},b}}\right|^4
    \right]^{1/2}
    +\frac{0.05}{N}\sum_{i=1}^{N}
      \left(\frac{e_{\theta,b,i}^{m}}{A_b}\right)^2.
    \label{eq:v20_state_error}
\end{equation}
The squared discrete $L^4$ term emphasizes large cellwise errors, while
the second term measures accuracy relative to the profile amplitude.

To give equal importance to the initial-profile families present in the
batch, we use sample weights $w_b$ that are equal within each family and
give each family the same total weight, with $\sum_{b=1}^{B}w_b=1$.
The state loss averages the sample errors over the batch and the $M$
completed time steps:
\begin{equation}
    \mathcal L_{\mathrm{state}}
    =\frac{1}{M}\sum_{m=1}^{M}\sum_{b=1}^{B}w_b E_{\theta,b}^{m}.
    \label{eq:training_state_loss}
\end{equation}

We first evaluate the upwind interface state
$\widehat u_{\theta,b,i+1/2}^{\,m}$ reconstructed from the current numerical
cell averages. At the beginning of each step, we compare it with the
exact value $u_b(x_{i+1/2},t_m)$. Using the smooth
absolute-error function $h(z)=\sqrt{z^2+10^{-12}}-10^{-6}$, we set
\begin{equation}
    \mathcal L_{\mathrm{face}}
    =\frac{1}{MBN}\sum_{m=0}^{M-1}\sum_{b=1}^{B}\sum_{i=1}^{N}
    h\left(
      \frac{\widehat u_{\theta,b,i+1/2}^{\,m}-u_b(x_{i+1/2},t_m)}
           {q_{\mathrm{scale},b}}
    \right).
    \label{eq:training_face_loss}
\end{equation}
{We also supervise reconstruction at cell interfaces and interior quadrature
points. Let $\Xi$ be the set of their offsets from the cell center $x_i$.
For each $\zeta\in\Xi$, the reconstruction from the exact cell-average stencil
$q_{\mathrm{ex},b,i}^{\,m}$ and the reference solution are evaluated at the
same physical point $x_i+\zeta$. The reconstruction loss is}
\begin{equation}
    \mathcal L_{\mathrm{recon}}
    =\frac{1}{MBN|\Xi|}
    \sum_{m=0}^{M-1}\sum_{b=1}^{B}\sum_{i=1}^{N}\sum_{{\zeta}\in\Xi}
    h\left(
      \frac{{\mathcal R_i^{\mathrm{SR}}[q_{\mathrm{ex},b,i}^{\,m}](x_i+\zeta)}-u_b(x_i+{\zeta},t_m)}
           {q_{\mathrm{scale},b}}
    \right).
    \label{eq:training_reconstruction_loss}
\end{equation}
Both losses therefore supervise the upwind interface state, giving it
additional emphasis because it directly determines the numerical flux
in the advection problem.

The total-variation term penalizes excess variation relative to the exact
solution at the same time. On the periodic grid,
$\operatorname{TV}(\bar{\mathbf u})=\sum_{i=1}^{N}|\bar u_{i+1}-\bar u_i|$,
with $\bar u_{N+1}=\bar u_1$. The penalty is
\begin{equation}
    \mathcal L_{\mathrm{TV}}
    =\frac{1}{M}\sum_{m=1}^{M}\sum_{b=1}^{B}w_b
      \left[
        \frac{\operatorname{TV}(\bar{\mathbf u}_{\theta,b}^{\,m})
              -\operatorname{TV}(\bar{\mathbf u}_{\mathrm{ex},b}^{\,m})}
             {A_b}
      \right]_+,
    \label{eq:always_on_tv}
\end{equation}
where $[z]_+=\max(z,0)$.

To preserve the local shape of nearly constant regions, we also match
the numerical and exact second differences. Let
$\delta_{xx}v_i=v_{i+1}-2v_i+v_{i-1}$ and let
$\mathcal I_b^m$ contain cells whose five-cell exact stencil
$i-2,\ldots,i+2$ has all four adjacent jumps bounded in magnitude by
$2\times10^{-3}A_b$. Then
\begin{equation}
    \mathcal L_{\mathrm{flat}}
    =\frac{1}{M}\sum_{m=1}^{M}\sum_{b=1}^{B}w_b
      \frac{\displaystyle\sum_{i\in\mathcal I_b^m}
      \left|\delta_{xx}e_{\theta,b,i}^{m}\right|}
      {A_b\max(1,|\mathcal I_b^m|)}.
    \label{eq:training_flat_loss}
\end{equation}

The remaining term, $\mathcal L_{\mathrm{JS}}$, uses WENO-JS of the same
order as a reference, evolved from the same initial data with the same
time integrator and time step. Global comparisons use $E_{\theta,b}^{m}$;
local comparisons use root-mean-square errors over periodic sliding
windows of eight cells:
\begin{equation}
    \ell_{\theta,b,i}^{m}
    =\left[
      \frac{1}{8}\sum_{j=i-3}^{i+4}
      \left(
        \frac{e_{\theta,b,j}^{m}}{A_b}
      \right)^2
    \right]^{1/2}.
    \label{eq:training_local_violation}
\end{equation}
We evaluate $E_{\mathrm{JS},b}^{m}$ and $\ell_{\mathrm{JS},b,i}^{m}$
in the same way and penalize the positive error increases:
\begin{equation}
    v_{\mathrm{global},b}^{m}
    =\left[E_{\theta,b}^{m}-E_{\mathrm{JS},b}^{m}\right]_+,
    \qquad
    v_{\mathrm{local},b,i}^{m}
    =\left[\ell_{\theta,b,i}^{m}-\ell_{\mathrm{JS},b,i}^{m}\right]_+.
    \label{eq:training_global_violation}
\end{equation}

The largest error increases receive additional weight through empirical
conditional value-at-risk (CVaR)~\cite{RockafellarUryasev2002}. We use $\operatorname{CVaR}_{0.25}$
to denote the mean of the largest $\lceil n/4\rceil$ entries in a set of
$n$ values. At each completed step, we combine the mean over families
with these tail means:
\begin{equation}
    G^m
    =0.25\sum_{b=1}^{B}w_b
    \left(v_{\mathrm{global},b}^{m}
      +\frac{1}{N}\sum_{i=1}^{N}v_{\mathrm{local},b,i}^{m}\right)
    +0.75\left[
      \operatorname{CVaR}_{0.25}(v_{\mathrm{global}}^{m})
      +\operatorname{CVaR}_{0.25}(v_{\mathrm{local}}^{m})
    \right].
    \label{eq:v20_guard_aggregation}
\end{equation}
The two tail means are taken over the $B$ samplewise increases and the
$BN$ windowwise increases, respectively. Thus, the most severe global and
local degradations contribute directly to the training objective.

The WENO-JS penalty averages $G^m$ over the full trajectory and assigns
additional weight to the first $M_0=\min(M,40)$ steps. This retains the
influence of early errors during long trajectories:
\begin{equation}
    \mathcal L_{\mathrm{JS}}
    =\frac{1}{M}\sum_{m=1}^{M}G^m
     +\frac{0.25}{M_0}\sum_{m=1}^{M_0}G^m.
    \label{eq:training_guard_losses}
\end{equation}
Both reference trajectories are held fixed when differentiating the loss.

{For WENO5-SR, we train separate
FP32 and FP64 networks with the same architecture. We train WENO7-SR
in FP64. All three networks minimize the loss in
\autoref{eq:training_total_loss}.}
{For both training and flow simulations, we use the SSPRK3 and
downwind SSPRK4 updates described in Section~\ref{subsec:flux_time}.}
The batch sizes are
$\{32,32,16,8,4,2,2\}$ for the propagation distances in
{\autoref{eq:v20_distances}}, respectively. Training uses PyTorch automatic
differentiation~\cite{Paszke2019PyTorch}, with activation checkpointing~\cite{Chen2016Checkpointing} to reduce memory use while
retaining gradients through the full trajectory.
Adam uses a cosine learning-rate schedule from $10^{-4}$ to $2\times10^{-5}$.

The output-layer weights and biases are initialized to zero so that
training starts from the optimal linear reconstruction, directly
incorporating the desired behavior in smooth regions.

\subsection{GPU implementation}
\label{subsec:gpu_inference}

We implement the WENO-SR flow solver in NVIDIA Warp~\cite{Macklin2022Warp},
a Python framework that compiles numerical kernels into native CUDA code
for execution on NVIDIA GPUs. For inference, we expand each layer of the compact
trained MLPs into explicit scalar operations and embed the forward evaluation
directly in the Warp kernels of the finite-volume solver. This integration
reduces the launch and memory overhead associated with separate tensor
operations.

{In the mixed-precision version of
WENO5-SR, only network inference uses FP32. We first construct the input
vector defined in \autoref{eq:learned_weno_input} using FP64 arithmetic,
then convert it to FP32 for inference. We convert the predictions back to
FP64 before averaging over the two stencil orientations and computing the
nonlinear weights. The double-precision version of WENO5-SR and the
WENO7-SR solver use FP64 throughout.}

{All flow calculations in Section~\ref{sec:numerical_results} use a single NVIDIA RTX~5080 GPU.}
\par\endgroup

\section{Numerical Results}
\label{sec:numerical_results}

{We first use scalar advection tests to assess the convergence
of WENO-SR and its ability to preserve wave profiles over long times.
We then examine wave resolution in Euler flows in one, two, and three
dimensions and compare solver runtimes for the three-dimensional
shock--bubble problem.}

We compare WENO-SR with WENO-JS~\cite{JIANG1996202} and
WENO-Z~\cite{Borges2008WENOZ,Castro2011HighOrderWENOZ} using the same stencil
width. {The time integrators and numerical fluxes are described in Section~\ref{subsec:flux_time}.} Within each test, methods in the same family share the mesh,
CFL number, and numerical flux.
All comparisons also include the Centre variant of
Section~\ref{subsec:weno_sr}, denoted by WENO5-SR-C and
WENO7-SR-C.

{Following Castro et al.~\cite{Castro2011HighOrderWENOZ}, we set $p_Z=K-1$ and $\varepsilon=(\Delta x)^{K-1}$ for WENO-Z, with $K=3$ for WENO5 and $K=4$ for WENO7.} Both SR-C models use $\varepsilon_{\mathrm C}=10^{-3}$.

\par\Needspace{17\baselineskip}
\begingroup\setlength{\intextsep}{4pt}
Table~\ref{tab:paper_methods} summarises the methods and arithmetic precisions.
\begin{table}[H]
\centering
\small
\renewcommand{\arraystretch}{1.03}
\begin{tabular}{llcc}
\toprule
Method & Spatial weighting & Time integrator & Precision \\
\midrule
WENO5-JS--RK3       & Jiang--Shu & SSPRK3 & FP64 \\
WENO5-Z--RK3        & WENO-Z & SSPRK3 & FP64 \\
WENO5-SR--RK3       & Learned smoothness & SSPRK3 & FP64 \\
WENO5-SR-FP32--RK3  & Learned smoothness & SSPRK3 & FP32/FP64 \\
WENO5-SR-C--RK3     & Centred smoothness & SSPRK3 & FP64 \\
\addlinespace[3pt]
WENO7-JS--RK4       & Jiang--Shu & SSPRK4 & FP64 \\
WENO7-Z--RK4        & WENO-Z & SSPRK4 & FP64 \\
WENO7-SR--RK4       & Learned smoothness & SSPRK4 & FP64 \\
WENO7-SR-C--RK4     & Centred smoothness & SSPRK4 & FP64 \\
\bottomrule
\end{tabular}
\caption{Methods and arithmetic precisions used in the numerical experiments. FP32/FP64 denotes FP32
network parameters and hidden activations combined with an FP64 flow solver;
all other methods use FP64 throughout.}
\label{tab:paper_methods}
\end{table}\par\endgroup

\begingroup
\setlength{\intextsep}{4pt}
\setlength{\parskip}{2pt}
\subsection{Scalar advection}
\label{subsec:scalar_advection_results}

{For the scalar advection tests, we set $a=1$ in \autoref{eq:training_advection}
and use periodic boundary conditions on $[-1,1]$.} A smooth test first
examines convergence under mesh refinement, followed by long-time transport
of a profile containing both smooth features and discontinuities.
\subsubsection{Smooth-advection convergence}
\label{subsec:sin4_results}

{We compare the convergence rates of WENO-SR and WENO-SR-C in smooth advection with the pointwise reconstruction orders in Proposition~\ref{prop:formal_order}.}

We use $u(x,0)=1+\sin^4(\pi x)$ and advance to $t=2$,
one traversal of the periodic domain. The exact solution is
$u(x,t)=1+\sin^4[\pi(x-t)]$; its cell averages are evaluated analytically.
We use $N=20,40,80,160,320,640$ cells and set
\begin{equation}
 \mathrm{CFL}_N=
 \begin{cases}
  0.4(20/N)^{2/3}, & \text{WENO5 with SSPRK3},\\
  0.4(20/N)^{3/4}, & \text{WENO7 with SSPRK4}.
 \end{cases}
 \label{eq:sin4_cfl}
\end{equation}
The CFL number decreases under mesh refinement to reduce
the influence of time discretization errors when assessing spatial
convergence~\cite{JIANG1996202}. Errors are measured by
\begin{equation}
 L_1(u)=\frac{1}{N}\sum_{i=1}^{N}
 \left|\bar u_i-\bar u_i^{\mathrm{ex}}\right|,
 \label{eq:scalar_l1}
\end{equation}
where $\bar u_i^{\mathrm{ex}}$ is the exact cell average at $t=2$.

Table~\ref{tab:sin4_convergence} shows that SR-C recovers
fifth- and seventh-order convergence; the final refinement gives observed
orders of $5.32$ and $7.52$, respectively. Both WENO5-SR models approach
third-order convergence, while WENO7-SR retains approximately fourth-order
convergence.

\begin{table}[H]
\centering
\renewcommand{\baselinestretch}{1}
\small
\setlength{\tabcolsep}{2.4pt}
\renewcommand{\arraystretch}{1.10}
\begin{tabular*}{.82\linewidth}{@{\extracolsep{\fill}}r*{5}{rr}@{}}
\toprule
\multirow{3}{*}{$N$} & \multicolumn{6}{c}{WENO5 / SSPRK3} & \multicolumn{4}{c}{WENO7 / SSPRK4} \\
\cmidrule(lr){2-7}\cmidrule(lr){8-11}
 & \multicolumn{2}{c}{SR (FP64)} & \multicolumn{2}{c}{SR (FP32)}
 & \multicolumn{2}{c}{SR-C} & \multicolumn{2}{c}{SR (FP64)} & \multicolumn{2}{c}{SR-C} \\
\cmidrule(lr){2-3}\cmidrule(lr){4-5}\cmidrule(lr){6-7}\cmidrule(lr){8-9}\cmidrule(lr){10-11}
 & $L_1(u)$ & Order & $L_1(u)$ & Order & $L_1(u)$ & Order & $L_1(u)$ & Order & $L_1(u)$ & Order \\
\midrule
20 & 3.528e-02 & -- & 3.519e-02 & -- & 4.086e-02 & -- & 2.960e-02 & -- & 2.442e-02 & -- \\
40 & 2.321e-03 & 3.93 & 2.092e-03 & 4.07 & 2.531e-03 & 4.01 & 2.449e-03 & 3.60 & 2.455e-03 & 3.31 \\
80 & 3.335e-04 & 2.80 & 2.787e-04 & 2.91 & 3.015e-04 & 3.07 & 2.608e-04 & 3.23 & 1.205e-04 & 4.35 \\
160 & 3.753e-05 & 3.15 & 3.093e-05 & 3.17 & 1.491e-05 & 4.34 & 1.521e-05 & 4.10 & 2.194e-06 & 5.78 \\
320 & 4.908e-06 & 2.93 & 4.030e-06 & 2.94 & 4.549e-07 & 5.03 & 7.597e-07 & 4.32 & 1.764e-08 & 6.96 \\
640 & 6.496e-07 & 2.92 & 5.294e-07 & 2.93 & 1.139e-08 & 5.32 & 3.478e-08 & 4.45 & 9.584e-11 & 7.52 \\
\bottomrule
\end{tabular*}
\caption{Smooth-advection $L_1$ errors and observed orders for SR and SR-C at $t=2$, using the CFL numbers in {\autoref{eq:sin4_cfl}}.}
\label{tab:sin4_convergence}
\end{table}

\par\endgroup
\clearpage
\begingroup
\setlength{\intextsep}{4pt}
\setlength{\parskip}{1pt}

\subsubsection{Long-time advection of the GSTE profile}
\label{subsec:gste_results}
\suppressfloats[t]

We advect the Gaussian--square--triangle--semi-ellipse (GSTE) profile
of Jiang and Shu~\cite{JIANG1996202}.

Figure~\ref{fig:gste_results}(a) compares the full profiles after five periods. WENO5-SR-C attenuates the Gaussian peak more strongly than WENO5-SR, and WENO5-Z exhibits pronounced undershoots along the zero-valued plateaux. At the semi-ellipse crest in Figure~\ref{fig:gste_results}(b), WENO5-JS and WENO5-Z overshoot the exact solution, whereas WENO7-JS and WENO7-Z underestimate and flatten the peak. The FP32 and FP64 WENO5-SR models and WENO7-SR follow the exact crest more closely. WENO5-SR-C exhibits a more pronounced crest overshoot than WENO5-SR, while WENO7-SR-C and WENO7-SR have similar crest profiles. At the square-wave edges in Figure~\ref{fig:gste_results}(c,d), WENO-SR gives sharper transitions than the corresponding JS and Z schemes.

\FloatBarrier
Table~\ref{tab:gste_l1_weno_z} reports the $L_1$ errors, with WENO7-SR giving the smallest error. Although WENO5-Z approaches the optimal linear weights more rapidly in smooth regions~\cite{Borges2008WENOZ,Castro2011HighOrderWENOZ} and gives a smaller $L_1$ error than WENO5-JS, its local oscillations are more pronounced in this complex-wave test. {At both orders, WENO-SR-C also yields smaller $L_1$ errors than WENO-JS and WENO-Z. Relative to WENO-Z, the error reductions are $4.5\%$ for WENO5-SR-C and $10.9\%$ for WENO7-SR-C, compared with $14.2\%$ and $20.1\%$, respectively, for WENO-SR in FP64.}

\begin{figure}[H]
\centering
\includegraphics[width=0.81\textwidth]{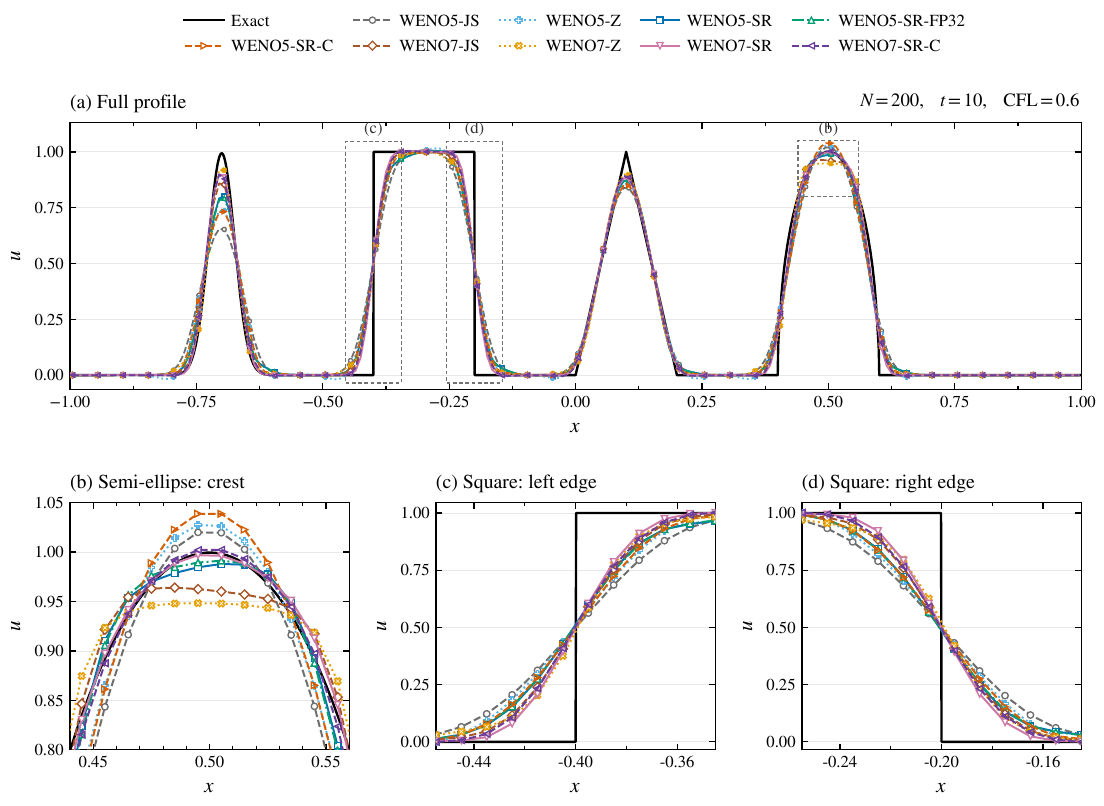}
\caption{Long-time advection of the GSTE profile at $N=200$, $t=10$, and CFL $0.6$: (a) full profile; (b) semi-ellipse crest; (c,d) left and right square-wave edges. Black curves show the exact periodic translation; symbols denote numerical cell averages.}
\label{fig:gste_results}
\end{figure}

\begin{table}[H]
\centering
\renewcommand{\baselinestretch}{1}
\fontsize{8.6}{9.2}\selectfont
\setlength{\tabcolsep}{5pt}
\renewcommand{\arraystretch}{1}
\begin{tabular}{lrr}
\toprule
Method & $L_1$ & Reduction vs. Z \\
\midrule
WENO5-JS & $4.977\times10^{-2}$ & $-18.5\%$ \\
WENO5-Z & $4.198\times10^{-2}$ & $0.0\%$ \\
WENO5-SR (FP64) & $3.600\times10^{-2}$ & $14.2\%$ \\
WENO5-SR (FP32) & $3.645\times10^{-2}$ & $13.2\%$ \\
WENO5-SR-C & $4.007\times10^{-2}$ & $4.5\%$ \\
\addlinespace[3pt]
WENO7-JS & $2.974\times10^{-2}$ & $-1.5\%$ \\
WENO7-Z & $2.929\times10^{-2}$ & $0.0\%$ \\
WENO7-SR & $\mathbf{2.342\times10^{-2}}$ & $20.1\%$ \\
WENO7-SR-C & $2.609\times10^{-2}$ & $10.9\%$ \\
\bottomrule
\end{tabular}
\caption{GSTE $L_1$ errors at $N=200$, $t=10$, and CFL $0.6$. The last column gives the error reduction relative to WENO-Z of the same order.}
\label{tab:gste_l1_weno_z}
\end{table}

\par\endgroup
\clearpage
\begingroup
\setlength{\intextsep}{9pt}
\setlength{\parskip}{6pt}

\subsection{One-dimensional Euler problems}
\label{subsec:euler_1d_results}

We next consider three one-dimensional Euler problems with
$\gamma=1.4$ and transmissive boundaries.
For the Sod and Lax problems, we use the initial states given by
Jiang and Shu~\cite{JIANG1996202} and compare with the exact Riemann
solutions~\cite{ToroRiemannSolvers}.
\subsubsection{Sod shock tube}
\label{subsec:sod_results}

The Sod shock tube~\cite{Sod1978} is solved on $[0,1]$ with $N=400$ cells
at CFL $0.6$ up to $t=0.2$.
The initial states are
\begin{equation}
 (\rho,u,p)=
 \begin{cases}
 (1,\,0,\,1), & x<0.5,\\
 (0.125,\,0,\,0.1), & x\geq0.5.
 \end{cases}
 \label{eq:sod_initial_states}
\end{equation}

Figure~\ref{fig:sod_shock_tube}(a) compares the full density profiles at $t=0.2$. All schemes correctly capture the rarefaction wave, contact discontinuity, and shock. Figure~\ref{fig:sod_shock_tube}(b) shows that all schemes closely follow the exact density plateau behind the rarefaction wave, with only small differences between them. At the contact discontinuity in Figure~\ref{fig:sod_shock_tube}(c), WENO-SR gives a narrower transition than the corresponding JS and Z schemes, with WENO7-SR producing the sharpest transition. In Figure~\ref{fig:sod_shock_tube}(d), the learned schemes also reduce shock smearing; WENO7-SR and WENO7-SR-C show a small density overshoot on the post-shock plateau. The FP32 and FP64 WENO5-SR density profiles nearly coincide.

\begin{figure}[H]
\centering
\includegraphics[width=0.88\textwidth]{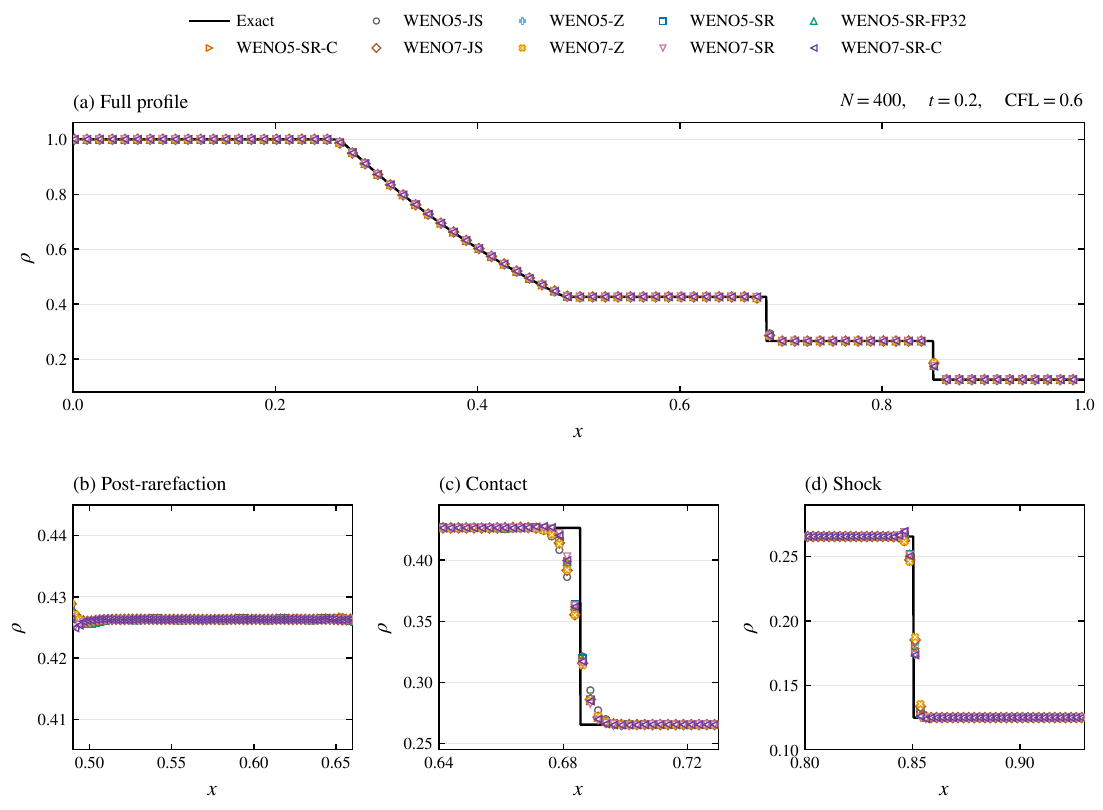}
\caption{Density for the Sod shock tube at $t=0.2$ with $N=400$ and CFL $0.6$. The lower panels enlarge the post-rarefaction plateau, contact discontinuity, and shock. The black curve is the exact solution; symbols denote numerical cell averages.}
\label{fig:sod_shock_tube}
\end{figure}

Table~\ref{tab:euler_1d_errors} reports the density $L_1$ errors. All learned schemes have smaller errors than the JS and Z schemes of the same order. WENO5-SR-C gives the smallest error, closely followed by WENO7-SR, with values of $9.820\times10^{-4}$ and $9.925\times10^{-4}$, respectively.

\par\endgroup
\clearpage
\begingroup
\setlength{\intextsep}{16pt}
\setlength{\parskip}{8pt}
\setlength{\abovedisplayskip}{13pt}\setlength{\belowdisplayskip}{13pt}

\subsubsection{Lax shock tube}
\label{subsec:lax_results}

The Lax shock tube~\cite{Lax1954} tests a stronger shock and a larger density jump at the
contact. On $[-5,5]$, the initial discontinuity is at $x=0$, with states
\begin{equation}
 (\rho,u,p)_L=(0.445,0.698,3.528),\qquad
 (\rho,u,p)_R=(0.5,0,0.571).
 \label{eq:lax_initial_states}
\end{equation}
We use $N=400$ cells at CFL $0.6$ and advance to $t=1.3$.

Figure~\ref{fig:lax_shock_tube}(a) compares the density, velocity, and pressure profiles at $t=1.3$. All schemes correctly capture the rarefaction wave, contact discontinuity, and shock. The enlarged density profiles in Figure~\ref{fig:lax_shock_tube}(b) show that SR and SR-C produce narrower transitions across the contact discontinuity than the JS and Z schemes of the same order. The enlarged velocity and pressure profiles also show reduced shock smearing. The density, velocity, and pressure profiles of the FP32 and FP64 WENO5-SR models nearly coincide.

\begin{figure}[H]
\centering
\includegraphics[width=0.9\textwidth]{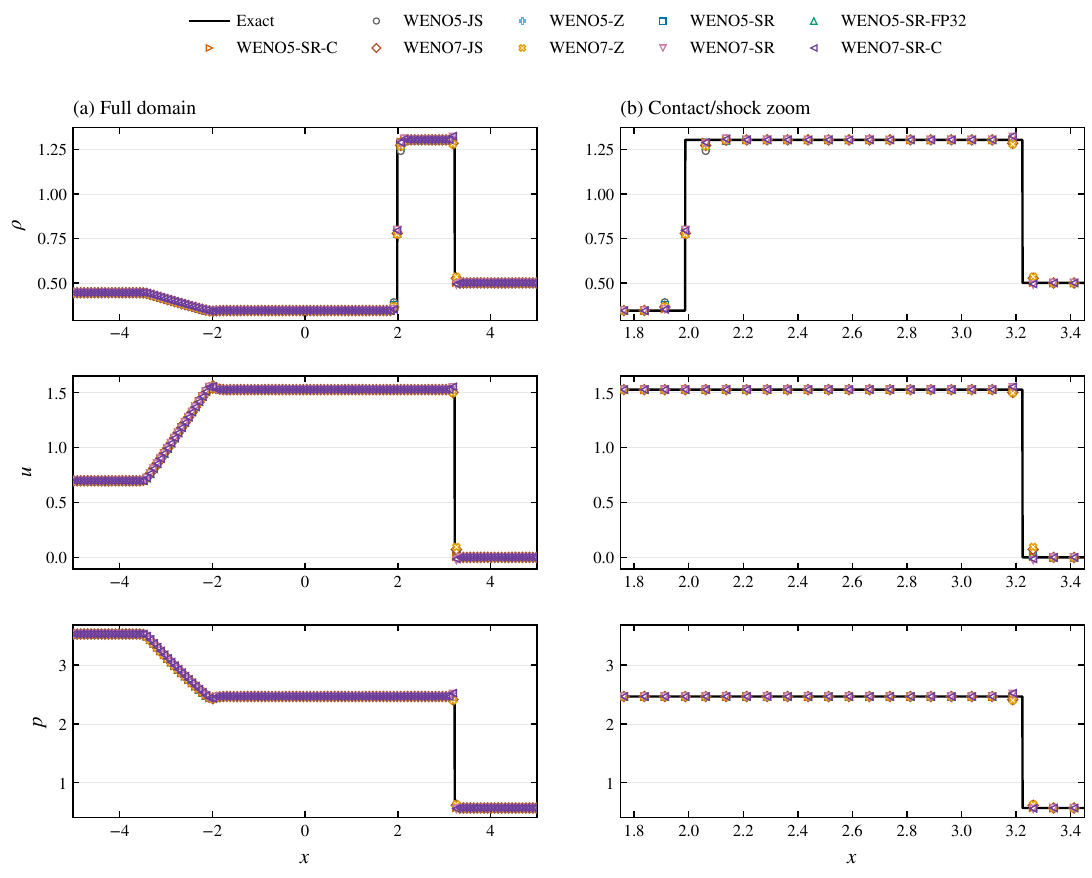}
\caption{Density, velocity, and pressure for the Lax shock tube at $t=1.3$ with $N=400$ and CFL $0.6$. The left column shows the full profiles; the right column enlarges the contact and shock region. Black curves show the exact solution; symbols denote numerical results.}
\label{fig:lax_shock_tube}
\end{figure}

Table~\ref{tab:euler_1d_errors} shows that all learned schemes have smaller density $L_1$ errors than the JS and Z schemes of the same order. WENO7-SR and WENO7-SR-C give similar errors, both below those of the two WENO5-SR precision variants, while WENO5-SR-C gives the smallest error. {In both the Sod and Lax tests, WENO5-SR (FP32 and FP64) and WENO5-SR-C also give smaller density $L_1$ errors than WENO7-JS and WENO7-Z.}

\par\endgroup
\clearpage
\begingroup
\setlength{\intextsep}{18pt}
\setlength{\parskip}{8pt}
\setlength{\abovedisplayskip}{13pt}\setlength{\belowdisplayskip}{13pt}

\subsubsection{Titarev--Toro shock--entropy-wave interaction}
\label{subsec:titarev_toro_results}

The Titarev--Toro problem~\cite{Titarev2004} tests the resolution of
high-frequency entropy waves interacting with a shock. On $[-5,5]$, the
initial states are
\begin{equation}
 (\rho,u,p)=
 \begin{cases}
 (1.515695,\,0.523346,\,1.805), & x<-4.5,\\
 (1+0.1\sin(20\pi x),\,0,\,1), & x\geq-4.5.
 \end{cases}
 \label{eq:titarev_toro_ic}
\end{equation}
We advance to $t=5$ using $N=1000$ and $N=2000$ cells at
CFL $0.8$. A WENO5-JS solution
on $20000$ cells provides the reference.

\begin{samepage}
Figure~\ref{fig:titarev_toro}(a) shows the full density profile at $N=1000$. In the enlarged entropy-wave profiles in Figure~\ref{fig:titarev_toro}(b), the JS and Z schemes noticeably attenuate the wave amplitudes, while the peaks and troughs of WENO7-SR-C are closer to the reference solution. With refinement to $N=2000$, Figure~\ref{fig:titarev_toro}(c) shows improved amplitude resolution for all schemes and smaller differences between them.\par
\end{samepage}

\begin{figure}[H]
\centering
\includegraphics[width=0.9\textwidth]{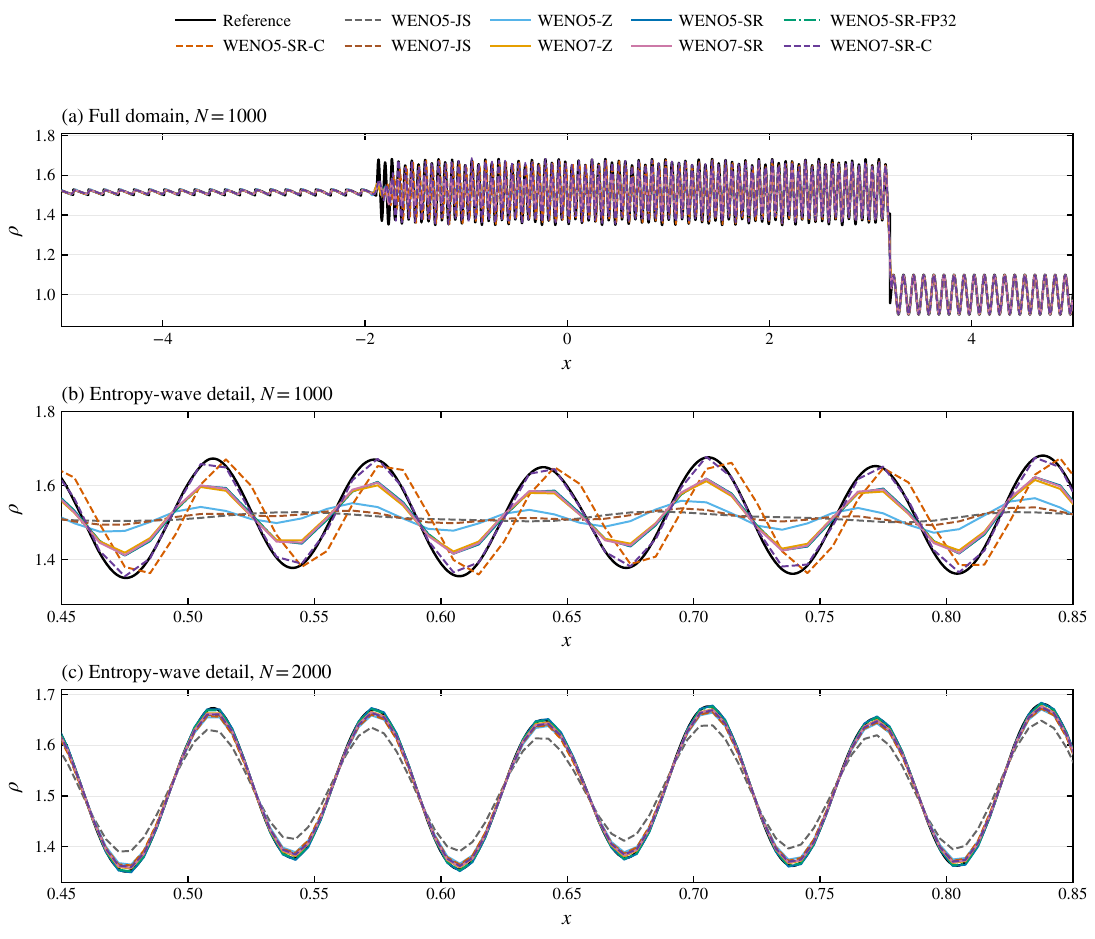}
\caption{Density for the Titarev--Toro problem at $t=5$ and CFL $0.8$. (a) Full profile at $N=1000$; (b,c) the same entropy-wave interval at $N=1000$ and $N=2000$, respectively. Black curves show the WENO5-JS reference on $20000$ cells.}
\label{fig:titarev_toro}
\end{figure}

\par\endgroup
\clearpage
\begingroup
\setlength{\intextsep}{6pt}
\setlength{\parskip}{3pt}
\setlength{\abovedisplayskip}{6pt}\setlength{\belowdisplayskip}{6pt}
{Table~\ref{tab:euler_1d_errors} shows that at $N=1000$, WENO7-SR-C gives the smallest density $L_1$ error. Its value of $4.898\times10^{-3}$ is about one quarter of the WENO7-Z error of $1.988\times10^{-2}$. At $N=2000$, WENO7-SR gives the smallest error, followed by WENO7-SR-C.}
\begin{table}[H]
\centering
\renewcommand{\baselinestretch}{1}
\fontsize{8.8}{10}\selectfont
\setlength{\tabcolsep}{6pt}
\renewcommand{\arraystretch}{1.01}
\begin{tabular}{lrrrr}
\toprule
\multirow{2}{*}{Method} & Sod & Lax & \multicolumn{2}{c}{Titarev--Toro} \\
\cmidrule(lr){4-5}
 & $N=400$ & $N=400$ & $N=1000$ & $N=2000$ \\
\midrule
WENO5-JS & $1.288\times10^{-3}$ & $3.788\times10^{-3}$ & $4.390\times10^{-2}$ & $1.200\times10^{-2}$ \\
WENO5-Z & $1.142\times10^{-3}$ & $3.022\times10^{-3}$ & $3.481\times10^{-2}$ & $3.678\times10^{-3}$ \\
WENO5-SR (FP64) & $1.011\times10^{-3}$ & $2.789\times10^{-3}$ & $1.753\times10^{-2}$ & $2.511\times10^{-3}$ \\
WENO5-SR (FP32) & $1.020\times10^{-3}$ & $2.834\times10^{-3}$ & $1.780\times10^{-2}$ & $2.022\times10^{-3}$ \\
WENO5-SR-C & $\mathbf{9.820\times10^{-4}}$ & $\mathbf{2.445\times10^{-3}}$ & $2.492\times10^{-2}$ & $3.644\times10^{-3}$ \\
\addlinespace[3pt]
WENO7-JS & $1.237\times10^{-3}$ & $3.223\times10^{-3}$ & $3.965\times10^{-2}$ & $2.783\times10^{-3}$ \\
WENO7-Z & $1.276\times10^{-3}$ & $3.327\times10^{-3}$ & $1.988\times10^{-2}$ & $2.034\times10^{-3}$ \\
WENO7-SR & $9.925\times10^{-4}$ & $2.603\times10^{-3}$ & $1.754\times10^{-2}$ & $\mathbf{1.434\times10^{-3}}$ \\
WENO7-SR-C & $1.003\times10^{-3}$ & $2.587\times10^{-3}$ & $\mathbf{4.898\times10^{-3}}$ & $1.680\times10^{-3}$ \\
\bottomrule
\end{tabular}
\caption{Density $L_1$ errors for the one-dimensional Euler tests. Sod and Lax use $N=400$ cells and CFL $0.6$; Titarev--Toro uses CFL $0.8$. The smallest error in each column is bold.}
\label{tab:euler_1d_errors}
\end{table}

\FloatBarrier
\subsection{Smooth Vortex Evolution}
\label{subsec:vortex_results}

We next extend the tests to the two-dimensional Euler equations. We first consider the classical isentropic vortex advection problem~\cite{HuShu1999} to assess convergence in smooth flow. The initial data are an isentropic perturbation of the uniform state $(\rho,u,v,p)=(1,1,1,1)$,
\begin{equation}
 u=1-\frac{\beta_{\mathrm v}}{2\pi}e^{(1-R^2)/2}y,\quad
 v=1+\frac{\beta_{\mathrm v}}{2\pi}e^{(1-R^2)/2}x,\quad
 T=1-\frac{(\gamma-1)\beta_{\mathrm v}^2}{8\gamma\pi^2}e^{1-R^2},\quad
 \frac{p}{\rho^\gamma}=1,
 \label{eq:vortex_initial_state}
\end{equation}
where $R^2=x^2+y^2$, $\beta_{\mathrm v}=5$ is the vortex strength,
$\gamma=1.4$, and $T=p/\rho$ is the nondimensional temperature.
The exact solution is the rigid translation of the initial profile with
velocity $(1,1)$.

\Needspace{7\baselineskip}
On the periodic domain $[-10,10]^2$, we advance to $t=2$
at CFL $0.4$ on $N\times N$ grids with $N=25,50,100,200$.
Let $\bar\rho_{ij}$ and $\bar\rho_{ij}^{\mathrm{ex}}$ denote the numerical
and exact density cell averages at the final time. The errors are
\begin{equation}
 L_1(\rho)=\frac{1}{N^2}\sum_{i,j=1}^{N}
   |\bar\rho_{ij}-\bar\rho_{ij}^{\mathrm{ex}}|,
 \qquad
 L_2(\rho)=\left[\frac{1}{N^2}\sum_{i,j=1}^{N}
   (\bar\rho_{ij}-\bar\rho_{ij}^{\mathrm{ex}})^2\right]^{1/2}.
 \label{eq:paper_rho_errors}
\end{equation}

{At fixed CFL, the WENO5 schemes with SSPRK3 and the WENO7 schemes with SSPRK4 exhibit third- and fourth-order convergence, respectively, as shown in Figure~\ref{fig:vortex_convergence}.}

\begin{figure}[H]
\centering
\includegraphics[width=0.86\textwidth]{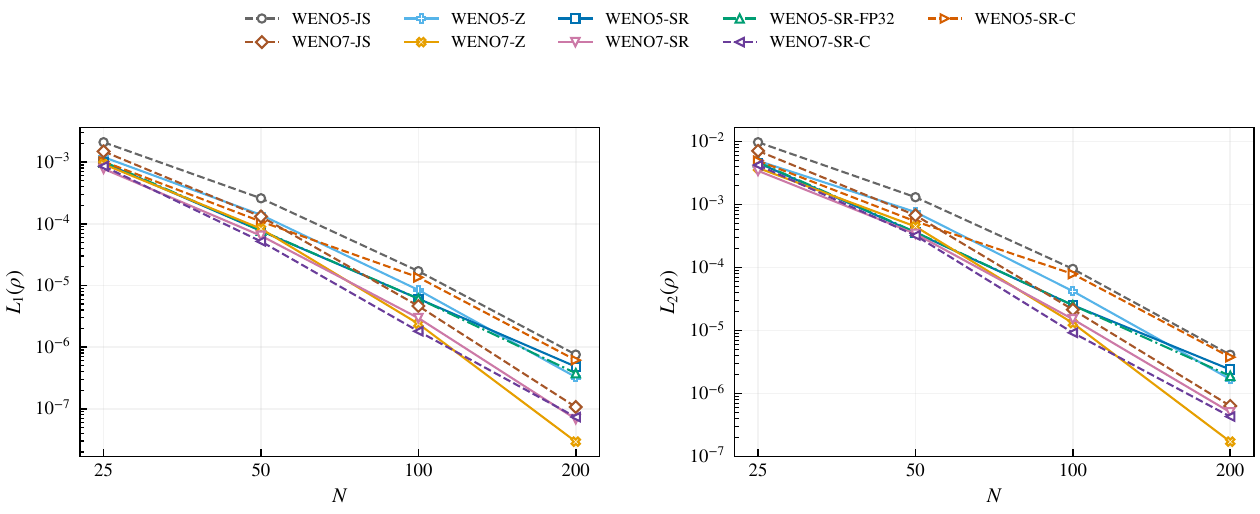}
\caption{Density-error convergence for the periodic isentropic vortex at $t=2$ and CFL $0.4$. Left: $L_1$; right: $L_2$.}
\label{fig:vortex_convergence}
\end{figure}
\par\endgroup
\clearpage
\begingroup
\setlength{\intextsep}{3pt}
\setlength{\parskip}{2pt}
Table~\ref{tab:vortex_convergence} shows that WENO5-SR gives similar errors and convergence rates with FP32 and FP64 inference. On the finest mesh, SR and SR-C outperform JS at both orders, and WENO-Z gives the smallest errors at each order. The ranking depends on the flow. In the one-dimensional Euler tests in Table~\ref{tab:euler_1d_errors}, WENO7-JS gives smaller density $L_1$ errors than WENO7-Z for Sod and Lax. Both WENO7-SR and WENO7-SR-C improve on WENO7-Z in all four comparisons.
\begin{table}[H]
\centering
\renewcommand{\baselinestretch}{1}
\fontsize{8.5}{9.5}\selectfont
\setlength{\tabcolsep}{2.4pt}
\renewcommand{\arraystretch}{1.01}
\begin{tabular}{|>{\centering\arraybackslash}m{4.0cm}|>{\centering\arraybackslash}m{1.6cm}|>{\centering\arraybackslash}m{2.2cm}|>{\centering\arraybackslash}m{1.1cm}|>{\centering\arraybackslash}m{2.2cm}|>{\centering\arraybackslash}m{1.1cm}|}
\hline
Method & Mesh & $L_1(\rho)$ & Order & $L_2(\rho)$ & Order \\
\hline
\multirow{4}{*}{\textbf{WENO5-JS}} & $25\times25$ & 2.095e-03 & -- & 9.741e-03 & -- \\
 & $50\times50$ & 2.585e-04 & 3.02 & 1.307e-03 & 2.90 \\
 & $100\times100$ & 1.705e-05 & 3.92 & 9.508e-05 & 3.78 \\
 & $200\times200$ & 7.565e-07 & 4.49 & 4.128e-06 & 4.53 \\
\hline
\multirow{4}{*}{\textbf{WENO5-Z}} & $25\times25$ & 1.204e-03 & -- & 4.939e-03 & -- \\
 & $50\times50$ & 1.394e-04 & 3.11 & 7.597e-04 & 2.70 \\
 & $100\times100$ & 8.441e-06 & 4.05 & 4.213e-05 & 4.17 \\
 & $200\times200$ & 3.271e-07 & 4.69 & 1.688e-06 & 4.64 \\
\hline
\multirow{4}{*}{\textbf{WENO5-SR (FP64)}} & $25\times25$ & 9.822e-04 & -- & 4.597e-03 & -- \\
 & $50\times50$ & 7.645e-05 & 3.68 & 3.577e-04 & 3.68 \\
 & $100\times100$ & 6.093e-06 & 3.65 & 2.519e-05 & 3.83 \\
 & $200\times200$ & 4.825e-07 & 3.66 & 2.400e-06 & 3.39 \\
\hline
\multirow{4}{*}{\textbf{WENO5-SR (FP32)}} & $25\times25$ & 1.017e-03 & -- & 4.715e-03 & -- \\
 & $50\times50$ & 7.741e-05 & 3.72 & 3.647e-04 & 3.69 \\
 & $100\times100$ & 6.118e-06 & 3.66 & 2.522e-05 & 3.85 \\
 & $200\times200$ & 3.777e-07 & 4.02 & 1.899e-06 & 3.73 \\
\hline
\multirow{4}{*}{\textbf{WENO5-SR-C}} & $25\times25$ & 1.020e-03 & -- & 4.955e-03 & -- \\
 & $50\times50$ & 1.086e-04 & 3.23 & 5.396e-04 & 3.20 \\
 & $100\times100$ & 1.353e-05 & 3.01 & 7.901e-05 & 2.77 \\
 & $200\times200$ & 6.150e-07 & 4.46 & 3.779e-06 & 4.39 \\
\hline
\multirow{4}{*}{\textbf{WENO7-JS}} & $25\times25$ & 1.487e-03 & -- & 7.105e-03 & -- \\
 & $50\times50$ & 1.308e-04 & 3.51 & 6.750e-04 & 3.40 \\
 & $100\times100$ & 4.642e-06 & 4.82 & 2.149e-05 & 4.97 \\
 & $200\times200$ & 1.070e-07 & 5.44 & 6.362e-07 & 5.08 \\
\hline
\multirow{4}{*}{\textbf{WENO7-Z}} & $25\times25$ & 9.247e-04 & -- & 3.808e-03 & -- \\
 & $50\times50$ & 8.301e-05 & 3.48 & 4.474e-04 & 3.09 \\
 & $100\times100$ & 2.390e-06 & 5.12 & 1.311e-05 & 5.09 \\
 & $200\times200$ & 2.933e-08 & 6.35 & 1.720e-07 & 6.25 \\
\hline
\multirow{4}{*}{\textbf{WENO7-SR}} & $25\times25$ & 7.766e-04 & -- & 3.424e-03 & -- \\
 & $50\times50$ & 6.400e-05 & 3.60 & 3.430e-04 & 3.32 \\
 & $100\times100$ & 2.962e-06 & 4.43 & 1.514e-05 & 4.50 \\
 & $200\times200$ & 6.826e-08 & 5.44 & 5.048e-07 & 4.91 \\
\hline
\multirow{4}{*}{\textbf{WENO7-SR-C}} & $25\times25$ & 8.564e-04 & -- & 4.226e-03 & -- \\
 & $50\times50$ & 5.171e-05 & 4.05 & 3.231e-04 & 3.71 \\
 & $100\times100$ & 1.809e-06 & 4.84 & 9.225e-06 & 5.13 \\
 & $200\times200$ & 7.342e-08 & 4.62 & 4.301e-07 & 4.42 \\
\hline
\end{tabular}
\caption{Density errors and observed orders for the periodic isentropic vortex at $t=2$ and CFL $0.4$.}
\label{tab:vortex_convergence}
\end{table}

\FloatBarrier
\subsection{Two-dimensional Riemann problems}
\label{subsec:riemann_results}

{We consider four two-dimensional
Riemann problems~\cite{SchulzRinne1993Riemann}. The initial states for
Cases~1--4 correspond to configurations~3--6 of Kurganov and
Tadmor~\cite{KurganovTadmor2002}, respectively.}
The initial discontinuities lie along $x=0.5$ and $y=0.5$ on $[0,1]^2$.
{Table~\ref{tab:riemann_states} lists
the initial primitive states $(\rho_k,u_k,v_k,p_k)$ and the output times
used in this study. The indices $k=1,2,3,4$ denote the upper-right,
upper-left, lower-left, and lower-right quadrants, respectively.} All calculations use a
$400\times400$ mesh, CFL $0.4$, and outflow boundary conditions.

\begin{table}[H]
\centering
\small
\setlength{\tabcolsep}{3pt}
\renewcommand{\arraystretch}{1.12}
\begin{adjustbox}{max width=\textwidth}
\begin{tabular}{cccccc}
\toprule
Case & State 1 & State 2 & State 3 & State 4 & $t_{\mathrm{out}}$ \\
\midrule
1 & $(1.5,\phantom{-}0.00,\phantom{-}0.0,1.5)$ & $(0.5323,\phantom{-}1.2060,0.0,0.30)$ & $(0.138,\phantom{-}1.2060,1.2060,0.029)$ & $(0.5323,\phantom{-}0.00,\phantom{-}1.2060,0.30)$ & $0.50$ \\
2 & $(1.1,\phantom{-}0.00,\phantom{-}0.0,1.1)$ & $(0.5065,\phantom{-}0.8939,0.0,0.35)$ & $(1.100,\phantom{-}0.8939,0.8939,1.100)$ & $(0.5065,\phantom{-}0.00,\phantom{-}0.8939,0.35)$ & $0.25$ \\
3 & $(1.0,-0.75,-0.5,1.0)$ & $(2.0000,-0.7500,0.5,1.00)$ & $(1.000,\phantom{-}0.7500,0.5000,1.000)$ & $(3.0000,\phantom{-}0.75,-0.5000,1.00)$ & $0.23$ \\
4 & $(1.0,\phantom{-}0.75,-0.5,1.0)$ & $(2.0000,\phantom{-}0.7500,0.5,1.00)$ & $(1.000,-0.7500,0.5000,1.000)$ & $(3.0000,-0.75,-0.5000,1.00)$ & $0.30$ \\
\bottomrule
\end{tabular}
\end{adjustbox}
\caption{Initial primitive states $(\rho,u,v,p)$ and output times for the
 two-dimensional Riemann problems.}
\label{tab:riemann_states}
\end{table}

\FloatBarrier
\par\endgroup
\clearpage
\begingroup
\setlength{\intextsep}{10pt}
\setlength{\parskip}{4pt}
The following figures compare nine schemes in a $3\times3$ layout: WENO5-JS, WENO5-Z, both WENO5-SR precision variants, WENO5-SR-C, WENO7-JS, WENO7-Z, WENO7-SR, and WENO7-SR-C. All panels share the same pressure scale and density-contour levels within each case.

For Case~1, Figure~\ref{fig:riemann_case1} shows similar overall flow structures for all schemes, with clear differences in the small-scale structures along the jet and its shear layers. The FP32 and FP64 WENO5-SR solutions are nearly identical and resolve richer roll-up structures than WENO5-JS. WENO7-SR and WENO7-SR-C resolve more secondary roll-ups than WENO7-JS and WENO7-Z.

\begin{figure}[H]
\centering
\includegraphics[width=0.96\textwidth]{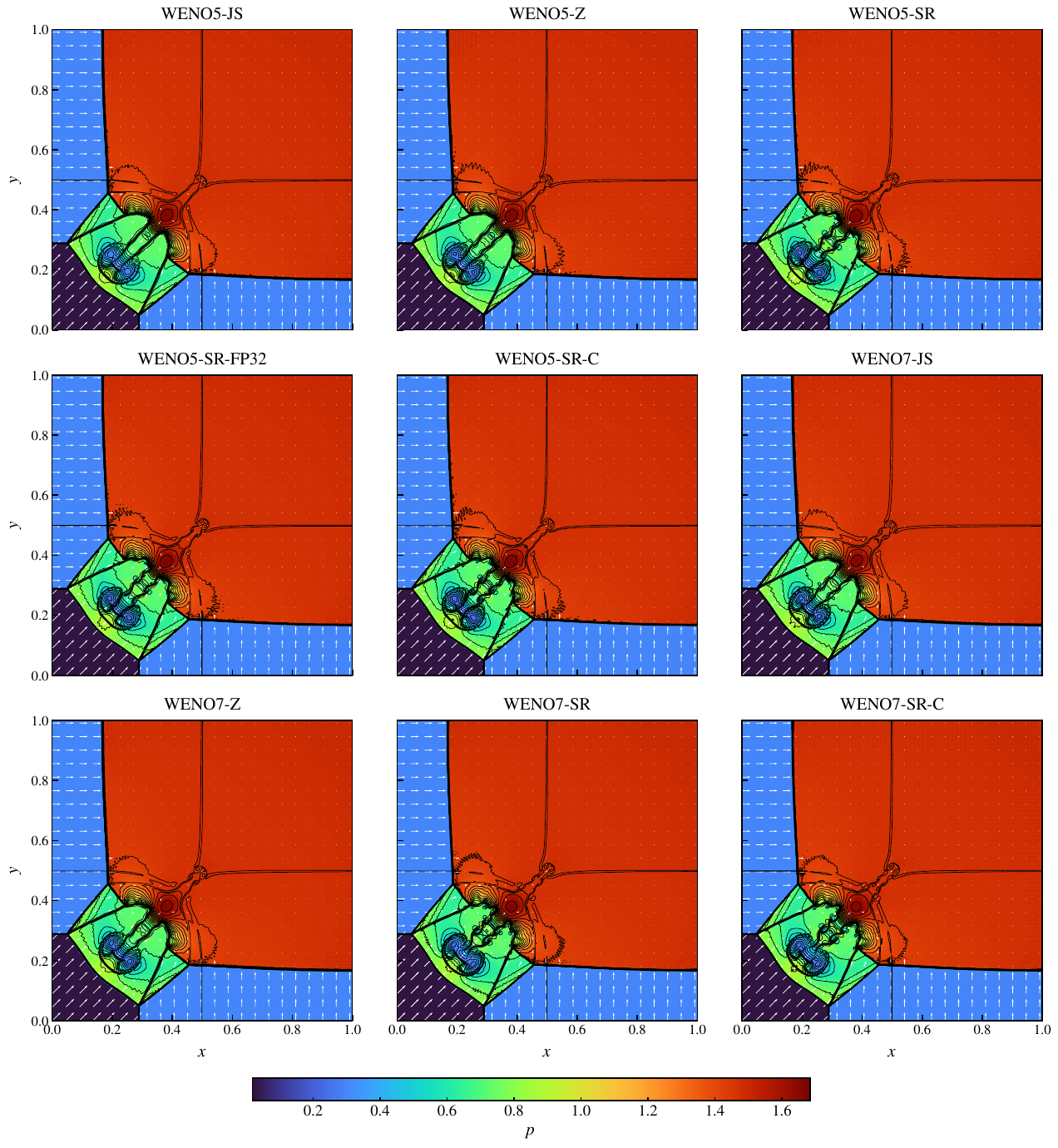}
\caption{Two-dimensional Riemann Case~1 at $t=0.50$ on $400\times400$ cells. Colour denotes pressure; the 32 equally spaced black density contours span $0.13\leq\rho\leq1.78$.{ White arrows show the velocity field.}}
\label{fig:riemann_case1}
\end{figure}

\clearpage
\setlength{\intextsep}{19pt}
\setlength{\parskip}{6pt}
For Case~2, Figure~\ref{fig:riemann_case2} shows nearly identical large-scale wave patterns for all nine schemes. WENO7-Z and WENO5-SR-C exhibit more pronounced undulations in the interior density contours, particularly in the lower-left part of the lens-shaped interaction region. {WENO5-SR, WENO7-SR, and \mbox{WENO7-SR-C} show weaker undulations in the same region.}

\begin{figure}[H]
\centering
\includegraphics[width=\textwidth]{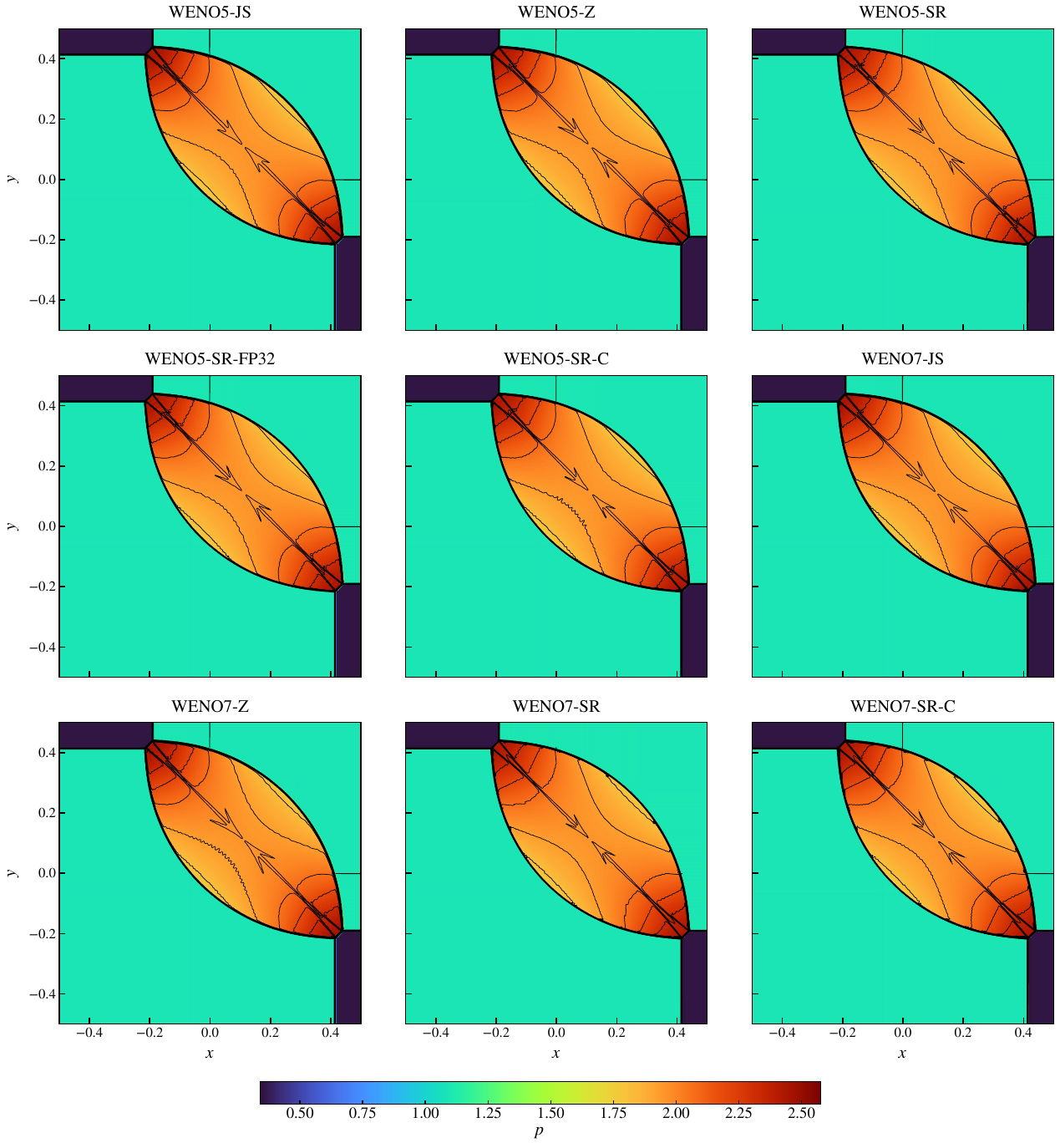}
\caption{Two-dimensional Riemann Case~2 at $t=0.25$ on $400\times400$ cells. Colour denotes pressure; the 19 equally spaced black density contours span $.64\leq\rho\leq1.92$. Coordinates are centred at the initial quadrant intersection.}
\label{fig:riemann_case2}
\end{figure}

\clearpage
\setlength{\intextsep}{31pt}
\setlength{\parskip}{7pt}
For Case~3, Figure~\ref{fig:riemann_case3} shows two principal vortices on either side of the central high-pressure region. {Near the upper-left edge of this region, all four learned schemes with FP64 inference resolve a secondary vortex separated from the shear layer. With FP32 inference, WENO5-SR shows a thin neck connecting the two.}

\begin{figure}[H]
\centering
\includegraphics[width=\textwidth]{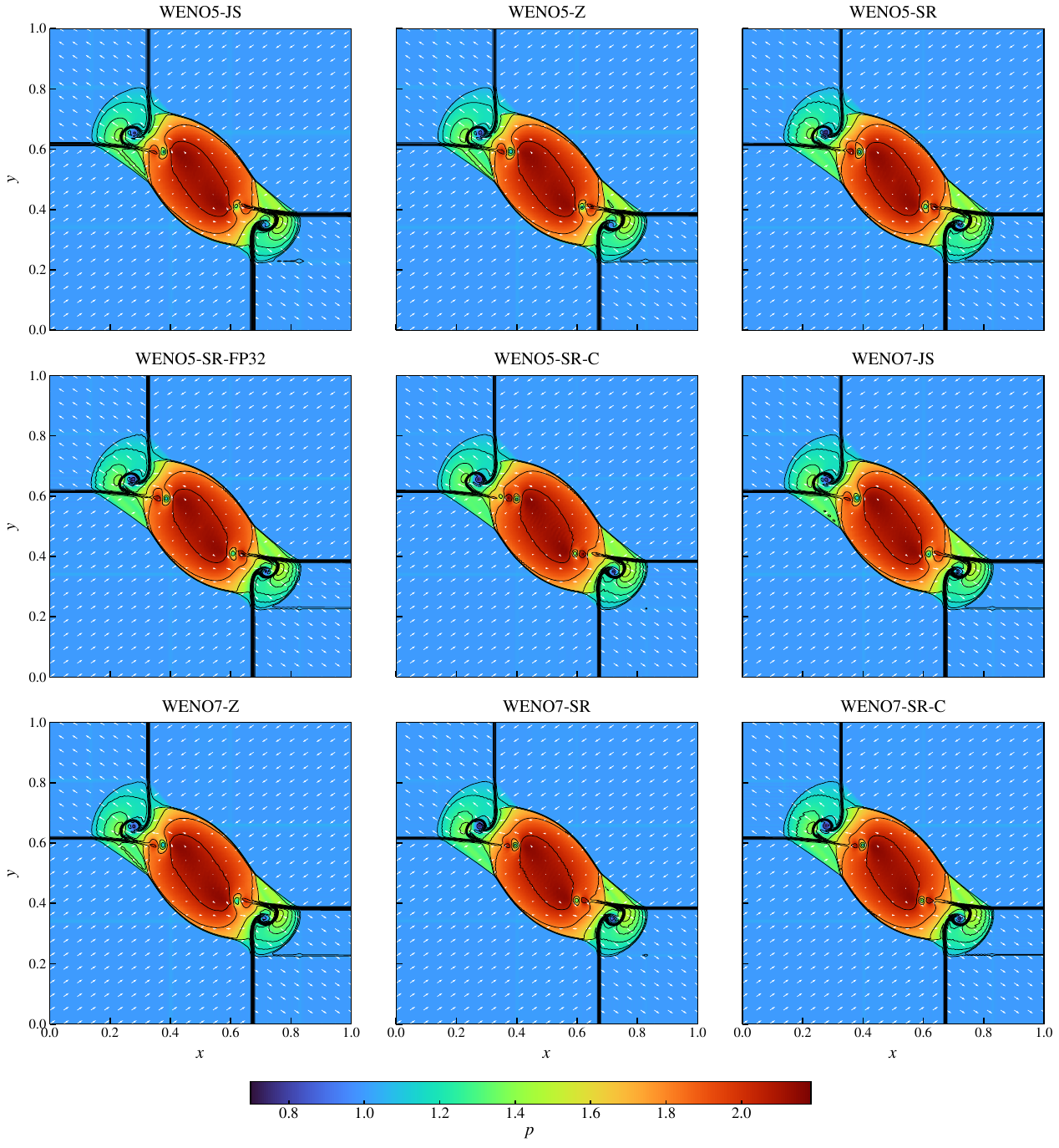}
\caption{Two-dimensional Riemann Case~3 at $t=0.23$ on $400\times400$ cells. Colour denotes pressure; the 21 equally spaced black density contours span $1.10\leq\rho\leq3.90$.{ White arrows show the velocity field.}}
\label{fig:riemann_case3}
\end{figure}

\clearpage
\setlength{\intextsep}{29pt}
\setlength{\parskip}{7pt}
For Case~4, Figure~\ref{fig:riemann_case4} shows similar large-scale flow patterns for all schemes, including clockwise rotation and a central low-pressure region. WENO7-Z exhibits more pronounced oscillations in the density contours near the rolled-up layers. WENO7-SR preserves the main flow structures while reducing the contour undulations in these regions.

\begin{figure}[H]
\centering
\includegraphics[width=\textwidth]{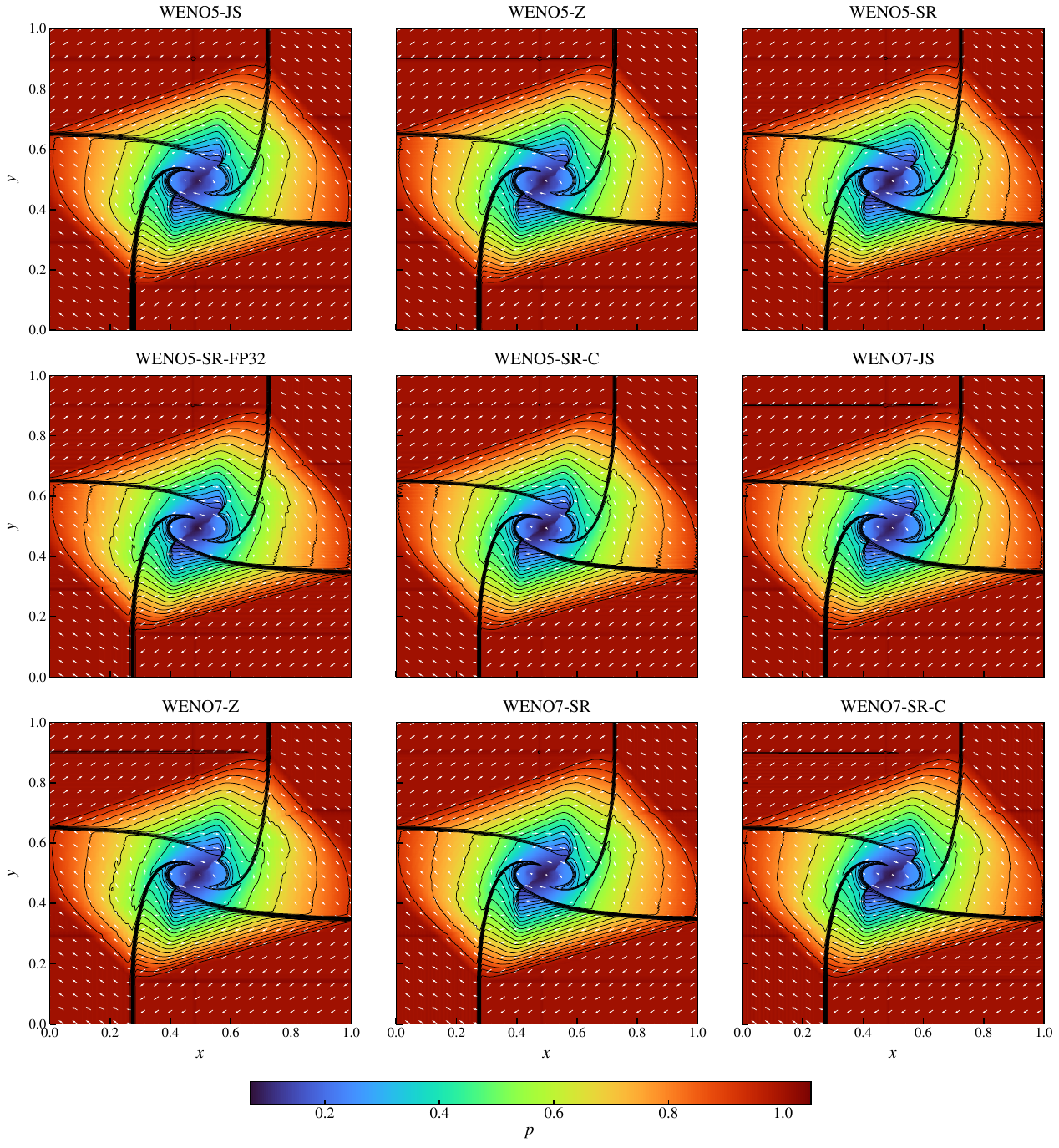}
\caption{Two-dimensional Riemann Case~4 at $t=0.30$ on $400\times400$ cells. Colour denotes pressure; the 25 equally spaced black density contours span $.54\leq\rho\leq2.94$.{ White arrows show the velocity field.}}
\label{fig:riemann_case4}
\end{figure}

\par\endgroup
\clearpage
\begingroup
\setlength{\intextsep}{6pt}
\setlength{\parskip}{3pt}
\setlength{\abovedisplayskip}{6pt}\setlength{\belowdisplayskip}{6pt}

\subsection{Double Mach reflection}
\label{subsec:double_mach_status}

We consider the classical double Mach reflection
problem~\cite{Castro2011HighOrderWENOZ,WoodwardColella1984} to assess the
resolution of strong shocks and secondary vortices~\cite{ShiZhangShu2003}. A Mach~10 shock
is initially inclined at $60^\circ$ to the lower boundary and intersects
it at $x=1/6$. On $[0,4]\times[0,1]$, the initial primitive states are
\begin{equation}
 (\rho,u,v,p)(x,y,0)=
 \begin{cases}
 (8,\,4.125\sqrt{3},\,-4.125,\,116.5), & x<1/6+y/\sqrt{3},\\
 (1.4,\,0,\,0,\,1), & x\geq1/6+y/\sqrt{3},
 \end{cases}
 \label{eq:double_mach_initial_state}
\end{equation}
with $\gamma=1.4$. The post-shock state is prescribed at the left boundary
and along $y=0$, $x<1/6$; the remaining lower boundary is reflecting.
The top boundary follows the exact motion of the incident shock, and the
right boundary is transmissive. All methods use a $1200\times300$ mesh
and CFL $0.4$ and are advanced to $t=0.2$.

Figure~\ref{fig:double_mach_weno5} compares the WENO5 solutions. All five schemes capture the same principal shock pattern, including the incident shock, Mach stem, and reflected shocks. {In the enlarged view, WENO5-SR in both precisions and WENO5-SR-C resolve the secondary vortices along the slip line and in the wall jet more clearly than WENO5-JS and WENO5-Z. This is consistent with lower numerical dissipation on this mesh.}

\begin{figure}[H]
\centering
\includegraphics[width=0.727\textwidth]{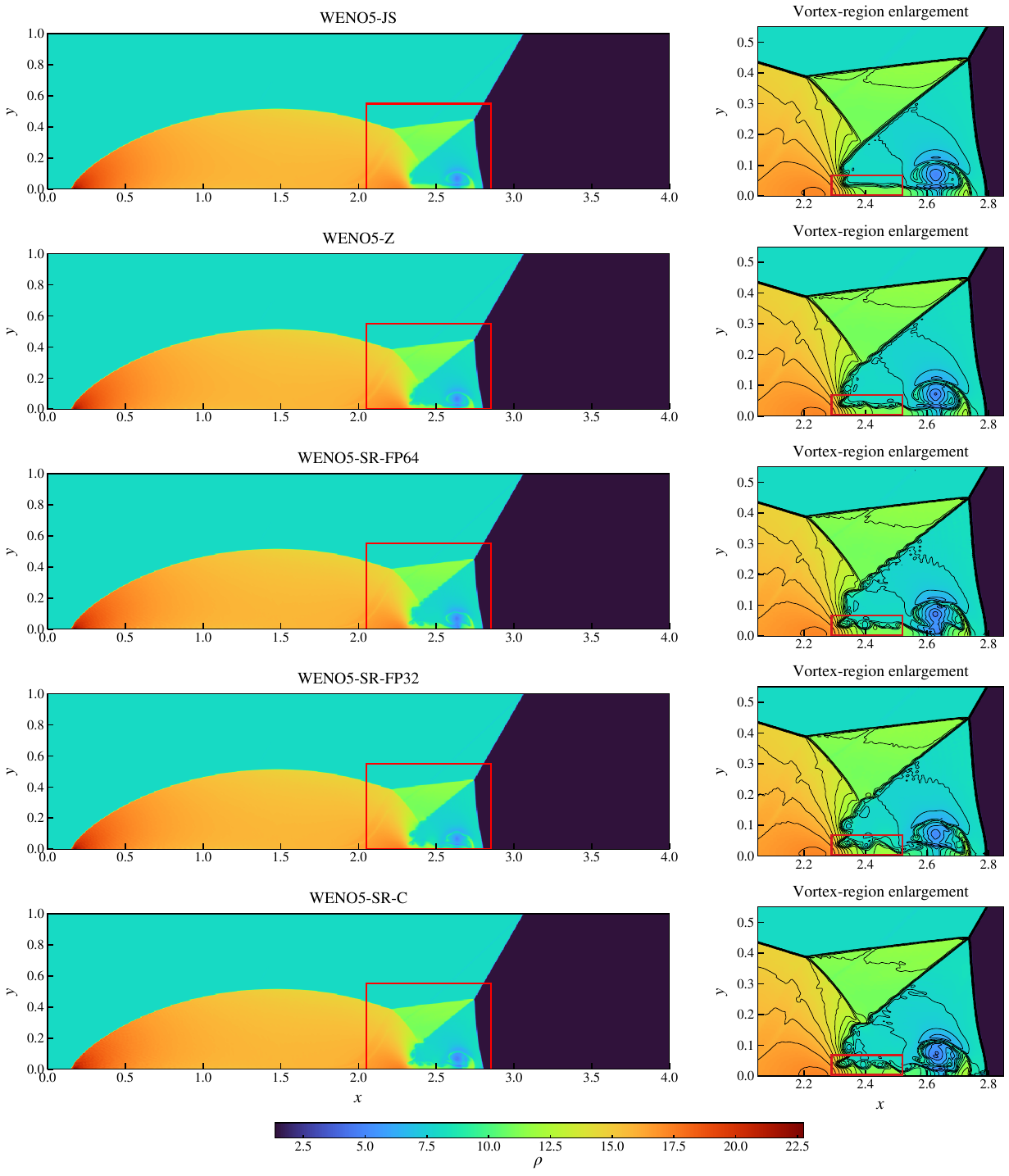}
\caption{Double Mach reflection for WENO5 on $1200\times300$ cells at $t=0.2$ and CFL $0.4$. Each row shows the full density field (left) and $2.05\leq x\leq2.85$, $0\leq y\leq0.55$ (right), with 29 equally spaced density contours. Both reconstruction orders share one colour scale and contour levels. Red boxes mark the enlarged region in the full-field panels and the same near-wall region in the enlarged panels.}
\label{fig:double_mach_weno5}
\end{figure}

\par\endgroup
\clearpage
\begingroup
\setlength{\intextsep}{16pt}
\setlength{\parskip}{6pt}

Figure~\ref{fig:double_mach_weno7} shows that WENO7-SR resolves clearer roll-ups along the slip line and a more developed sequence of secondary vortices within the wall jet than WENO7-JS and WENO7-Z. In the near-wall region marked by the red boxes, WENO5-SR-C and WENO7-SR resolve three vortex roll-ups at similar locations. The arrangement of these near-wall vortices agrees qualitatively with the high-order WENO-Z results reported by Castro et al.~\cite{Castro2011HighOrderWENOZ}.

\begin{figure}[H]
\centering
\includegraphics[width=\textwidth]{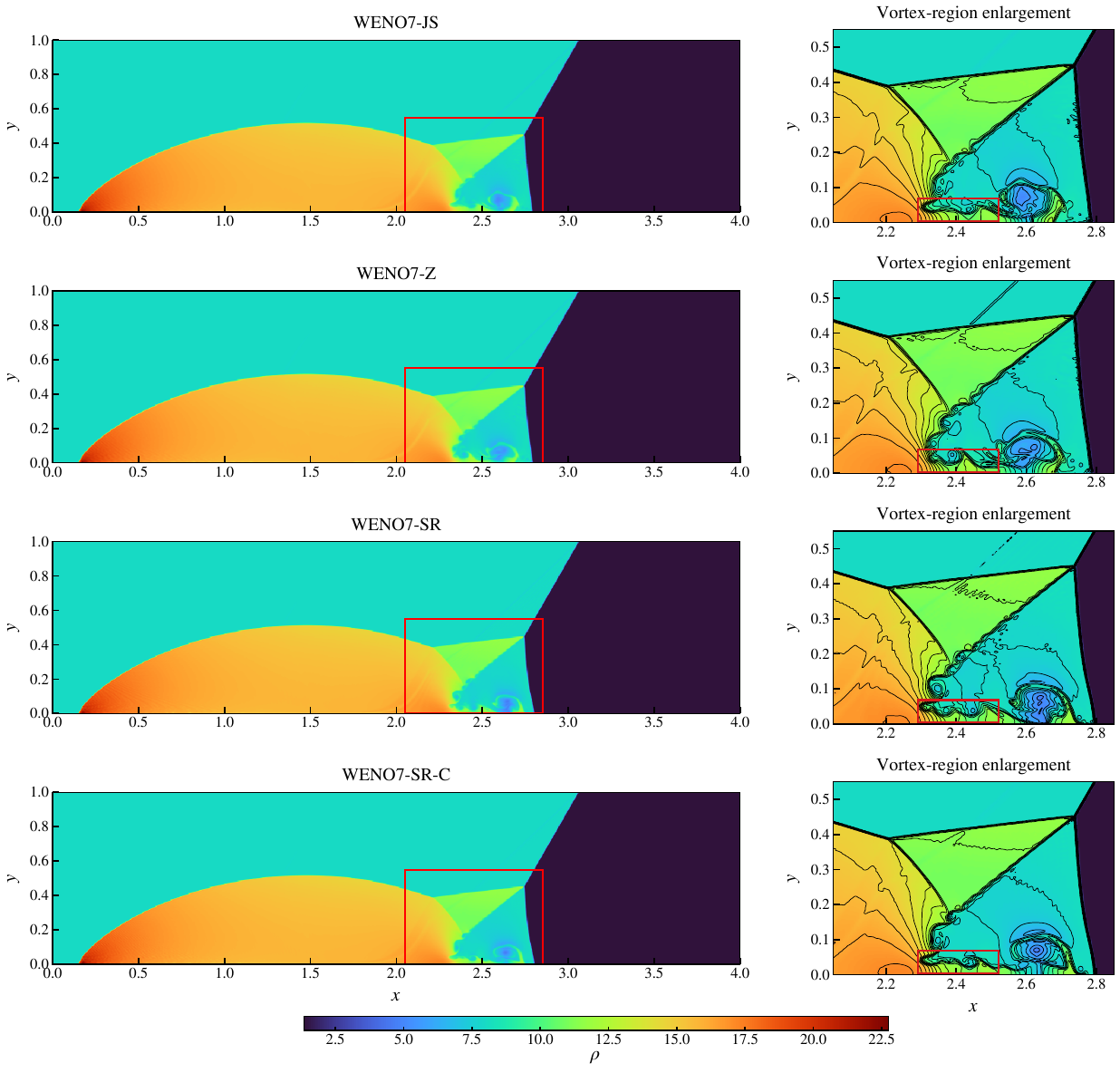}
\caption{Double Mach reflection for WENO7 on $1200\times300$ cells at $t=0.2$ and CFL $0.4$. Each row shows the full density field (left) and $2.05\leq x\leq2.85$, $0\leq y\leq0.55$ (right), with 29 equally spaced density contours. Both reconstruction orders share one colour scale and contour levels. Red boxes mark the enlarged region in the full-field panels and the same near-wall region in the enlarged panels.}
\label{fig:double_mach_weno7}
\end{figure}
\par\endgroup

\FloatBarrier
\subsection{Shock--bubble interaction}
\label{subsec:shock_bubble_results}

We consider a planar shock interacting with a light-density circular bubble,
following the single-gas model of Bagabir and
Drikakis~\cite{Bagabir2001ShockBubble}. This test examines the resolution of
interfaces and vortical structures under weak and strong incident shocks~\cite{Ranjan2011ShockBubble}.

\clearpage
\begingroup
\linespread{1.045}\selectfont
\setlength{\intextsep}{9pt}
\setlength{\parskip}{6pt}
\setlength{\abovedisplayskip}{14pt}\setlength{\belowdisplayskip}{14pt}
The domain is $[0,0.225]\times[0,0.089]$, with $\gamma=1.4$ throughout.
The bubble has radius $R=0.025$ and centre $(x_c,y_c)=(0.035,0.0445)$.
The undisturbed ambient gas and the bubble have primitive states
\begin{equation}
 (\rho,u,v,p)_{\mathrm{a}}=(1.29,0,0,101325),\qquad
 (\rho,u,v,p)_{\mathrm{b}}=(0.214,0,0,101325).
 \label{eq:shock_bubble_2d_states}
\end{equation}
Initially, the shock lies at $x_s=0.005$ and propagates in the positive
$x$-direction. The state for $x<x_s$ follows from the Rankine--Hugoniot
relations for the prescribed shock Mach number $M_s$.
We use $M_s=1.22$ and $M_s=3$, with output times
$t=6\times10^{-4}$ and $t=10^{-4}$, respectively.
All nine methods use a $1000\times396$ mesh, CFL $0.4$, and transmissive
boundary conditions. {For each case, we compare all nine solutions with the same reference solution, computed on a $2000\times791$ mesh using the classical WENO7-JS scheme.}

All shock--bubble schlieren plots use the density-based intensity
\begin{equation}
 \mathcal S(\rho)=\exp\!\left[
 -\frac{5\sqrt{(D_x\rho)^2+(D_y\rho)^2}}
 {2000\max(\rho,10^{-16})}\right],
 \label{eq:shock_bubble_schlieren}
\end{equation}
where $D_x\rho$ and $D_y\rho$ denote the discrete density gradients in the $x$- and $y$-directions, respectively.

For $M_s=1.22$, Figure~\ref{fig:shock_bubble_ma122_overview} shows that all schemes capture the deformed bubble and two main vortices. {Small-scale roll-ups along the bubble interface are visible in the fine-grid reference solution and are particularly pronounced in WENO7-SR and WENO7-SR-C.}

\begin{figure}[H]
\centering
\includegraphics[width=\textwidth]{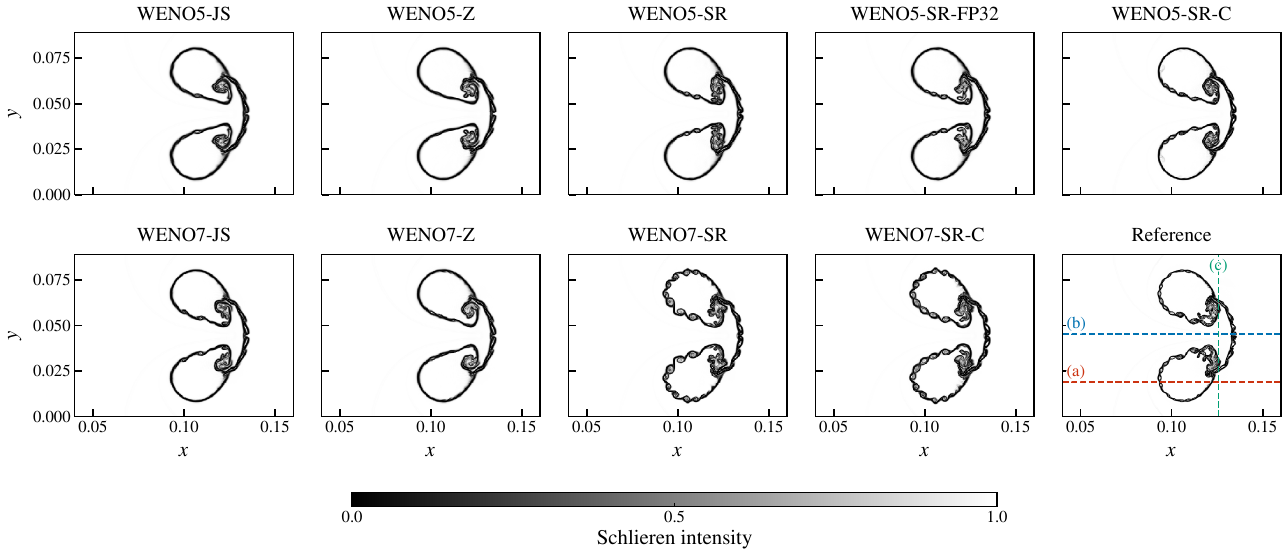}
\caption{Numerical schlieren for the two-dimensional $M_s=1.22$ interaction at $t=6\times10^{-4}$. The nine schemes use $1000\times396$ cells; the WENO7-JS reference uses $2000\times791$. All panels use {\autoref{eq:shock_bubble_schlieren}}. Dashed lines in the reference panel locate the density cuts.}
\label{fig:shock_bubble_ma122_overview}
\end{figure}

The local density error is
\begin{equation}
L_1(\rho)=\frac{1}{N_{\mathrm{cut}}}\sum_{m=1}^{N_{\mathrm{cut}}}|\rho_{h,m}-\rho_{\mathrm{ref},m}|.
\label{eq:shock_bubble_2d_line_error}
\end{equation}
The reference density is conservatively restricted to the comparison mesh before extracting profiles at matching locations.

\clearpage
\setlength{\intextsep}{7pt}
\setlength{\parskip}{4pt}
The density profiles in Figure~\ref{fig:shock_bubble_ma122_linecuts} further illustrate the improved local resolution. In Figure~\ref{fig:shock_bubble_ma122_linecuts}(b), WENO7-SR and WENO7-SR-C reproduce the depth and width of the narrow density trough more accurately, whereas the corresponding JS and Z schemes give a substantially shallower minimum. WENO7-SR also shows less numerical smearing of the steep transition in Figure~\ref{fig:shock_bubble_ma122_linecuts}(a) and the low-density structures in Figure~\ref{fig:shock_bubble_ma122_linecuts}(c). WENO7-SR-C exhibits small overshoots and undershoots near the transition in Figure~\ref{fig:shock_bubble_ma122_linecuts}(a). Table~\ref{tab:shock_bubble_linecut_l1} shows that WENO7-SR gives the smallest $L_1$ error on all three cuts for this case.

\begin{figure}[H]
\centering
\includegraphics[width=\textwidth]{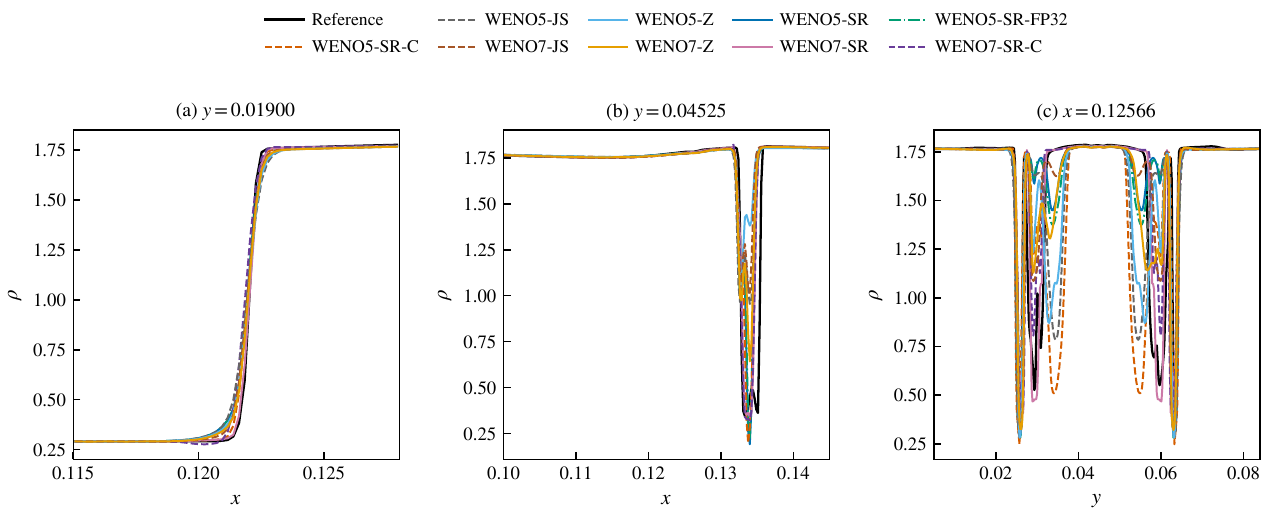}
\caption{Density profiles for $M_s=1.22$. Black curves are the reference conservatively restricted to the comparison mesh. (a) $y=0.01900$, $0.115\leq x\leq0.128$; (b) $y=0.04525$, $0.100\leq x\leq0.145$; (c) $x=0.12566$, $0.005\leq y\leq0.084$.}
\label{fig:shock_bubble_ma122_linecuts}
\end{figure}

For $M_s=3$, Figure~\ref{fig:shock_bubble_ma3_overview} shows similar large-scale vortical structures and wave patterns across all schemes. WENO7-SR and WENO7-SR-C resolve clearer small-scale roll-ups along the outer interface of the interaction region, with a spatial distribution similar to the fine-grid reference solution. Some roll-ups produced by the other schemes are weaker or displaced relative to the reference.

\begin{figure}[H]
\centering
\includegraphics[width=\textwidth]{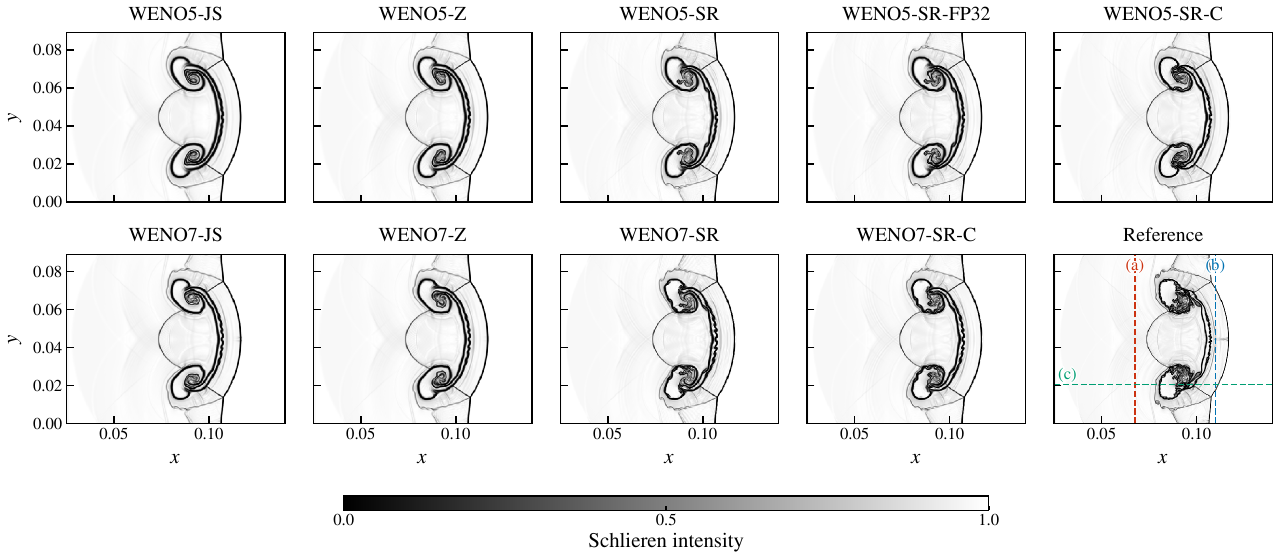}
\caption{Numerical schlieren for the two-dimensional $M_s=3$ interaction at $t=10^{-4}$. The nine schemes use $1000\times396$ cells; the WENO7-JS reference uses $2000\times791$. All panels use {\autoref{eq:shock_bubble_schlieren}}. Dashed lines in the reference panel locate the density cuts.}
\label{fig:shock_bubble_ma3_overview}
\end{figure}

\clearpage
\setlength{\intextsep}{8pt}
\setlength{\parskip}{5pt}
Figure~\ref{fig:shock_bubble_ma3_linecuts}(a) shows that the two WENO7 learned schemes reproduce the broad density trough and its shoulders more accurately. Figures~\ref{fig:shock_bubble_ma3_linecuts}(b,c) further compare the steep transitions and local structures in the low-density region; both schemes give smaller $L_1$ errors than the corresponding JS and Z schemes on these two cuts, as reported in Table~\ref{tab:shock_bubble_linecut_l1}.

\begin{figure}[H]
\centering
\includegraphics[width=.98\textwidth]{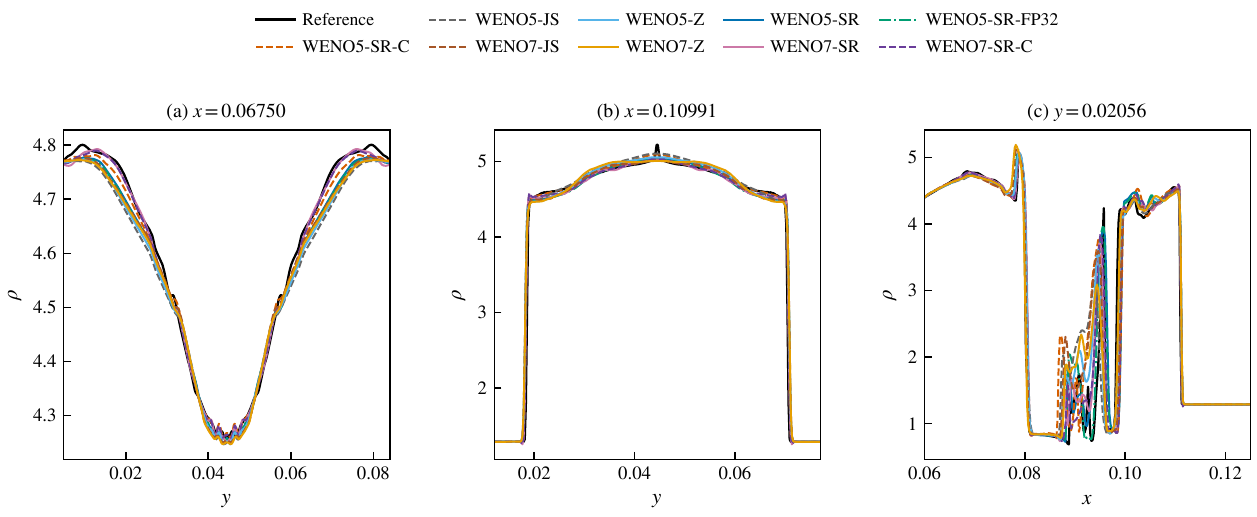}
\caption{Density profiles for $M_s=3$. Black curves are the reference conservatively restricted to the comparison mesh. (a) $x=0.06750$, $0.005\leq y\leq0.084$; (b) $x=0.10991$, $0.012\leq y\leq0.077$; (c) $y=0.02056$, $0.060\leq x\leq0.125$.}
\label{fig:shock_bubble_ma3_linecuts}
\end{figure}

At the two different Mach numbers, the FP64 and FP32 WENO5-SR models reproduce the same principal features in the schlieren fields and density profiles. Both models also give lower $L_1$ errors than WENO5-JS and WENO5-Z on all six cuts.

Table~\ref{tab:shock_bubble_linecut_l1} reports all results.
\FloatBarrier
\par\endgroup
\begingroup
\setlength{\intextsep}{7pt}
\setlength{\parskip}{4pt}
\begin{table}[H]
\centering
\renewcommand{\baselinestretch}{1}
\small
\setlength{\tabcolsep}{2.4pt}
\renewcommand{\arraystretch}{1.1}
\begin{tabular}{ccrrrrrrrrr}
\toprule
\multirow{2}{*}{$M_s$} & \multirow{2}{*}{Cut} & \multicolumn{5}{c}{WENO5} & \multicolumn{4}{c}{WENO7} \\
\cmidrule(lr){3-7}\cmidrule(lr){8-11}
 & & JS & Z & \shortstack{SR\\(FP64)} & \shortstack{SR\\(FP32)} & SR-C & JS & Z & SR & SR-C \\
\midrule
\multirow{3}{*}{1.22} & (a) & 3.058e-02 & 2.432e-02 & 2.405e-02 & 2.292e-02 & 1.492e-02 & 2.156e-02 & 2.097e-02 & \textbf{7.503e-03} & 2.191e-02 \\
 & (b) & 6.233e-02 & 7.168e-02 & 4.680e-02 & 4.843e-02 & 4.320e-02 & 6.177e-02 & 5.294e-02 & \textbf{3.022e-02} & 3.132e-02 \\
 & (c) & 2.146e-01 & 1.714e-01 & 1.530e-01 & 1.568e-01 & 2.219e-01 & 1.045e-01 & 1.192e-01 & \textbf{6.743e-02} & 9.203e-02 \\
\addlinespace[3pt]
\multirow{3}{*}{3.00} & (a) & 2.979e-02 & 2.489e-02 & 1.977e-02 & 2.116e-02 & 1.275e-02 & 2.082e-02 & 2.361e-02 & 8.968e-03 & \textbf{8.193e-03} \\
 & (b) & 7.094e-02 & 7.127e-02 & 6.020e-02 & 6.430e-02 & 4.461e-02 & 6.078e-02 & 7.534e-02 & 4.559e-02 & \textbf{4.002e-02} \\
 & (c) & 2.247e-01 & 1.902e-01 & 1.766e-01 & 1.622e-01 & 2.434e-01 & 2.179e-01 & 1.917e-01 & \textbf{1.484e-01} & 1.560e-01 \\
\bottomrule
\end{tabular}
\caption{Local density $L_1$ errors for the two-dimensional shock--bubble profiles. Cuts (a)--(c) follow Figures~\ref{fig:shock_bubble_ma122_linecuts} and~\ref{fig:shock_bubble_ma3_linecuts}. The smallest error in each row is bold.}
\label{tab:shock_bubble_linecut_l1}
\end{table}

\FloatBarrier
\subsection{Three-dimensional shock--bubble interaction}
\label{subsec:shock_bubble_3d_results}

We extend the $M_s=3$ case to a spherical bubble to assess the direct transfer
of WENO-SR from one-dimensional scalar advection to three-dimensional Euler
flow, without retraining. The initial gas states, shock position $x_s$, and
bubble radius $R$ are those in Section~\ref{subsec:shock_bubble_results}, with
$w=0$ initially. The computational domain and bubble centre are
\begin{equation}
 \Omega=[0,0.225]\times[0,0.089]\times[0,0.089],\qquad
 (x_c,y_c,z_c)=(0.035,0.0445,0.0445).
\end{equation}
All nine methods use a $224\times88\times88$ mesh, CFL $0.25$, transmissive
boundaries, and the EVILIN Riemann solver~\cite{EVILIN}, and are advanced to
$t=10^{-4}$. {We use the WENO7--ADER4 solution computed by Liu et~al.~\cite{Liu2026ADERTRGPU} on a $1120\times440\times440$ mesh as the reference.}

\clearpage
\setlength{\intextsep}{6pt}
\setlength{\parskip}{4pt}
Figure~\ref{fig:shock_bubble_3d_setup} illustrates the initial configuration.
\begin{figure}[H]
  \centering
  \includegraphics[width=0.62\textwidth]{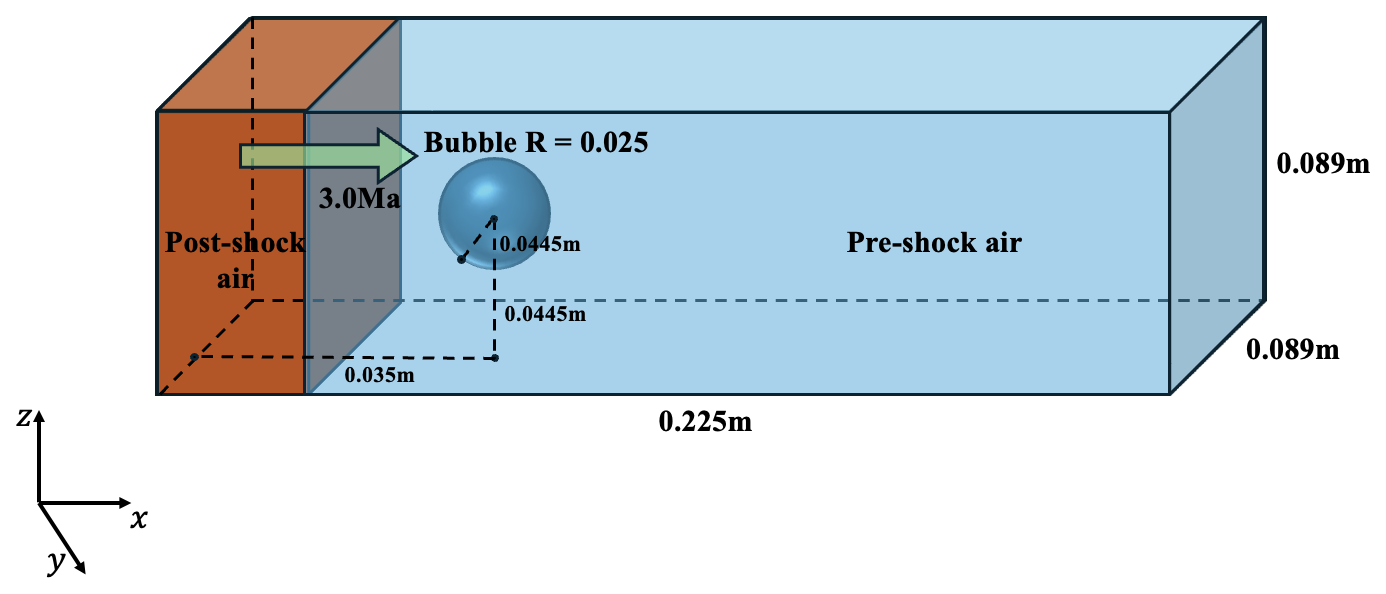}
  \caption{Initial configuration of the three-dimensional shock--bubble
  interaction. A planar Mach-$3$ shock propagates in the positive
  $x$-direction towards a spherical low-density bubble.}
  \label{fig:shock_bubble_3d_setup}
\end{figure}

Figure~\ref{fig:shock_bubble_3d_volume} shows the deformation of the spherical bubble and interface roll-up. All schemes reproduce the main large-scale flow structures.

\begin{figure}[H]
\centering
\includegraphics[width=0.955\textwidth]{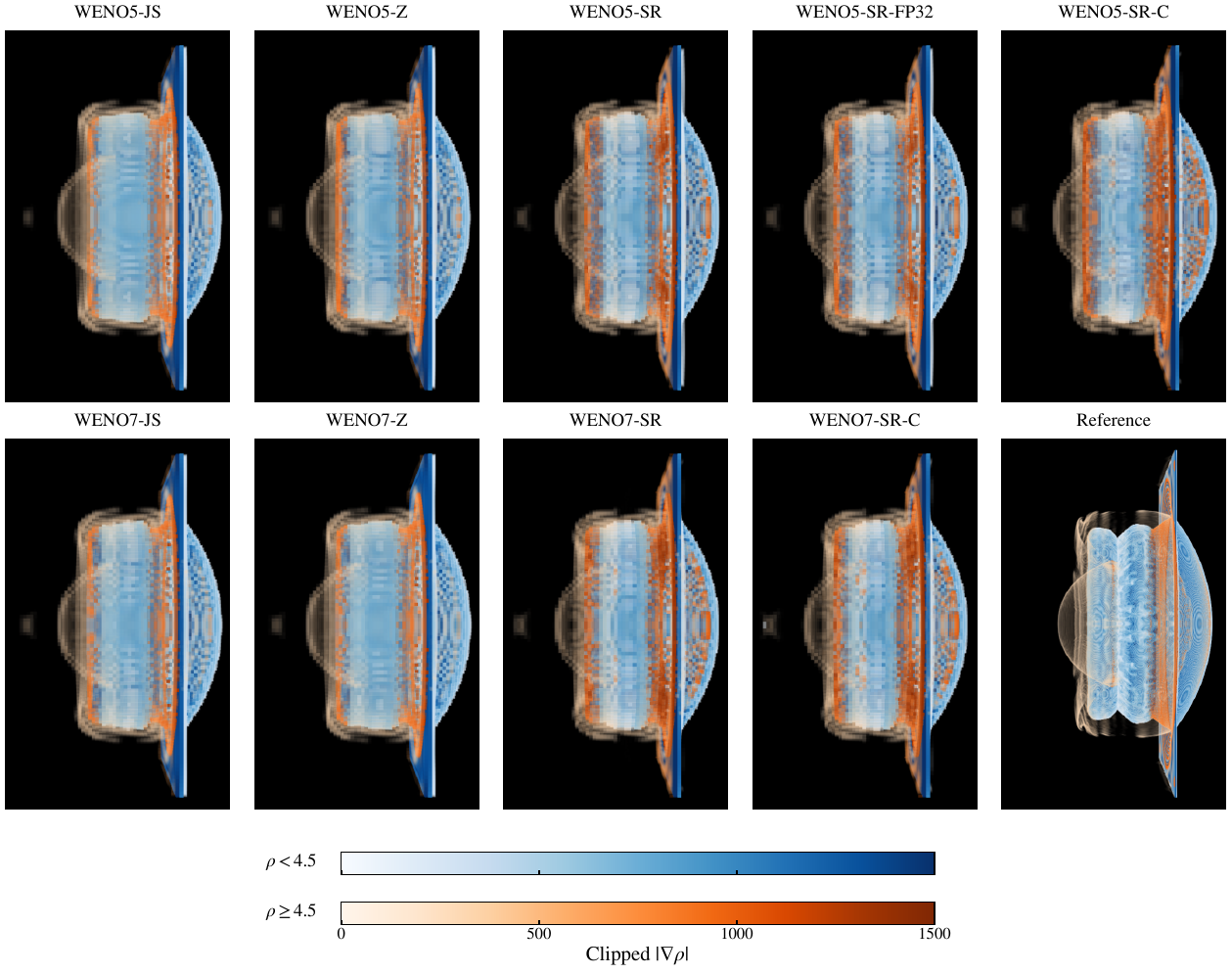}
\caption{Volume rendering of the three-dimensional interaction at $t=10^{-4}$. The nine schemes use $224\times88\times88$ cells; the WENO7--ADER4 reference uses $1120\times440\times440$. Blue and orange identify $\rho<4.5$ and $\rho\geq4.5$, respectively; the density-gradient magnitude is clipped to $[0,1500]$ for colour mapping.}
\label{fig:shock_bubble_3d_volume}
\end{figure}
\clearpage
\setlength{\intextsep}{10pt}
\setlength{\parskip}{5pt}
Figure~\ref{fig:shock_bubble_3d_schlieren} presents the central-plane schlieren fields, in which the FP64 and FP32 WENO5-SR results are very similar. The red boxes highlight an oblique shock that is clearly visible in the reference solution. In the enlarged views, WENO7-SR and WENO7-SR-C retain a clear trace of this shock. WENO5-SR and WENO5-SR-C also resolve this structure, whereas the corresponding classical schemes give more diffuse results. {In all nine coarse-grid solutions, the oblique shock lies a few cells downstream of its position in the fine-grid reference.}

\begin{figure}[H]
\centering
\includegraphics[width=0.98\textwidth]{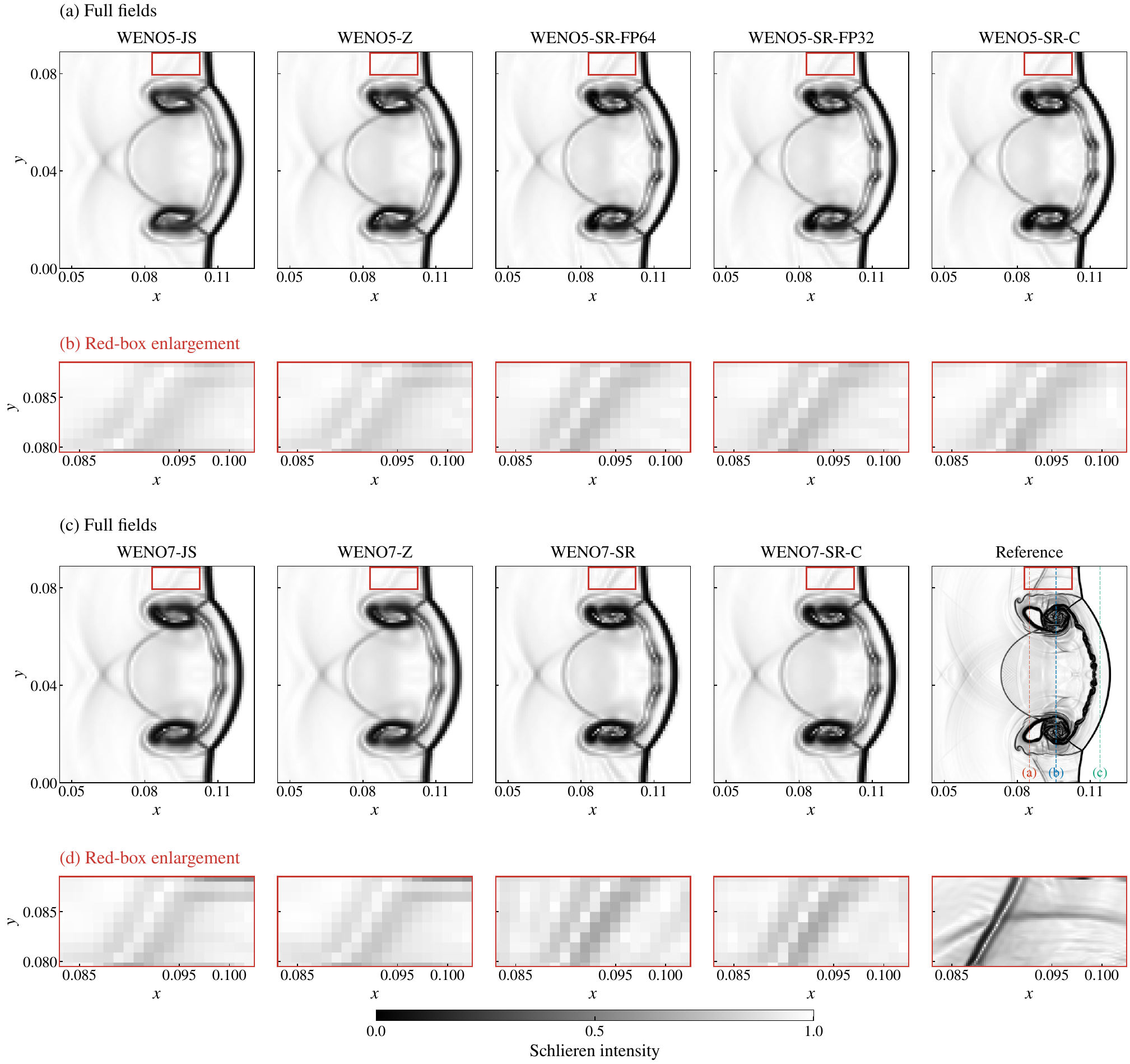}
\caption{Central-plane numerical schlieren at $t=10^{-4}$. (a,c) Full fields over $0.045\leq x\leq0.125$, $0\leq y\leq0.089$; (b,d) enlargements of the red boxes over $0.083\leq x\leq0.1025$, $0.0795\leq y\leq0.0885$. The exponential coefficient in {\autoref{eq:shock_bubble_schlieren}} is $10$ for the full fields and $25$ for the enlarged views. Dashed lines in the reference panel locate the three density profiles.}
\label{fig:shock_bubble_3d_schlieren}
\end{figure}

\clearpage
\setlength{\intextsep}{6pt}
\setlength{\parskip}{4pt}
To compare the local resolution further, Figures~\ref{fig:shock_bubble_3d_profiles_weno5} and~\ref{fig:shock_bubble_3d_profiles_weno7} show the WENO5 and WENO7 density profiles along $y$ near the central plane $z=0.0445$. The cuts at $x=0.085,0.096,0.114$ pass through the roll-up region, the interaction core, and the front region, respectively; their locations are marked in the reference panel of Figure~\ref{fig:shock_bubble_3d_schlieren}. Profiles from different meshes are sampled at matching physical locations.

At $x=0.085$, both WENO5-SR precision variants reproduce the depth of the density troughs more accurately than WENO5-JS and WENO5-Z. WENO5-SR-C gives steeper trough edges but exhibits undershoots at the minima. At $x=0.096$, SR and SR-C provide a better overall approximation of the interior density distribution than the corresponding JS and Z schemes. At the front cut $x=0.114$, WENO7-SR and WENO7-SR-C reduce the numerical broadening of the sharp transitions and better reproduce the shape of the high-density region. WENO7-SR-C exhibits a small undershoot on the low-density side near the transitions, while WENO7-SR gives a smoother transition.

\begin{figure}[H]
\centering
\includegraphics[width=\textwidth]{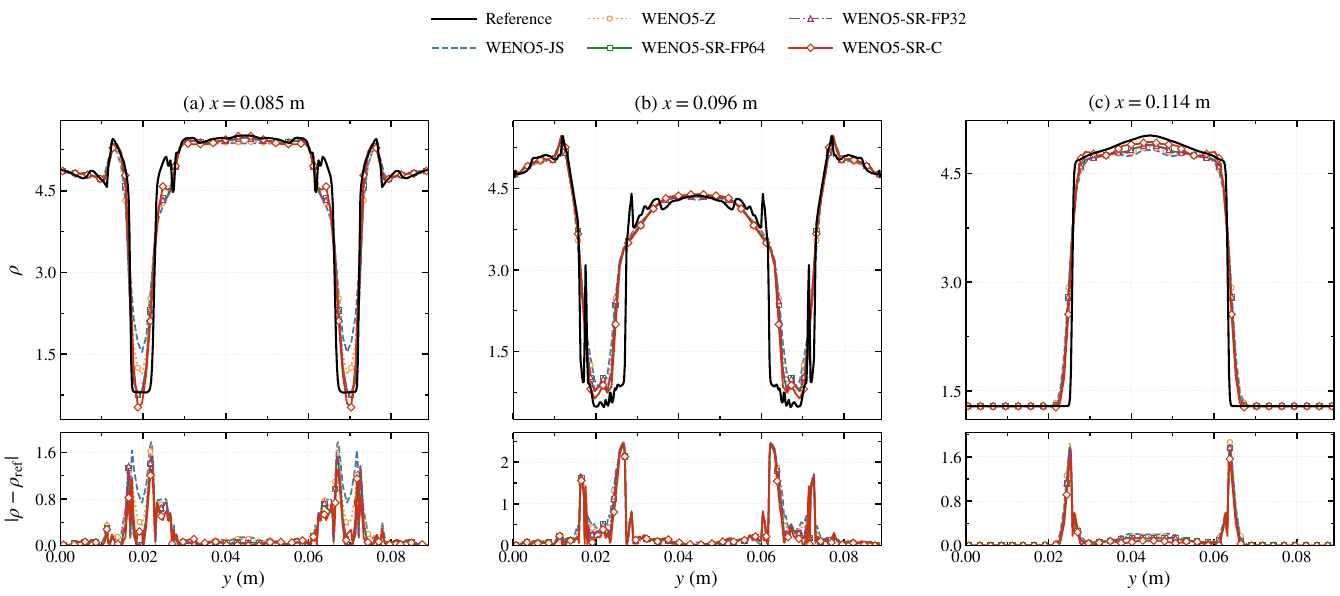}
\caption{WENO5 density profiles (top) and pointwise absolute errors (bottom) at $t=10^{-4}$ on $224\times88\times88$ cells. The columns use $x=0.085,0.096,0.114$. The black curve is the $1120\times440\times440$ WENO7--ADER4 reference.}
\label{fig:shock_bubble_3d_profiles_weno5}
\end{figure}
\begin{figure}[H]
\centering
\includegraphics[width=\textwidth]{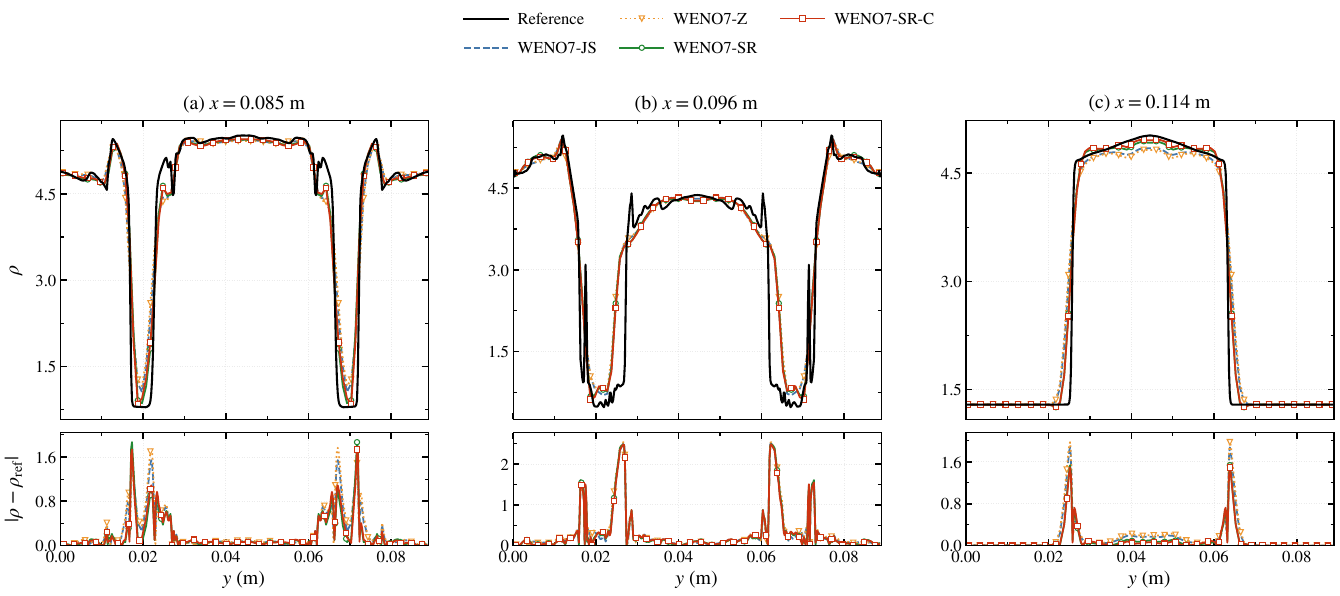}
\caption{WENO7 density profiles (top) and pointwise absolute errors (bottom) at $t=10^{-4}$ on $224\times88\times88$ cells. The columns use $x=0.085,0.096,0.114$. The black curve is the $1120\times440\times440$ WENO7--ADER4 reference.}
\label{fig:shock_bubble_3d_profiles_weno7}
\end{figure}
\par\endgroup
\FloatBarrier
\Needspace{5\baselineskip}
For each cut, the integrated density error is defined as

\begin{equation}
E_1=\int_{I_h}|\rho_h(y)-\rho_{\mathrm{ref}}(y)|\,\mathrm dy.
\label{eq:shock_bubble_3d_line_error}
\end{equation}

where $\rho_h$ and $\rho_{\mathrm{ref}}$ are the numerical and reference density profiles, respectively, and $I_h$ is their common sampling interval. The numerical profile is linearly interpolated to the reference coordinates before integration with the trapezoidal rule.

Table~\ref{tab:shock_bubble_3d_line_l1} summarises the integrated errors of the nine schemes on $224\times88\times88$ cells. WENO5-SR-C gives the smallest errors on the first two cuts, while WENO7-SR-C gives the smallest error at $x=0.114$. The integrated errors of WENO7-SR and WENO7-SR-C are comparable overall. The FP64 and FP32 WENO5-SR models also give very similar density profiles and integrated errors on all three cuts.

\begin{table}[H]
\centering\small
\setlength{\tabcolsep}{4pt}
\renewcommand{\arraystretch}{1.12}
\begin{adjustbox}{max width=\textwidth}
\begin{tabular}{lrrr}
\toprule
Method & $x=0.085$ & $x=0.096$ & $x=0.114$ \\
\midrule
WENO5-JS & $2.7024\times10^{-2}$ & $3.1222\times10^{-2}$ & $1.2321\times10^{-2}$ \\
WENO5-Z & $2.2719\times10^{-2}$ & $2.9119\times10^{-2}$ & $1.1792\times10^{-2}$ \\
WENO5-SR (FP64) & $1.6602\times10^{-2}$ & $2.7734\times10^{-2}$ & $1.0207\times10^{-2}$ \\
WENO5-SR (FP32) & $1.6888\times10^{-2}$ & $2.8135\times10^{-2}$ & $1.0439\times10^{-2}$ \\
WENO5-SR-C & $\mathbf{1.5572\times10^{-2}}$ & $\mathbf{2.5270\times10^{-2}}$ & $7.9091\times10^{-3}$ \\
WENO7-JS & $2.1202\times10^{-2}$ & $2.7912\times10^{-2}$ & $1.2123\times10^{-2}$ \\
WENO7-Z & $2.2887\times10^{-2}$ & $2.9578\times10^{-2}$ & $1.3693\times10^{-2}$ \\
WENO7-SR & $1.6569\times10^{-2}$ & $2.7570\times10^{-2}$ & $7.9458\times10^{-3}$ \\
WENO7-SR-C & $1.7005\times10^{-2}$ & $2.7492\times10^{-2}$ & $\mathbf{7.5848\times10^{-3}}$ \\
\bottomrule
\end{tabular}
\end{adjustbox}
\caption{Integrated density errors $E_1$ for the three-dimensional profiles on $224\times88\times88$ cells. The smallest error in each column is bold.}
\label{tab:shock_bubble_3d_line_l1}
\end{table}

\FloatBarrier
\subsection[Computational cost and choice of variant]{{Computational cost and choice of variant}}
\label{subsec:mixed_precision_cost}

Timings are obtained on one RTX 5080 for the three-dimensional shock--bubble problem of Section~\ref{subsec:shock_bubble_3d_results}. We use \mbox{$224\times88\times88$} cells at CFL $0.25$ and advance 50 adaptive time steps. Compilation, model loading, initialisation, and file output are excluded.

{Table~\ref{tab:weno5_precision_timing} reports the wall-clock time for 50 time steps. With FP32 inference, WENO5-SR takes $25.183\,\mathrm{s}$, or $1.23$ times the WENO5-JS runtime and $45.4\%$ of the WENO5-SR runtime with FP64 inference. In FP64, WENO5-SR and WENO5-SR-C take $2.71$ and $3.44$ times as long as WENO5-JS, respectively. With three network evaluations per stencil for WENO5-SR-C and two for WENO5-SR, the centered variant takes $27.2\%$ longer in FP64.}

\begin{table}[!htbp]
\centering
\renewcommand{\baselinestretch}{1}
\small
\setlength{\tabcolsep}{5pt}
\renewcommand{\arraystretch}{1.10}
\begin{tabular}{lrr}
\toprule
Method & Time (s) & Cost / JS \\
\midrule
WENO5-JS & 20.505 & 1.00 \\
WENO5-SR (FP64) & 55.483 & 2.71 \\
WENO5-SR (FP32) & 25.183 & 1.23 \\
WENO5-SR-C & 70.593 & 3.44 \\
\bottomrule
\end{tabular}
\caption{Wall-clock times for 50 steps. Cost/JS is normalised by the WENO5-JS runtime.}
\label{tab:weno5_precision_timing}
\end{table}

\Needspace{5\baselineskip}
{Proposition~\ref{prop:formal_order} shows that WENO-SR-C retains the design order of the pointwise reconstruction for smooth data. We therefore recommend WENO-SR-C for smooth wave propagation. The one-dimensional Euler tests and the shock--bubble density profiles in Tables~\ref{tab:euler_1d_errors}, \ref{tab:shock_bubble_linecut_l1} and \ref{tab:shock_bubble_3d_line_l1} provide 13 comparisons at each order. In FP64, WENO-SR-C yields smaller density errors than both classical schemes of the same order in 23 of the 26 comparisons and smaller errors than WENO-SR in 15.}

\Needspace{5\baselineskip}
{WENO-SR yields smaller density errors than both classical schemes of the same order in all 26 comparisons. It also exhibits smaller overshoots than WENO-SR-C in several tests. Given these results and the lower cost per stencil, we favor WENO-SR for the discontinuous flows considered here. WENO5-SR with FP32 inference is the fastest learned scheme in Table~\ref{tab:weno5_precision_timing} and gives density profiles close to those obtained with FP64 inference.}

\FloatBarrier
\section{Conclusions and outlook}
\label{sec:conclusions}
\begingroup
\setlength{\parskip}{7pt plus 1pt minus .5pt}

{We have developed \mbox{WENO-SR}, a unified learning framework for high-order finite-volume WENO reconstruction.
To the best of our knowledge, this is the first finite-volume WENO framework to share a single set of learned substencil smoothness indicators across cell interfaces and interior Gaussian quadrature points.
The neural network learns the relative smoothness of the substencils, while the candidate polynomials and the optimal linear weights at each reconstruction point retain their classical analytical forms.
A single network per reconstruction order serves all reconstruction points and coordinate directions.
Two properties are guaranteed by construction for arbitrary fixed network parameters.
The learned smoothness map is reflection equivariant, and the centered variant \mbox{WENO-SR-C} retains the design order of pointwise reconstruction for smooth data at all reconstruction points considered here.}

{Trained exclusively on one-dimensional scalar advection, the networks were applied without retraining to Euler flows in one, two, and three dimensions. \mbox{WENO-SR-C} attained fifth- and seventh-order convergence in smooth advection, in agreement with the theoretical analysis.
In the shock-tube and shock-interaction tests, \mbox{WENO-SR} yielded lower density errors than both \mbox{WENO-JS} and \mbox{WENO-Z} in all 13 comparisons at each order.
Despite its narrower stencil, \mbox{WENO5-SR} also outperformed both seventh-order classical schemes in 10 of the 13 comparisons with FP64 inference and in 8 with FP32 inference.
In the three-dimensional shock--bubble interaction on a single GPU, \mbox{WENO5-SR} with FP32 inference required only $1.23$ times the runtime of \mbox{WENO5-JS}.}

{The end-to-end training
framework developed in this work could be extended to other high-order
numerical schemes. For instance, it could be used to learn the reconstruction
weights in \mbox{ADER--TR} schemes~\cite{Dematte2019,ToroAderReview}.
For WENO schemes with adaptive order~\cite{BalsaraGarainShu2016}, the comparison
of smoothness among substencils of equal width could be extended to stencils
of different widths to determine the relative contributions of high- and
low-order candidate reconstructions. A further possibility is to train a
neural network to select the reconstruction order in each cell directly
from the cell averages on the widest available stencil. Such an \emph{a priori}
adaptive strategy could reduce the number of cells requiring recomputation
at a lower order following the \emph{a posteriori} detection procedure in
MOOD-type methods~\cite{Clain2011}.}

{The framework could also be
applied to the adaptive control of numerical dissipation. In the
\mbox{FORCE--$\alpha$} family of numerical fluxes, increasing $\alpha$ can
reduce numerical dissipation at the expense of a more restrictive CFL
condition~\mbox{\cite{ToroForceAlpha2020,MicalizziToro2025ForceAlpha,KeLin2025ForceAlpha}}.
Starting with the inviscid Burgers equation, a neural network could be
trained to select $\alpha$ at each cell interface according to the local
solution. This would allow us to investigate whether an adaptive choice of
$\alpha$ can reduce numerical dissipation and improve accuracy at a prescribed
CFL number while preserving flux consistency and the stability of the
resulting scheme.}

{These extensions share the same underlying training principle.
Comparing the numerical and reference solutions at each time step allows
the effect of local choices on the evolution of the numerical solution to
be assessed without prescribing optimal weights for each stencil, a
reconstruction order for each cell, or a flux parameter for each interface.
For differentiable numerical schemes, gradients can be backpropagated
through the entire solution trajectory to enable end-to-end optimization~\cite{Kochkov2021CFD}.
For discrete decisions, such as the selection of the reconstruction order,
the numerical errors accumulated during time integration could be used
to define a reward function for reinforcement learning~\cite{Wang2020Discretize}.}

Computational efficiency remains an aspect of the framework to improve. Although the FP32 implementation of WENO5-SR takes only $1.23$ times the WENO5-JS runtime in the three-dimensional benchmark, neural inference still incurs additional cost. {The explicit ROUND reconstruction developed from an analysis of
\mbox{WENO3-NN}~\cite{Huang2026ROUND} suggests a similar direction for
\mbox{WENO-SR}. Decision trees could extract piecewise rules for assessing
substencil smoothness, while symbolic regression could approximate the
learned smoothness map with explicit expressions~\cite{Vinuesa2026Explainable,Ruan2026PSE}.} Together with finer-grained mixed precision and GPU inference optimization, these approaches aim to further narrow the cost gap relative to classical analytical weighting formulas.

\par\endgroup

\FloatBarrier
\begingroup
\Needspace{9\baselineskip}
\section*{CRediT authorship contribution statement}
\begingroup
\emergencystretch=2em
\rightskip=0pt plus 1em
\hyphenpenalty=10000
\noindent
\CreditEntry{Ruijie Liu}{Conceptualization, Methodology, Formal analysis,
  Data curation, Visualization, Writing~--~original draft, Writing~--~review \& editing.}
\CreditEntry{Yuxuan Xia}{Conceptualization, Visualization, Writing~--~review \& editing.}
\CreditEntry{Riccardo Dematte}{Conceptualization, Methodology, Writing~--~review \& editing.}
\CreditEntry{Jianchuan Yang}{Conceptualization, Writing~--~review \& editing.}
\CreditEntry{Luyue Yang}{Writing~--~review \& editing.}
\CreditEntry{Jidong Zhao}{Supervision, Funding acquisition, Writing~--~review \& editing.}
\par\endgroup

\Needspace{5\baselineskip}
\section*{Declaration of competing interest}
The authors declare that they have no known competing financial interests
or personal relationships that could have appeared to influence the work
reported in this paper.

\Needspace{4\baselineskip}
\section*{Data availability}
All code and datasets are available upon reasonable request.

\Needspace{7\baselineskip}
\section*{Acknowledgment}
This work was financially supported by the National Natural Science
Foundation of China (Project No.~52439001), the Research Grants Council of
Hong Kong (GRF Projects No.~16214525, RIF Project No.~R6008-24, and TRS
Project No.~T22-607/24N), and the State Key Laboratory of Climate
Resilience for Coastal Cities (SKLCRCC) (via Project~ITC-SKLCRCC26EG01).

\Needspace{7\baselineskip}
\section*{Declaration of generative AI and AI-assisted technologies
  \mbox{in the manuscript preparation process}}
During the preparation of this manuscript, the authors used ChatGPT to
improve the clarity and readability of the text. They reviewed and edited
the resulting text and take full responsibility for the content of the
published article.
\par
\endgroup

\renewcommand{\bibfont}{\linespread{1}\fontfamily{lmss}\fontsize{9.5}{12}\selectfont
  \interlinepenalty=10000\relax}
\setlength{\bibsep}{9.2pt plus .25pt minus 1.6pt}

\end{document}